\documentclass[
    10pt,
    superscriptaddress,
    aps,
    pra,
    twocolumn, showkeys
]{revtex4-2}

\usepackage{braket}
\usepackage{amsmath,amssymb,amsthm,dsfont,mathrsfs}
\usepackage{easybmat}
\usepackage{graphicx}
\usepackage{times,txfonts}
\usepackage{xcolor}
\usepackage{natbib}
\usepackage{appendix}
\usepackage{bm}

\usepackage[
    colorlinks=true,
    linkcolor=blue,
    citecolor=magenta,
    urlcolor=blue
]{hyperref}

\usepackage[capitalise]{cleveref}

\crefformat{equation}{Eq.~#2(#1)#3}
\crefformat{figure}{Fig.~#2#1#3}

\begin{document}

\title{How squeezing shapes the relations between heat, spin, and photocurrents in open quantum systems}

\author{Debopriyo Ghosh}
\email{m23ph1005@iitj.ac.in}
\author{Devvrat Tiwari}
\email{devvrat6@gmail.com}
\author{Subhashish Banerjee}
\email{subhashish@iitj.ac.in}
\affiliation{Indian Institute of Technology Jodhpur, Jodhpur 342030, India}
\date{\today}

\begin{abstract}
Heat and spin currents are central to quantum thermodynamics and transport, but they are expectation values of the system state, not what an experiment records. A detector monitoring the environment instead records quanta, whose statistics are given by full counting statistics (FCS). We compare heat and spin currents with the currents measured by photodetection of the bath, and derive exact relations between them. We study a driven qubit and two coupled qubits in local squeezed thermal baths, and two qubits decaying collectively into a common squeezed bath. In all models the heat current into a qubit is half its frequency times its spin current, unless a drive stores energy. In a squeezed bath, counting each emission and absorption of the qubit as a click is not physical as the no-click probability turns negative and conditional states leave the Bloch ball, although the average current looks reasonable. A consistent unraveling counts Bogoliubov quanta, which an ideal detector registers after a phase-sensitive amplifier removes the squeezing. With it we obtain the FCS, homodyne currents, and exact relations between photocurrent and spin current, valid at all times. Without squeezing the detector counts the spin current exactly; with squeezing a photocurrent persists even when no heat flows, so its sign does not reveal the direction of heat flow. For a common bath, the inter-qubit current is invisible to the detectors, and a dark pair state reduces the photocurrent below half its independent-qubit value. For a spin-boson bath with memory, heat and spin currents stay proportional, but a negative decay rate prevents a standard photocurrent.
\end{abstract}

\maketitle

\section{Introduction}\label{intro}
Currents are the basic observables of an open quantum system out of equilibrium: the rates at which it exchanges energy, magnetization, or excitations with its surroundings fix its relaxation, its steady state, and the work it delivers~\cite{Breuer_book, SB_book, Landi2022}. They are the figures of merit of quantum heat engines, refrigerators, and batteries~\cite{kosloff2013quantum, vinjanampathy2016quantum, thomas2018thermodynamics, bhanja2024impact, Mahima_2026}, have been studied with memory~\cite{tiwari2023impact}, at strong coupling and with finite baths~\cite{tiwari2025strong, tiwari2026finite}, for non-Hermitian systems~\cite{bose2026thermodynamics}, and at the level of fluctuations~\cite{pathania2025quantum}, and are measured in superconducting circuits in the quantum regime~\cite{pekola2015towards, partanen2016quantum, ronzani2018heatvalve, senior2020heat, pekola2021colloquium}.

In qubit networks, the heat current follows from the energy balance of each node and the spin current from the continuity equation for $\braket{\sigma^z}$~\cite{mendozaarenas2013heat, landi2014flux, Landi2022}. These currents underlie thermal rectifiers, diodes, and transistors~\cite{segal2005spin, joulain2016quantum, Balachandran2018, poulsen2022entanglement, mendozaarenas2024giant} and heat-based circuits~\cite{poulsen2024heatcircuits}, provided they are defined consistently with the master equation~\cite{levy2014local, hofer2017markovian}, and they obey quantum thermal analogs of Kirchhoff's laws, with the heat current between two nodes equal to the spin current times half the node frequency~\cite{devvrat_heat_current}. Both, however, are expectation values of the reduced state, not the record of a measurement.

What experiments record is the environment. A photodetector sees the on--off fluorescence of a single ion as it jumps between its levels~\cite{nagourney1986shelved, sauter1986observation, bergquist1986observation}, a charge sensor counts the electrons tunneling into and out of a quantum dot~\cite{gustavsson2006counting, fujisawa2006bidirectional}, and Rydberg atoms count the photons in a cavity without destroying them~\cite{gleyzes2007quantum}. In superconducting circuits, a quantum jump has been tracked and reversed mid-flight~\cite{minev2019catch}, and single trajectories have been followed with quadrature-resolved detection~\cite{murch2013observing}. Full counting statistics (FCS) gives the distribution of such counts~\cite{levitov1993charge, levitov1996electron, esposito2009nonequilibrium, Schaller2014}; for Markovian systems it follows from a tilted Liouvillian and is tied to quantum trajectories~\cite{dalibard1992wave, molmer1993monte, gardiner1992wave, carmichael1993open, plenio1998quantum, wiseman2010quantum, landi2024current}. A monitored record also reveals the past state of the system and its parameters~\cite{gammelmark2013past, gammelmark2014fisher}, and measurement bears on quantum fluctuation theorems~\cite{lahiri2021exploring}. The detector selects the unraveling: counting the photons of a decaying qubit gives quantum jumps, whereas measuring the field amplitude gives quantum state diffusion~\cite{wiseman2010quantum, campagne2016observing}. For an undriven qubit in a thermal bath, every click changes the qubit energy by one quantum, so the average photocurrent is proportional to the heat current. We ask whether this link survives when we go beyond thermal baths.

Squeezed thermal reservoirs are the prime example of a nonequilibrium bath. Squeezed light can suppress the phase decay of an atom~\cite{gardiner1986inhibition} and make the fluorescence of a driven atom depend on the phase of the drive~\cite{carmichael1987resonance}, effects observed with superconducting artificial atoms~\cite{murch2013reduction, toyli2016resonance}. Squeezed baths are also a thermodynamic resource~\cite{manzano2016entropy, kumar2023thermodynamics}: a heat engine coupled to one can exceed the standard Carnot efficiency without violating the second law, because the bath is not in equilibrium~\cite{rossnagel2014nanoscale, klaers2017squeezed, manzano2016entropy}. A qubit in such a bath is described by the squeezed generalized amplitude damping (SGAD) channel~\cite{srikanth2008, banerjee2007phase, omkar2013dissipative}, and the decoherence, entanglement, and nonclassicality of qubits in squeezed baths are well studied~\cite{banerjee2007dynamics, Banerjee2009, banerjee2010squeezedthermal, naikoo2019violation, pathania2026dynamics}. For counting, however, the master equation contains two-photon terms, $\sigma_+\rho\sigma_+$ and $\sigma_-\rho\sigma_-$, which are not of the form $L\rho L^\dagger$ and cannot be read as clicks. Quantum-jump simulations of squeezed reservoirs exist~\cite{MonteCarlo_by_Gardiner}, and energy counting statistics from two-point measurements~\cite{agarwalla2017quantum, yadalam2022counting} can give negative probabilities if squeezing is treated improperly~\cite{yadalam2022counting}. To our knowledge, however, the full counting statistics of the photodetection current of a qubit in a squeezed bath, and its relation to the heat and spin currents, have not been addressed.

Qubits closer than the resonant wavelength share a common field, which mediates a dipole-dipole interaction and correlated decay, the origin of super- and subradiance~\cite{dicke1954coherence, lehmberg1970radiation, ficek2002entangled, devoe1996superradiant, vanloo2013photon}; a squeezed vacuum can drive two such atoms into a correlated pure state~\cite{palma1989phase, agarwal1990cooperative}, and collective effects shape open-system quantum batteries~\cite{yadav2026collective}. A click can then no longer be assigned to one qubit. Baths can also have memory: the time-convolutionless (TCL) master equation~\cite{Shibata1977, Chaturvedi1979, Breuer2001} has time-dependent rates that can turn negative, breaking completely positive divisibility~\cite{hall2014canonical, rivas2014quantum, breuer2016colloquium}. Heat currents have been defined beyond the Markovian regime~\cite{kato2016heatcurrent}, but negative rates admit no standard quantum-jump unraveling~\cite{piilo2008nonmarkovian}.

Here we explore whether the clicks of a detector can serve as a direct measure of heat and spin flow. This would be useful because heat and spin currents are averages over the state of the system, which is hard to reconstruct, whereas a detector records its current directly. We study these links on the squeezed thermal baths, which includes the thermal baths in the limit of zero squeezing. To this end, we study a driven qubit in a squeezed thermal bath, two $XX$-coupled qubits with local squeezed baths, two qubits in a common squeezed bath~\cite{ficek2002entangled, banerjee2010squeezedthermal}, and the weak-coupling spin-boson (WCSB) model~\cite{Haase2018, Mahima_2026}.

In a squeezed bath we must first ask what the detector counts. The natural guess, a click for every emission and absorption of the qubit, turns out unphysical, even though its average current looks reasonable. Squeezed light is made of photon pairs, so the qubit giving a photon to the bath and taking one from it cannot be told apart. The two events combine into the emission or absorption of a single Bogoliubov quantum. Counted this way, the clicks have the same form as in a thermal bath, and an ideal detector placed after a phase-sensitive amplifier that removes the squeezing~\cite{caves1982amplifier, castellanos2008amplification} sees them exactly. This brings out the usefulness of the Bogoliubov quanta in order to have photodetection of squeezed light.

The sketch of the paper is as follows. Section~\ref{sec:preliminaries} introduces the currents, FCS, and the models studied. In Sec.~\ref{sec:dynamics}, all currents are compared for the SGAD (Sec.~\ref{sec:sgad_results}) and collective decoherence (Sec.~\ref{sec:collective_results}) models, followed by the discussion and conclusions in Sec.~\ref{sec:conclusions}. The appendices are an integral part of this work and bolster the results in the main text. Appendix~\ref{app:sgad_currents} derives the results used for the SGAD models: the heat, spin, and photocurrents, the exact relations between them, the steady states, and the homodyne current. Appendix~\ref{app:sgad_methodA} shows why the natural unraveling of a squeezed bath, which counts every emission and absorption of the qubit as a click, is unphysical, even though its average current looks reasonable. Appendix~\ref{app:collective_model} derives the collective model from the dipole coupling to the electromagnetic field and gives its currents, the link between photocurrent and spin current, the dark states, and the homodyne currents. Appendix~\ref{app:wcsb_model} treats the qubit in a bath with memory, the weak-coupling spin-boson model; its heat and spin currents, and the reason a standard photocurrent cannot be defined for it.

\section{Preliminaries}\label{sec:preliminaries}
In this section, we introduce the tools and the models used in the rest of the paper. In Sec.~\ref{sec:heat_and_spin_currents} we define the heat and spin currents in a network of qubits and show how the two are related. We further introduce full counting statistics (FCS), which gives the complete statistics of the counts recorded by a detector, and use it to define the detector current for two detection schemes: photodetection, which counts individual quantum jumps, and homodyne detection, which gives a continuous but noisy signal. Furthermore, we present the three models on which these currents are studied in the main text: the single-qubit and two-qubit squeezed generalized amplitude damping (SGAD) models and the two-qubit collective decoherence model. A fourth model, the weak-coupling spin-boson (WCSB) model, for which we compute only the heat and spin currents, is treated in Appendix~\ref{app:wcsb_model}.

\subsection{Heat and spin currents}
\label{sec:heat_and_spin_currents}

We consider a network of $n$ qubits (``nodes''), each weakly and locally coupled to its own bosonic reservoir. With $\hbar = k_B = 1$, the system Hamiltonian is
\begin{equation}
    H_S = \sum_{k = 1}^{n} H_k + \sum_{l, k = 1\, (l < k)}^{n} H_{lk},
    \label{eq:network_hamiltonian}
\end{equation}
where $H_k = \frac{\omega_k}{2}\sigma^z_k$ is the Hamiltonian of node $k$ and $H_{lk} = J_{lk}\left(\sigma^x_l\sigma^x_k + \sigma^y_l\sigma^y_k\right)$ is the Heisenberg $XX$ coupling of strength $J_{lk}$. Under the Born-Markov and secular approximations the dynamics is governed by the Gorini-Kossakowski-Sudarshan-Lindblad (GKSL) master equation~\cite{lindblad1976,gorini1976}
\begin{equation}
    \frac{d\rho}{dt} = -i\left[H_S, \rho\right] + \sum_{k = 1}^{n}\mathcal{D}_{Mk}(\rho),
    \label{eq:network_master_equation}
\end{equation}
with $\mathcal{D}_{Mk}$ the local dissipator coupling bath $M$ to node $k$.

Since $H_m$ is time independent, the rate of change of the energy of node $m$ is entirely a heat flux, ${\rm Tr}\left[H_m \dot\rho\right]$. Dissipators acting on qubits $k \neq m$ do not contribute, because $\sigma^z_m$ commutes with the corresponding jump operators and hence $\mathcal{D}^\dagger_{Mk}\left(H_m\right) = 0$. Using $[H_m, H_S] = -\sum_{l \neq m}[H_{lm}, H_m]$, one obtains the energy balance at node $m$~\cite{devvrat_heat_current}
\begin{equation}
    \frac{d}{dt}\braket{H_m} = \sum_{l = 1,\, l \neq m}^{n}\mathcal{J}_{lm} + \mathcal{J}_{Mm},
    \label{eq:node_balance}
\end{equation}
which identifies the heat current $\mathcal{J}_{lm}$ flowing into node $m$ from node $l$, and the heat current $\mathcal{J}_{Mm}$ flowing into node $m$ from its local bath, as
\begin{align}
    \mathcal{J}_{lm} &= i\,{\rm Tr}\left(\left[H_{lm}, H_m\right]\rho\right), \nonumber \\
    \mathcal{J}_{Mm} &= {\rm Tr}\left[H_m \mathcal{D}_{Mm}(\rho)\right],
    \label{eq:heat_currents}
\end{align}
both counted positive when directed towards node $m$. The bath term coincides with the energy current obtained from the site-resolved continuity equation~\cite{mendozaarenas2013heat, Landi2022}, while $\mathcal{J}_{lm}$ has the form of the system heat current of~\cite{kato2016heatcurrent}. In the steady state $\rho^{\rm SS}$ the left-hand side of Eq.~\eqref{eq:node_balance} vanishes, giving the quantum thermal analog of Kirchhoff's current law~\cite{devvrat_heat_current},
\begin{equation}
    \sum_{l = 1,\, l \neq m}^{n}\mathcal{J}_{lm} + \mathcal{J}_{Mm} = 0.
    \label{eq:kirchhoff}
\end{equation}

A closely related quantity is the magnetization (spin) current~\cite{Balachandran2018, poulsen2022entanglement, poulsen2024heatcircuits, mendozaarenas2024giant}. For a node $k$ not coupled to a bath, the continuity equation for $\braket{\sigma^z_k}$ following from Eq.~\eqref{eq:network_master_equation} reads $\frac{d}{dt}\braket{\sigma^z_k} = j_{k-1, k} - j_{k, k+1}$, where the spin flux from node $k$ to node $l$ is
\begin{equation}
    j_{k, l} = -i\left\langle{\left[H_{kl}, \sigma^z_k\right]}\right\rangle
    = 2J_{kl}\left\langle{\sigma^x_k\sigma^y_l - \sigma^y_k\sigma^x_l}\right\rangle \equiv I_\mathcal{M},
    \label{eq:spin_current}
\end{equation}
which is site independent in a homogeneous spin chain in the steady state. Comparing Eqs.~\eqref{eq:heat_currents} and~\eqref{eq:spin_current}, and using $H_k = \frac{\omega_k}{2}\sigma^z_k$, the two currents are related by a frequency scaling factor,
\begin{equation}
    \mathcal{J}_{lk} = \frac{\omega_k}{2}\, j_{l, k},
    \qquad\text{so that}\qquad
    \left|\mathcal{J}_{lk}\right| = \frac{\omega_k}{2}\left|I_\mathcal{M}\right|.
    \label{eq:heat_spin_relation}
\end{equation}
The factor $\omega_k/2$ is essential: at a node attached to a bath, say node $1$ of a chain, Kirchhoff's law~\eqref{eq:kirchhoff} holds as $\mathcal{J}_{A1}+\mathcal{J}_{21}=\mathcal{J}_{A1}+\frac{\omega_1}{2}j_{2,1}=0$ only with this factor present~\cite{devvrat_heat_current}. Moreover, whereas the spin current at a bath-coupled site requires additional boundary conditions to be defined~\cite{landi2014flux}, the forms in Eq.~\eqref{eq:heat_currents} apply uniformly to interior and bath-coupled nodes alike, and generalize to chains of harmonic oscillators, mixed spin-oscillator chains, and arbitrary node-node interactions.

\subsection{Detector currents: photodetection and homodyne detection}
\label{sec:fcs}

When the environment of an open quantum system is monitored, each detection event is a ``click'', and the record of clicks forms a stochastic output current. Full counting statistics (FCS) gives the complete probability distribution of the number of clicks, or more generally of any transferred quantity such as charge, energy, or photons~\cite{levitov1993charge, levitov1996electron, Schaller2014, landi2024current}.

To make this precise, let $N_k(t)$ be the number of clicks in channel $k$ during $[0,t]$, and define the total charge $N(t) = \sum_k \nu_k N_k(t)$. The weight $\nu_k$ fixes how a click in channel $k$ is counted; for example, $\nu_k = \pm 1$ counts the absorption and the emission of one excitation with opposite signs~\cite{landi2024current}. The statistics of $N(t)$ are encoded in the moment generating function $M(\chi, t) := \mathbb{E}\left[e^{i N(t) \chi}\right]$, where $\chi$ is called the counting field and $\mathbb{E}[\,\cdot\,]$ is the average over all click records. The cumulant generating function (CGF) is
\begin{equation}
    C\left(\chi, t\right) = \ln \left[M(\chi, t)\right],
\end{equation}
and the cumulants follow from its derivatives,
\begin{equation}
    \langle \langle N(t)^{j} \rangle \rangle = (-i \partial_\chi)^{j} C(\chi, t)\big|_{\chi=0}.
\end{equation}
The first three cumulants are the mean, the variance, and the skewness of $N(t)$.

The moment generating function can be computed directly from the master equation~\cite{landi2024current, Schaller2014}. Let $\rho_n(t)$ be the $n$-resolved density matrix, i.e., the unnormalized state of the system given that the total charge at time $t$ is $n$. Over one time step $dt$ the GKSL evolution splits into a no-jump part and jump parts, with Kraus operators $M_0 = 1 - i H_{\rm eff}\, dt$, where $H_{\rm eff} = H - \frac{i}{2}\sum_k L_k^\dagger L_k$, and $M_k = \sqrt{dt}\, L_k$. A jump in channel $k$ changes the charge by $\nu_k$, so that
\begin{equation}\label{eq:n-resolved_density_matrix}
    \rho_n(t+dt) = M_0 \rho_n(t) M_0^\dagger + \sum_k M_k \rho_{n-\nu_k}(t) M_k^\dagger.
\end{equation}
The probability of finding charge $n$ is $P(n, t) = \mathrm{Tr}\,\rho_n(t)$, and the sum of $\rho_n(t)$ over all $n$ gives back the usual density matrix $\rho(t)$. The above equation, Eq.~\eqref{eq:n-resolved_density_matrix}, couples different values of $n$, but it becomes local after the Fourier transform over the counting field $\chi$
\begin{equation}\label{eq_rho_chit}
    \rho_\chi(t) = \sum_{n \in \mathcal{N}} e^{i n \chi} \rho_n(t),
\end{equation}
where $\mathcal{N}$ is the set of allowed values of $N(t)$. The counting-field dependent state $\rho_\chi$ then obeys a generalized master equation~\cite{landi2024current, Schaller2014}
\begin{equation}
    \frac{\partial \rho_\chi}{\partial t} = \mathcal{L}_\chi \rho_\chi,
\end{equation}
with the tilted Liouvillian
\begin{equation} \label{eq:Tilted_Liouvillian}
    \mathcal{L}_\chi \rho = -i [H, \rho] + \sum_k \left( e^{i \chi \nu_k} L_k \rho L_k^\dagger - \frac{1}{2} \{ L_k^\dagger L_k, \rho \} \right).
\end{equation}
The counting field enters via the jump terms $L_k \rho L_k^\dagger$, each weighted by its own $\nu_k$. For $\chi = 0$ the ordinary Liouvillian is recovered, $\mathcal{L}_{\chi=0} = \mathcal{L}$, whereas for $\chi \neq 0$ the tilted Liouvillian does not preserve the trace. With $\rho_\chi(0) = \rho(0)$, the solution is $\rho_\chi(t) = e^{\mathcal{L}_\chi t} \rho(0)$, and taking the trace of Eq.~\eqref{eq_rho_chit} gives $M(\chi, t) = \mathrm{Tr}\,\rho_\chi(t)$~\cite{landi2024current}. The tilted Liouvillian therefore determines all the cumulants of the counted quantity. Which terms count as jumps, and hence the form of $\mathcal{L}_\chi$, depends on how the environment is monitored, because the same master equation can be unraveled in different ways~\cite{carmichael1993open, wiseman2010quantum, landi2024current}. Below we discuss the two detection schemes used in this work, \textit{photodetection} and \textit{homodyne detection}.

\subsubsection{Photodetection}

In photodetection every term $L_k \rho L_k^\dagger$ is identified with a click in a detector. For a two-level atom, for instance, $\sigma_- \rho \sigma_+$ describes the emission of a photon into the bath, which a nearby photodetector can register~\cite{landi2024current}. The reverse term, $\sigma_+ \rho \sigma_-$, describes the absorption of a photon from the bath, which takes the atom from its ground state to its excited state. Absorption needs excitations in the bath, so it occurs only at finite temperature or with squeezing. An absorbed photon never reaches a detector, so an absorption has to be inferred from the change it leaves in the environment. Whether this can be done depends on the setup~\cite{landi2024current}. In a quantum dot, for example, a charge detector registers an electron entering the dot from a lead just as well as one leaving it~\cite{fujisawa2006bidirectional}. To count the net number of excitations exchanged with the bath, emissions and absorptions are given opposite weights, $\nu_- = -1$ and $\nu_+ = +1$, respectively~\cite{landi2024current}. Updating the state of the system on the observed record gives a quantum trajectory: between clicks the state changes smoothly under $H_{\rm eff}$, and at each click it jumps. This is the quantum-jump, or Monte Carlo wave-function, description of open systems~\cite{dalibard1992wave, molmer1993monte, gardiner1992wave, carmichael1993open, plenio1998quantum}. 

For a single jump operator $L$, the conditional density matrix $\rho_c(t)$, which depends on the whole record up to time $t$, obeys the stochastic master equation (SME)~\cite{wiseman2010quantum}
\begin{equation}\label{eq:SME}
    d \rho_c(t) = \left( dN(t) \mathcal{G}[L] \ - \ dt \mathcal{A}[iH \ + \ \tfrac{1}{2}L^\dagger L] \right) \rho_c(t),
\end{equation}
with
\begin{equation}\label{eq:G}
    \mathcal{G}[L] \rho = \frac{L \rho L^\dagger}{\text{Tr}(L \rho L^\dagger)} - \rho
\end{equation}
and
\begin{equation}\label{eq:H_superop}
    \mathcal{A}[L]\rho = L \rho + \rho L^\dagger - \text{Tr}(L \rho + \rho L^\dagger) \rho .
\end{equation}
Here $dN(t) \in \{0, 1\}$ is a point-process increment, equal to $1$ if a click occurs in $[t, t+dt)$ and $0$ otherwise. A click occurs with probability $dt\,\mathrm{Tr}(L \rho_c L^\dagger)$, so at most one click happens per time step, and the increments obey $dN\, dt = 0$ and, for several channels, $dN_k\, dN_j=dN_k \delta_{kj}$. The measured signal is the photocurrent
\begin{equation}
    I(t) := \frac{dN(t)}{dt},
\end{equation}
a train of spikes at the click times. Using Eqs.~\eqref{eq:G} and~\eqref{eq:H_superop}, the SME~\eqref{eq:SME} can be rewritten as
\begin{equation}\label{eq:nSME}
\begin{split}
d\rho_c(t) =\;& dt\,\mathcal{L}\rho_c(t) \\
&+ \left( dN(t) - dt\,\mathrm{Tr}(L\rho_cL^\dagger) \right)
\left( \frac{L\rho_cL^\dagger} {\mathrm{Tr}(L\rho_cL^\dagger)} -\rho_c(t) \right),
\end{split}
\end{equation}
where $\mathcal{L}(\boldsymbol{\cdot}) = -i[H, \boldsymbol{\cdot}] + \left( L \boldsymbol{\cdot} L^\dagger - \frac{1}{2} \{ L^\dagger L, \boldsymbol{\cdot} \} \right)$ is the usual Liouvillian. The first factor of the second term, $dN(t) - dt\,\mathrm{Tr}(L\rho_cL^\dagger)$, has zero mean. Averaging over all records therefore recovers the master equation, $\mathbb{E}[\rho_c(t)] = \rho(t)$, and gives $\mathbb{E}[dN(t)] = dt\, \mathrm{Tr}(L \rho L^\dagger)$. The average photocurrent is thus
\begin{equation}
    J(t) := \mathbb{E}[I(t)] = \text{Tr}(L \rho(t) L^\dagger).
\end{equation}
For several channels, each monitored by its own detector and counted with its own weight $\nu_k$, this becomes
\begin{equation}\label{eq:Average_Photocurrent_jump}
    J(t) = \sum_k \nu_k \mathrm{Tr}(L_k \rho(t) L_k^\dagger).
\end{equation}
With weights of both signs, such as $\nu_- = -1$ for emission and $\nu_+ = +1$ for absorption, $J(t)$ is no longer a rate of clicks but a net current: it is the absorption rate minus the emission rate, and it can be negative. For this reason, it should be read as a net photocurrent.
Real detectors miss some clicks. A finite efficiency $\eta_k$ can be included by splitting $L_k$ into a detected part $\sqrt{\eta_k}\, L_k$ and an undetected part $\sqrt{1-\eta_k}\, L_k$ that carries zero weight. Unless stated otherwise, we assume ideal detection, $\eta_k = 1$. The same average current follows from the tilted Liouvillian~\eqref{eq:Tilted_Liouvillian} as
\begin{equation}\label{eq:Average_Photocurrent}
    J(t) = \mathrm{Tr}[(-i \partial_\chi)\, \mathcal{L}_\chi \rho|_{\chi=0}],
\end{equation}
and inverting the Fourier transform~\eqref{eq_rho_chit} gives the full distribution of the counted charge,
\begin{equation} \label{eq:PDF}
    P(n, t) = \frac{1}{2 \pi} \int_{-\pi}^{\pi}\,e^{-i n \chi} \mathrm{Tr}(\rho_\chi(t)) \, d\chi.
\end{equation}
The integration range $[-\pi, \pi]$ applies when all $\nu_k$ are integers, so that $N(t)$ takes integer values; otherwise $\chi$ runs over the whole real line.

\subsubsection{Homodyne detection}

Photodetection is not the only way to monitor the output field. In homodyne detection the light emitted by the system is first mixed, on a beam splitter, with a strong coherent beam of well-defined phase, the local oscillator, and only then reaches the photodetector~\cite{wiseman1993quantum, gardiner2004quantum, wiseman2010quantum}. Formally this is a different unraveling of the same master equation. The GKSL equation is unchanged by the transformation
\begin{equation}
    L_k \to L_k + \alpha_k
\end{equation}
and
\begin{equation}
    H \to H - \frac{i}{2} \sum_k \left( \alpha_k^* L_k - \alpha_k L_k^\dagger \right),
\end{equation}
where $\alpha_k = |\alpha_k| e^{i\phi_k}$ is set by the amplitude and the phase of the local oscillator. A click now corresponds to the term $(L_k + \alpha_k)\rho (L_k + \alpha_k)^\dagger$, and the average current~\eqref{eq:Average_Photocurrent_jump} becomes
\begin{equation}
    J(t) = \sum_k \nu_k \left( \langle L_k^\dagger L_k \rangle + |\alpha_k| \langle x_k \rangle + |\alpha_k|^2 \right),
\end{equation}
with the quadrature operator $x_k = L_k e^{-i \phi_k} + L_k^\dagger e^{i \phi_k}$. The last term is a constant offset coming from the local oscillator. For large $|\alpha_k|$ the term $|\alpha_k| \langle x_k \rangle$ dominates over $\langle L_k^\dagger L_k \rangle$, so the current measures the quadrature $x_k$ instead of the jump rate. Subtracting the offset $|\alpha_k|^2$ from each click rate and dividing by $|\alpha_k|$ defines the diffusive current, whose average in this limit is the homodyne current
\begin{equation}\label{eq:Homodyne_Current}
   J_{\rm hom}(t) = \sum_{k} \nu_k \langle x_k \rangle.
\end{equation}
In this limit, the clicks are so frequent that the record becomes a continuous but noisy signal, and the conditional state follows a diffusive SME driven by Wiener noise instead of a jump process~\cite{wiseman1993quantum, wiseman2010quantum, landi2024current}. The phase $\phi_k$ of the local oscillator selects which quadrature is measured. 

The FCS construction carries over to homodyne detection, but now the integrated charge varies continuously. Its distribution $P(n,t)$ again follows from the inverse Fourier transform of $\mathrm{Tr}\,\rho_\chi(t)$, as in Eq.~\eqref{eq:PDF} but with $\chi$ integrated over the whole real line, and the tilted Liouvillian becomes
\begin{equation}
    \mathcal{L}_\chi \rho = \mathcal{L} \rho + i \chi \mathcal{H} \rho - \frac{\chi^2}{2} K_{\rm diff} \, \rho,
\end{equation}
where $\mathcal{H} \rho = \sum_k \nu_k \left( e^{-i \phi_k} L_k \rho + e^{i \phi_k} \rho L_k^\dagger \right)$ and $K_{\rm diff} = \sum_k \nu_{k}^2$. The term linear in $\chi$ gives the average current, $J_{hom} = \mathrm{Tr}(\mathcal{H}\rho)$. The term quadratic in $\chi$ describes the white noise of the measurement: since it is proportional to $\rho$ itself, it adds $-\chi^2 K_{\rm diff}\, t/2$ to the CGF and so contributes to the variance of the integrated current but to no higher cumulant.

\subsection{Models}
\label{sec:models}

\subsubsection{Single and two qubit SGAD model}
\label{sec:sgad_model}

A squeezed thermal bath is a non-equilibrium reservoir: its state is not a Gibbs state of the bath Hamiltonian, and besides its temperature $T$ it is characterized by a squeezing amplitude $r$ and a squeezing phase $\phi$, which make its fluctuations depend on the quadrature~\cite{manzano2016entropy, klaers2017squeezed}. Its correlations are time independent only in the frame rotating at the carrier frequency of the squeezing, which is the frame used below~\cite{gardiner2004quantum}.

We first consider a single qubit with transition frequency $\omega_0$, coupled through its dipole to a squeezed thermal bath. Under the Born-Markov and rotating-wave approximations, the bath acts on the qubit as the squeezed generalized amplitude damping (SGAD) channel, which extends the amplitude damping (AD) and generalized amplitude damping (GAD) channels to a squeezed bath~\cite{srikanth2008, banerjee2007phase, omkar2013dissipative, SB_book}. In addition, the qubit is driven by a weak coherent field whose frequency $\omega_L$ we take equal to the carrier frequency of the squeezing $\omega_s$. In the frame rotating at $\omega_L$, and within the rotating-wave approximation, the system Hamiltonian is $H_s = \frac{\Delta}{2}\sigma_z + \Omega\sigma_x$, where $\Delta = \omega_0 - \omega_L$ is the detuning and $\Omega$ the Rabi frequency. For a weak drive, $\Omega \ll \omega_0$, and broadband squeezing, the drive does not modify the dissipator~\cite{carmichael1987resonance, gardiner2004quantum}, and the reduced density matrix obeys~\cite{srikanth2008, banerjee2007phase}
\begin{equation}\label{eq:Single_Qubit_SGAD}
\begin{aligned}
\frac{d}{dt} \rho_S(t) &= -i\left[H_s, \rho_S(t)\right] \\
&\quad + \gamma_0 (N+1)\left(\sigma_- \rho_S(t) \sigma_+ - \frac{1}{2} \{ \sigma_+ \sigma_-, \rho_S(t) \} \right) \\
&\quad + \gamma_0 N \left( \sigma_+ \rho_S(t) \sigma_- - \frac{1}{2} \{ \sigma_- \sigma_+, \rho_S(t) \} \right) \\
&\quad - \gamma_0 M \sigma_+ \rho_S(t) \sigma_+ - \gamma_0 M^* \sigma_- \rho_S(t) \sigma_- .
\end{aligned}
\end{equation}
Here $\gamma_0$ is the spontaneous emission rate, and the bath's effect enters through
$N = N_{\rm th}\left(\cosh^2 r + \sinh^2 r\right) + \sinh^2 r$ and $M = -\frac{1}{2}\sinh(2r)\, e^{i\phi}\left(2N_{\rm th} + 1\right)$, where $N_{\rm th} = \left(e^{\omega_0/T} - 1\right)^{-1}$ is the thermal occupation~\cite{srikanth2008, omkar2013dissipative}. Note that $N$ is the squeezing-modified occupation, not the thermal one. The same combinations reappear in the two qubit collective decoherence model of Sec.~\ref{sec:collective_model} below. For $r = 0$ one has $N = N_{\rm th}$ and $M = 0$, and Eq.~\eqref{eq:Single_Qubit_SGAD} reduces to a qubit in a thermal bath (the GAD channel); $T = 0$ gives a squeezed vacuum, and $r = T = 0$ the ordinary vacuum (the AD channel). The terms proportional to $M$, $\sigma_+\rho_S\sigma_+$ and $\sigma_-\rho_S\sigma_-$, carry the phase sensitivity of the bath. They couple the coherence $\langle e|\rho_S|g\rangle$ to its complex conjugate, so that the two quadratures $\langle\sigma_x\rangle$ and $\langle\sigma_y\rangle$ decay at different rates~\cite{gardiner1986inhibition}. Since these terms are not of the form $L\rho_S L^\dagger$, they cannot be read as single quantum jumps. Equation~\eqref{eq:Single_Qubit_SGAD} can equivalently be written in diagonal Lindblad form~\cite{omkar2013dissipative},
\begin{equation}\label{eq:Bogoliuvob_Transformed_Single_Qubit_SGAD}
    \frac{d}{dt} \rho_S(t) = -i\left[H_s, \rho_S(t)\right] + \sum_{j=1}^{2} \left( R_j \rho_S(t) R_j^\dagger - \tfrac{1}{2}\{ R_j^\dagger R_j, \rho_S(t) \} \right),
\end{equation}
with $R_1 = \sqrt{\gamma_0 (N_{\rm th} + 1)}\, R$, $R_2 = \sqrt{\gamma_0 N_{\rm th}}\, R^\dagger$, and $R = \sigma_- \cosh r + e^{i\phi} \sigma_+ \sinh r$, a Bogoliubov transformation. At $T = 0$ the operator $R_2$ vanishes, and a single Lindblad operator $R$ describes the squeezed vacuum. The two forms give the same dynamics, but they suggest different choices of jump operators, $\sigma_\pm$ or $R_{1,2}$, which we use in Sec.~\ref{sec:sgad_results}.

The two-qubit SGAD model is the two-node network of Sec.~\ref{sec:heat_and_spin_currents} with squeezed baths. Two qubits with transition frequencies $\omega^{(1)}$ and $\omega^{(2)}$ interact through the $XX$ coupling of Eq.~\eqref{eq:network_hamiltonian}, and each qubit $i$ is coupled to its own squeezed thermal bath with temperature $T^{(i)}$, squeezing amplitude $r^{(i)}$ and phase $\phi^{(i)}$. We take both squeezed fields to have the same carrier frequency $\omega_s$ and work in the frame rotating at $\omega_s$. The $XX$ coupling conserves the number of excitations, so it is not changed by this transformation. Assuming each bath acts only on its own qubit, the dynamics is given by the local master equation
\begin{align}
    \frac{\partial \rho}{\partial t} &= -i[H, \rho] + \mathcal{D}^{(1)}(\rho) + \mathcal{D}^{(2)}(\rho), \label{eq:Two_Qubit_SGAD} \\
    H &= \sum_{i=1}^{2}\frac{\Delta^{(i)}}{2} \sigma_z^{(i)} + J_{12} \left( \sigma_y^{(1)} \sigma_y^{(2)} + \sigma_x^{(1)} \sigma_x^{(2)} \right), \nonumber \\
    \mathcal{D}^{(i)}(\rho) &= \sum_{j=1,2} \left( R_j^{(i)} \rho R_j^{(i)\dagger} - \frac{1}{2} \left\{ R_j^{(i)\dagger} R_j^{(i)}, \rho \right\} \right), \nonumber
\end{align}
where $\Delta^{(i)} = \omega^{(i)} - \omega_s$ and $\gamma^{(i)}$ is the spontaneous emission rate of qubit $i$. Each $\mathcal{D}^{(i)}$ is the single-qubit SGAD dissipator of Eq.~\eqref{eq:Bogoliuvob_Transformed_Single_Qubit_SGAD}, with $R_1^{(i)} = \sqrt{\gamma^{(i)} (N_{\rm th}^{(i)} + 1)}\, R^{(i)}$, $R_2^{(i)} = \sqrt{\gamma^{(i)} N_{\rm th}^{(i)}}\, R^{(i)\dagger}$, $R^{(i)} = \sigma_-^{(i)} \cosh r^{(i)} + e^{i\phi^{(i)}} \sigma_+^{(i)} \sinh r^{(i)}$, and $N_{\rm th}^{(i)} = \left(e^{\omega^{(i)}/T^{(i)}} - 1\right)^{-1}$. For $r^{(1)} = r^{(2)} = 0$ it reduces to the two-qubit thermal network of Ref.~\cite{devvrat_heat_current}. The frame transformation is generated by $\sigma_z^{(1)} + \sigma_z^{(2)}$, so it leaves the populations and the inter-qubit coherence $\langle \sigma_+^{(1)}\sigma_-^{(2)}\rangle$ unchanged, and the spin current of Eq.~\eqref{eq:spin_current} is the same in both frames. Local dissipators are well justified when the inter-qubit coupling is weak compared with the qubit frequencies, where they agree with exact solutions~\cite{hofer2017markovian}. They must, however, be combined with heat currents defined locally, as in Sec.~\ref{sec:heat_and_spin_currents}, because currents defined with the full Hamiltonian can give apparent violations of the second law~\cite{levy2014local, Landi2022}.

\subsubsection{Two-qubit collective decoherence model}
\label{sec:collective_model}

We next consider two identical qubits (two-level atoms) with transition frequency $\omega_0$ and transition dipole moment $\vec{\mu}$, located at $\vec{r}_1$ and $\vec{r}_2$, and coupled through the electric-dipole interaction to a common three-dimensional electromagnetic field prepared in a squeezed thermal state~\cite{lehmberg1970radiation, ficek2002entangled, banerjee2010squeezedthermal}. In contrast to the network of Sec.~\ref{sec:heat_and_spin_currents}, where every node has its own local reservoir, here both qubits interact with the same field, which mediates both a coherent coupling and correlated dissipation between them. Under the Born-Markov and rotating-wave approximations, and in the frame rotating at the carrier frequency $\omega_s = \omega_0$ of the squeezed field, the reduced dynamics is given by~\cite{ficek2002entangled, banerjee2010squeezedthermal} (see Appendix~\ref{app:collective_model} for details)
\begin{align}
    \frac{d\rho}{dt} = -i&\left[H_{\rm dd}, \rho\right]
    + \sum_{i, j = 1}^{2}\Gamma_{ij}\Big\{\left(N_e + 1\right)\mathcal{D}\big[S^-_j, S^-_i\big]
    + N_e\,\mathcal{D}\big[S^+_j, S^+_i\big] \nonumber \\
    &- M_e\,\mathcal{D}\big[S^+_j, S^-_i\big]
    - M_e^*\,\mathcal{D}\big[S^-_j, S^+_i\big]\Big\}\rho,
    \label{eq:collective_ME}
\end{align}
where $\mathcal{D}[A, B]\rho = A\rho B^\dagger - \frac{1}{2}\{B^\dagger A, \rho\}$, and $S^-_n = \ket{g_n}\bra{e_n}$ and $S^+_n = \ket{e_n}\bra{g_n}$ are the lowering and raising operators of qubit $n$ (identical to $\sigma^\mp_n$), with $S^z_n = \sigma^z_n/2$. The diagonal rates $\Gamma_{11} = \Gamma_{22} \equiv \Gamma$ are the single-qubit spontaneous emission rate, while $\Gamma_{12} = \Gamma_{21}$ describes collective (correlated) damping. The coherent part is the field-induced dipole-dipole interaction
\begin{equation}
    H_{\rm dd} = \Omega_{12}\left(S^+_1 S^-_2 + S^+_2 S^-_1\right)
    = \frac{\Omega_{12}}{2}\left(\sigma^x_1\sigma^x_2 + \sigma^y_1\sigma^y_2\right),
    \label{eq:dipole_dipole_H}
\end{equation}
which is precisely the $XX$ coupling $H_{12}$ of Eq.~\eqref{eq:network_hamiltonian} with $J_{12} = \Omega_{12}/2$. In the laboratory frame the free part $\omega_0\left(S^z_1 + S^z_2\right)$ restores the node Hamiltonians $H_k = \frac{\omega_0}{2}\sigma^z_k$. Since the transformation to the rotating frame is generated by $S^z_1 + S^z_2$, it leaves the populations and the coherence $\braket{S^+_1 S^-_2}$ unchanged; hence the node energies and the inter-qubit currents of Eqs.~\eqref{eq:heat_currents} and~\eqref{eq:spin_current} take the same values in both frames. The squeezed thermal field enters through~\cite{banerjee2010squeezedthermal}
\begin{align}
    N_e &= N_{\rm th}\left(\cosh^2 r + \sinh^2 r\right) + \sinh^2 r, \nonumber \\
    M_e &= -\frac{1}{2}\sinh(2r)\, e^{i\phi}\left(2N_{\rm th} + 1\right),
    \label{eq:Ne_Me}
\end{align}
where $N_{\rm th} = \left(e^{\omega_0/T} - 1\right)^{-1}$ is the thermal occupation at temperature $T$, and $r$ and $\phi$ are the squeezing amplitude and phase. For $r = 0$ one recovers a thermal bath ($N_e = N_{\rm th}$, $M_e = 0$), for $T = 0$ a squeezed vacuum, and for $r = T = 0$ the vacuum.

The collective parameters $\Gamma_{12} = \Gamma F(k_0 r_{12})$ and $\Omega_{12}$ depend on the ratio of the interqubit distance $r_{12} = |\vec{r}_1 - \vec{r}_2|$ to the resonant wavelength $\lambda_0 = 2\pi/k_0$, with $k_0 = \omega_0/c$, and on the dipole orientation $\hat{\mu}\cdot\hat{r}_{12}$ [see Eqs.~\eqref{eq:app_F} and~\eqref{eq:app_Omega12}]. Two regimes are relevant. (i) \textit{Independent decoherence}, $r_{12} \gtrsim \lambda_0$: both $\Gamma_{12}$ and $\Omega_{12}$ fall off at least as $(k_0 r_{12})^{-1}$ with oscillating sign (at $r_{12} = \lambda_0$, $|\Gamma_{12}|, |\Omega_{12}| \lesssim 0.12\,\Gamma$) and vanish as $k_0 r_{12}\gg 1$. Equation~\eqref{eq:collective_ME} then reduces to two independent copies of the undriven single-qubit SGAD master equation~\eqref{eq:Single_Qubit_SGAD}, with $(\gamma_0, N, M)\to(\Gamma, N_e, M_e)$. (ii) \textit{Collective decoherence}, $r_{12} \ll \lambda_0$: $F \to 1$, so that $\Gamma_{12}\to\Gamma$, while the near-field dipole-dipole coupling grows as $\Omega_{12} \simeq \frac{3\Gamma}{4}\left[1 - 3(\hat{\mu}\cdot\hat{r}_{12})^2\right](k_0 r_{12})^{-3}$. Equation~\eqref{eq:collective_ME} decomposes into a symmetric and an antisymmetric decay channel with rates $\Gamma \pm \Gamma_{12}$ [Eq.~\eqref{eq:app_lindblad_form}]; in the vacuum these are the decay rates of the superradiant and subradiant states $\ket{s/a} = \left(\ket{e_1 g_2} \pm \ket{g_1 e_2}\right)/\sqrt{2}$~\cite{ficek2002entangled}. In the strict limit $\Gamma_{12} = \Gamma$ the state $\ket{a}$ decouples from the field and is stationary, so that the steady state of Eq.~\eqref{eq:collective_ME} is no longer unique; we therefore work at small but finite $k_0 r_{12}$.

In Sec.~\ref{sec:dynamics}, the heat and spin currents and the photocurrent are studied for all three models above. A fourth model, the weak-coupling spin-boson model, in which the bath has memory and the master equation is not of GKSL form with positive rates, is treated in Appendix~\ref{app:wcsb_model}; there we compute only the heat and spin currents.

\section{Dynamics of the Currents}
\label{sec:dynamics}
In this section we apply the tools of Secs.~\ref{sec:heat_and_spin_currents} and~\ref{sec:fcs} to the models discussed in Sec.~\ref{sec:models}. For each model we look at two kinds of currents. The first are the heat and the spin currents. They tell us how the energy and the spin $\braket{\sigma^z}$ of a qubit change because of a bath or of another qubit. The second are the detector currents. In photodetection the detector counts the quanta that go into and out of the bath, which gives the photocurrent, and in homodyne detection it records a smooth but noisy signal, the homodyne current. These detector currents are found from the tilted Liouvillian, Eq.~\eqref{eq:Tilted_Liouvillian}. Our main aim is to find out when, and how, the average detector current is linked to the heat and spin currents. We go from simple to more complex models. Section~\ref{sec:sgad_results} treats the SGAD model with one and with two qubits, and Sec.~\ref{sec:collective_results} the two-qubit collective decoherence model. The heat and spin currents of the weak-coupling spin-boson model are discussed in Appendix~\ref{app:wcsb_model}.

\subsection{SGAD model}
\label{sec:sgad_results}
We start with the SGAD model of Sec.~\ref{sec:sgad_model}. In Sec.~\ref{sec:sgad_single} one driven qubit is coupled to one squeezed thermal bath, and in Sec.~\ref{sec:sgad_two} two coupled qubits each have their own squeezed thermal bath. 

\subsubsection{Single-qubit system}
\label{sec:sgad_single}
We first study one driven qubit coupled to one squeezed thermal bath. Its dynamics is given by Eq.~\eqref{eq:Single_Qubit_SGAD} or, in the equivalent Bogoliubov form, by Eq.~\eqref{eq:Bogoliuvob_Transformed_Single_Qubit_SGAD}. In all figures the qubit starts in its ground state, $\rho(0) = \ket{g}\bra{g}$. We first look at the heat and spin currents, and then at the currents recorded by a detector.

\textit{Heat and spin currents.}---The spin current is the rate of change of the magnetization of the qubit, $J_s = \frac{d}{dt}\langle \sigma_z \rangle$, and the heat current is the rate of change of its energy, $J_q = \frac{d}{dt}\langle H_s \rangle$, both in the rotating frame. From Eq.~\eqref{eq:Single_Qubit_SGAD} we find (see Appendix~\ref{app:sgad_currents} for the derivation)
\begin{align}
    J_s &= 2\Omega\langle\sigma_y\rangle - \gamma_0\left[1 + (2N_{\rm th}+1)\cosh(2r)\,\langle\sigma_z\rangle\right], \label{eq:sgad1_Js}\\
    J_q &= -\frac{\gamma_0\Delta}{2}\left[1 + (2N_{\rm th}+1)\cosh(2r)\,\langle\sigma_z\rangle\right] \nonumber\\
    &\quad - \frac{\gamma_0\Omega}{2}\,(2N_{\rm th}+1)\, X_\phi, \label{eq:sgad1_Jq}
\end{align}
where
\begin{equation}
    X_\phi = \cosh(2r)\langle\sigma_x\rangle - \sinh(2r)\left[\cos\phi\,\langle\sigma_x\rangle - \sin\phi\,\langle\sigma_y\rangle\right].
\end{equation}
The spin current has two parts. The drive term $2\Omega\langle\sigma_y\rangle$ moves population between the two levels, and the second term is the effect of the bath. The heat current contains only bath terms, because the Hamiltonian part of the evolution does not change $\langle H_s\rangle$. In the formula for $J_s$ the squeezing appears only through $\cosh(2r)$, which acts like a larger bath occupation (the expectation values themselves still depend on $r$ and $\phi$). The heat current also depends on the squeezing phase $\phi$ through $X_\phi$, because the drive picks out a direction in the $x$--$y$ plane of the Bloch sphere. If we keep only the qubit term $\frac{\Delta}{2}\sigma_z$ of $H_s$, its energy changes at the rate $\frac{\Delta}{2}J_s$. This is the same factor between heat and spin currents as in Eq.~\eqref{eq:heat_spin_relation}, with the qubit frequency replaced by the detuning of the rotating frame. The two energy currents differ by the energy stored in the drive term, $J_q = \frac{\Delta}{2}J_s + \Omega\frac{d}{dt}\langle\sigma_x\rangle$.

\begin{figure}
    \centering
    \includegraphics[width=\linewidth]{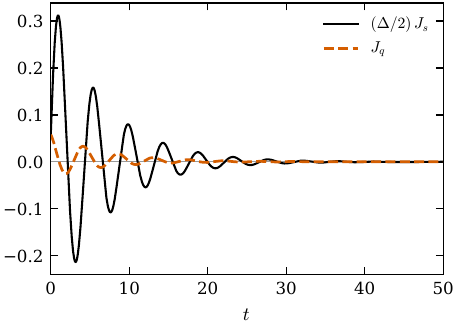}
        \caption{Spin and heat currents of the driven qubit in a squeezed thermal bath, starting from the ground state. Solid line: $\frac{\Delta}{2}J_s$, with the spin current $J_s$ of Eq.~\eqref{eq:sgad1_Js}; dashed line: heat current $J_q$, Eq.~\eqref{eq:sgad1_Jq}. The two curves start at the same value and differ by $\Omega\frac{d}{dt}\langle\sigma_x\rangle$, the rate of change of the energy in the drive term. Both oscillate at the generalized Rabi frequency $\sqrt{\Delta^2 + 4\Omega^2}$, decay on a time scale set by $1/\gamma_0$, and vanish in the steady state. Parameters: $\Delta = 1$, $\Omega = 0.5$, $\gamma_0 = 0.1$, $N_{\rm th} = 0.2$, $r = \phi = 0.5$.}
    \label{fig:sgad1_currents}
\end{figure}
Figure~\ref{fig:sgad1_currents} compares the heat current $J_q$ with $\frac{\Delta}{2}J_s$, where $J_s$ is the spin current. Both oscillate at the generalized Rabi frequency $\sqrt{\Delta^2 + 4\Omega^2}$ and decay on a time scale set by $1/\gamma_0$. At $t = 0$ the qubit is in its ground state, so the bath can only excite it, and the two curves start at the same value, $J_q(0) = \frac{\Delta}{2}J_s(0) = \gamma_0 N\Delta > 0$. They then separate: $\frac{\Delta}{2}J_s$ oscillates more strongly than $J_q$, and the two curves are shifted in phase. The difference, $J_q - \frac{\Delta}{2}J_s = \Omega\frac{d}{dt}\langle\sigma_x\rangle$, is the rate of change of the energy in the drive term $\Omega\sigma_x$ of $H_s$, see Appendix~\ref{app:sgad_currents} for derivation. Its large coherent part, $-\Delta\Omega\langle\sigma_y\rangle$, only moves energy between the two terms of $H_s$. It is therefore responsible for the oscillation with large amplitudes of $J_s$ in Fig.~\ref{fig:sgad1_currents} in contrast to $J_q$, where this term is absent. In the steady state both currents vanish. The drive term in $J_s$ is then exactly balanced by the bath term.

\textit{Which jumps does a detector see?}---Eqs.~\eqref{eq:Single_Qubit_SGAD} and~\eqref{eq:Bogoliuvob_Transformed_Single_Qubit_SGAD} give the same density matrix $\rho(t)$, and hence the same $J_s$ and $J_q$. They are not equivalent, however, once we ask what a photodetector records. In photodetection each term of the form $L\rho L^\dagger$ is a click, and the remaining terms describe the evolution between clicks (Sec.~\ref{sec:fcs}). Between clicks the state must evolve as $e^{-iH_{\rm eff}t}\rho\, e^{iH_{\rm eff}^\dagger t}$ (and then be normalized). This form keeps every conditional state a valid density matrix and every probability non-negative~\cite{wiseman2010quantum, Breuer_book}.

To see what this implies, write the dissipator of Eq.~\eqref{eq:Single_Qubit_SGAD} as $\sum_{j,l} K_{jl}\big(v_j\rho v_l^\dagger - \frac{1}{2}\{v_l^\dagger v_j, \rho\}\big)$, with $v_1 = \sigma_-$, $v_2 = \sigma_+$ and
\begin{equation}\label{eq:sgad1_K}
    K = \gamma_0\begin{pmatrix} N+1 & -M^* \\ -M & N \end{pmatrix}.
\end{equation}
The diagonal elements give the single-photon terms, emission $\sigma_-\rho\sigma_+$ and absorption $\sigma_+\rho\sigma_-$. The off-diagonal elements give the terms $\sigma_+\rho\sigma_+$ and $\sigma_-\rho\sigma_-$. They come from the two-photon correlation, such as $\langle b\, b\rangle$ of the squeezed bath, where $b$ annihilates a bath photon, and they have no counterpart in a thermal bath~\cite{gardiner1986inhibition, dalton1999atoms}. A set of jump operators $L_k = \sum_j u_{kj} v_j$ describes a valid detection scheme only if $\sum_k L_k\rho L_k^\dagger$ reproduces all four elements of $K$. The natural guess, to count $\sigma_-$ and $\sigma_+$ as emission and absorption clicks, reproduces only the diagonal of $K$. The leftover $M$-terms then have to be put into the evolution between clicks, which no longer has the form $e^{-iH_{\rm eff}t}\rho\,e^{iH_{\rm eff}^\dagger t}$. Appendix~\ref{app:sgad_methodA} shows what goes wrong: the probability of seeing no click becomes negative, and the conditional state leaves the Bloch ball (Fig.~\ref{fig:sgad1_methodA}). Therefore, this method does not describe any detector, even though its average current looks reasonable. With the operators $R_1$ and $R_2$ of Eq.~\eqref{eq:Bogoliuvob_Transformed_Single_Qubit_SGAD}, instead, $\sum_k R_k\rho R_k^\dagger$ reproduces all four elements of $K$ (Appendix~\ref{app:sgad_currents}). This is possible because ${\rm Tr}\,K>0$ and $\det K=\gamma_0^2N_{\rm th}(N_{\rm th}+1)\ge0$, so that $K$ is positive semidefinite. So the two master equations generate the same dynamics, but of the two treatments of photodetection only the one with $R_1$ and $R_2$ as jump operators is correct.

Two-photon terms of this kind have received little attention in studies of counting statistics. Quantum-jump simulations of squeezed reservoirs were introduced early on~\cite{MonteCarlo_by_Gardiner}, and jump operators of the Bogoliubov form $R$ and $R^\dagger$ have been used to define entropy production in squeezed reservoirs~\cite{manzano2016entropy, manzano2018maxwell}. Studies of full counting statistics with squeezed baths have mostly counted the exchanged energy with two-point measurements~\cite{agarwalla2017quantum, yadalam2022counting}, and it was noted there that squeezing can lead to negative probabilities if it is not treated properly~\cite{yadalam2022counting}. To the best of our knowledge, we are not aware of a study of the full counting statistics of the photodetection current of a qubit after the Bogoliubov transformation of Eq.~\eqref{eq:Bogoliuvob_Transformed_Single_Qubit_SGAD}, which is what we present here.

\textit{Physical picture of $R_1$ and $R_2$.}---Why is $R = (\sigma_-\cosh r + e^{i\phi}\sigma_+\sinh r)$ the right jump operator? Consider first a squeezed vacuum, $T = 0$. In a broadband squeezed vacuum the photons are created in pairs, with frequencies placed symmetrically around the carrier frequency. For one such pair of modes, $b_1$ and $b_2$, the squeezed vacuum $\ket{\xi}$ obeys $(b_1\cosh r + e^{i\phi} b_2^\dagger \sinh r)\ket{\xi} = 0$~\cite{gardiner2004quantum}. Hence $b_1\ket{\xi} \propto b_2^\dagger\ket{\xi}$: taking a photon out of one mode leaves the field in the same state as adding a photon to its partner mode. So when the qubit gives a photon to the field ($\sigma_-$) or takes one from it ($\sigma_+$), the field can end up in the same state, and the two events cannot be told apart, even in principle. Their amplitudes then add, and the qubit is acted on by the superposition $\sigma_-\cosh r + e^{i\phi}\sigma_+\sinh r = R$ (the relative sign depends on the phase convention of the qubit--field coupling; it agrees with Eq.~\eqref{eq:Bogoliuvob_Transformed_Single_Qubit_SGAD} for the convention used here). This is why at $T = 0$ a single jump operator $R$ is enough, and why $\det K = 0$ there. At finite temperature the bath also contains thermal photons, which do not come in pairs. They make emission and absorption partly distinguishable, and we get two jump operators, $R_1 \propto R$ with weight $N_{\rm th}+1$ and $R_2 \propto R^\dagger$ with weight $N_{\rm th}$. This is exactly the thermal-bath structure of Ref.~\cite{landi2024current}, with $\sigma_-$ replaced by $R$. In this sense, $R_1$ and $R_2$ describe the emission and absorption of Bogoliubov quanta, i.e., the correlated emission and absorption of photons in the squeezed bath~\cite{manzano2016entropy}.

There is also a simple way to see these clicks, at least in principle. Input--output theory relates the field leaving the qubit to the field arriving at it, $b_{\rm out}(t) = b_{\rm in}(t) + \sqrt{\gamma_0}\,\sigma_-(t)$~\cite{gardiner1985input, gardiner2004quantum}. This relation is best known from spontaneous emission, where $b_{\rm in}$ is in its vacuum state, but it holds for any state of the incoming field. For the broadband squeezed thermal bath, $\langle b_{\rm in}^\dagger(t)\, b_{\rm in}(t')\rangle = N\,\delta(t-t')$ and $\langle b_{\rm in}(t)\, b_{\rm in}(t')\rangle = M\,\delta(t-t')$, with $N$ and $M$ as in Eq.~\eqref{eq:Single_Qubit_SGAD}~\cite{gardiner2004quantum}. Suppose that, before detection, the outgoing field passes through an ideal broadband phase-sensitive amplifier that undoes the squeezing, i.e., maps $b \to c = b\cosh r + e^{i\phi}b^\dagger\sinh r$. Because this map is linear, the detector sees
\begin{equation}\label{eq:sgad1_cout}
    c_{\rm out}(t) = c_{\rm in}(t) + \sqrt{\gamma_0}\,R(t).
\end{equation}
The new input field obeys the same commutation relation as before, $[c_{\rm in}(t), c_{\rm in}^\dagger(t')] = \delta(t-t')$, and a short calculation with the above $N$ and $M$ gives $\langle c_{\rm in}^\dagger(t)\, c_{\rm in}(t')\rangle = N_{\rm th}\,\delta(t-t')$ and $\langle c_{\rm in}(t)\, c_{\rm in}(t')\rangle = 0$. In other words, a squeezed thermal bath is a thermal bath with occupation $N_{\rm th}$ to which squeezing has been applied, and the amplifier simply removes this squeezing again. The qubit then looks like a two-level system with lowering operator $R$ coupled to a thermal bath, which is exactly the structure of Eq.~\eqref{eq:Bogoliuvob_Transformed_Single_Qubit_SGAD}. At $T = 0$ the field $c_{\rm in}$ is in its vacuum state, and Eq.~\eqref{eq:sgad1_cout} has the same form as for spontaneous emission, with $\sigma_-$ replaced by $R$; counting the photons of $c_{\rm out}$ then gives exactly the jumps of $R$. At $T > 0$ the detector also registers thermal quanta of $c_{\rm in}$ that never interacted with the qubit. As for an ordinary thermal bath, $R_1$ and $R_2$ clicks then describe the emission and absorption of Bogoliubov quanta by the qubit, and the absorption events have to be inferred from the change they leave in the environment (Sec.~\ref{sec:fcs}).

\textit{Photocurrent.}---Following the detection scheme above, we call $J_{\rm ph}$ the net photocurrent. The photons it counts are those registered after the amplifier has removed the squeezing, that is, the Bogoliubov quanta of the original field, and not the photons of the squeezed light itself. As for a thermal bath, it is a net count: emission ($R_1$) and absorption ($R_2$) clicks enter with opposite signs, so $J_{\rm ph}$ is the net rate at which the qubit absorbs Bogoliubov quanta from the bath. For $r = 0$, $R = \sigma_-$, and $J_{\rm ph}$ reduces to the usual net excitation current of a qubit in a thermal bath~\cite{landi2024current}. We count $R_1$ clicks with weight $\nu_1 = -1$ and $R_2$ clicks with $\nu_2 = +1$. The tilted Liouvillian, Eq.~\eqref{eq:Tilted_Liouvillian}, is then
\begin{equation}\label{eq:sgad1_Lchi_B}
\begin{split}
    \mathcal{L}_\chi\rho ={}& -i[H_s,\rho] + e^{-i\chi}R_1\rho R_1^\dagger + e^{i\chi}R_2\rho R_2^\dagger \\
    &- \frac{1}{2}\left\{R_1^\dagger R_1 + R_2^\dagger R_2, \rho\right\},
\end{split}
\end{equation}
and Eq.~\eqref{eq:Average_Photocurrent} gives the average photocurrent
\begin{equation}\label{eq:sgad1_Jph}
\begin{split}
    J_{\rm ph} &= \gamma_0 N_{\rm th}\langle R R^\dagger\rangle - \gamma_0(N_{\rm th}+1)\langle R^\dagger R\rangle \\
    &= -\frac{\gamma_0}{2}\left[\cosh(2r) + (2N_{\rm th}+1)\langle\sigma_z\rangle\right],
\end{split}
\end{equation}
where we used $R^\dagger R = (\cosh^2(r)\,\sigma_+\sigma_- + \sinh^2(r)\,\sigma_-\sigma_+)$ and $RR^\dagger = (\cosh^2(r)\,\sigma_-\sigma_+ + \sinh^2(r)\,\sigma_+\sigma_-)$. Comparing with Eqs.~\eqref{eq:sgad1_Js} and~\eqref{eq:sgad1_Jq}, the heat and spin currents are linked to the photocurrent by
\begin{equation}\label{eq:sgad1_relations}
\begin{split}
    J_s &= 2\Omega\langle\sigma_y\rangle + 2J_{\rm ph} + 2\gamma_0\sinh^2 r\left[1 - (2N_{\rm th}+1)\langle\sigma_z\rangle\right], \\
    J_q &= \Delta\cosh(2r)\, J_{\rm ph} + \frac{\gamma_0\Delta}{2}\sinh^2(2r) - \frac{\gamma_0\Omega}{2}(2N_{\rm th}+1)\,X_\phi .
\end{split}
\end{equation}
For $r = 0$ the extra terms vanish, and we recover the thermal-bath relations $J_s = 2\Omega\langle\sigma_y\rangle + 2 J_{\rm ph}$ and $J_q = \Delta J_{\rm ph} - \frac{\gamma_0\Omega}{2}(2N_{\rm th}+1)\langle\sigma_x\rangle$: every counted click then changes $\langle\sigma_z\rangle$ by $2$ and the energy by $\Delta$. With squeezing, clicks and qubit flips no longer match one to one. The operator $R_1$ takes $\ket{e}$ to $\ket{g}$, but it also takes $\ket{g}$ to $\ket{e}$ (with amplitude $e^{i\phi}\sinh r$). A click counted as an ``emission'' can therefore raise the qubit. The extra terms, proportional to $\sinh^2 r$, measure this mismatch.

\begin{figure}
    \centering
    \includegraphics[width=\linewidth]{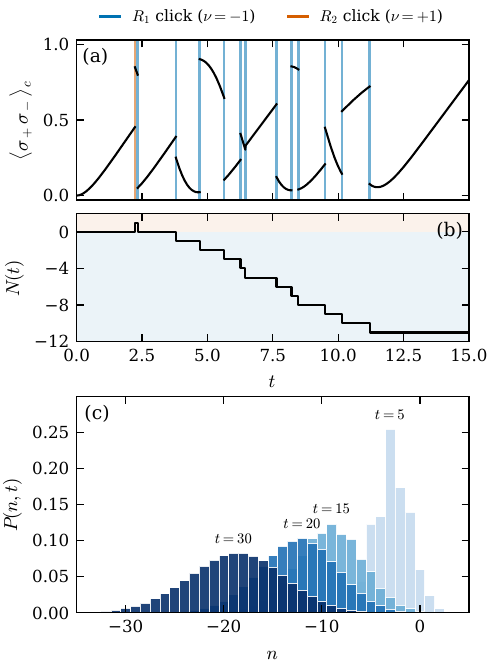}
    \caption{Photodetection with the jump operators $R_1$ and $R_2$. (a) Excited-state population $\langle\sigma_+\sigma_-\rangle_c$ of the conditional state along one quantum trajectory. Vertical lines mark clicks of $R_1$ (blue, counted with $\nu_1 = -1$) and $R_2$ (orange, $\nu_2 = +1$). (b) Counted charge $N(t)$ for the same trajectory. (c) Distribution $P(n,t)$ of the counted charge at $t = 5, 15, 20, 30$ (light to dark), from Eqs.~\eqref{eq:PDF} and~\eqref{eq:sgad1_Lchi_B}. Parameters: $\Delta = 0$, $\gamma_0 = 1$, $N_{\rm th} = 0.2$, $r = \phi = 0.5$, with $\Omega = 0.5$ in (a,b) and $\Omega = 1$ in (c). Trajectories are generated with the waiting-time (Monte Carlo wave-function) method with time step $10^{-3}$; the average of $N(t)$ over $10^3$ trajectories agrees with $\int_0^t J_{\rm ph}\,dt'$ within statistical error.}
    \label{fig:sgad1_photodetection}
\end{figure}
In the steady state we find
\begin{equation}\label{eq:sgad1_Jph_ss}
\begin{split}
    J_{\rm ph} = -\frac{\gamma_0}{2Q}&\Big\{(4\Delta^2 + \Gamma^2)\sinh^2(2r) \\
    &+ 8\Omega^2\cosh(2r)\left[\cosh(2r) - \sinh(2r)\cos\phi\right]\Big\},
\end{split}
\end{equation}
with $\Gamma = \gamma_0(2N_{\rm th}+1)$ and $Q = \cosh(2r)\left(4\Delta^2 + \Gamma^2 + 8\Omega^2\right) - 8\Omega^2\sinh(2r)\cos\phi$. For $r = 0$ this reduces to $J_{\rm ph} = -4\gamma_0\Omega^2/(4\Delta^2 + \Gamma^2 + 8\Omega^2)$, the result for a driven qubit in a thermal bath~\cite{landi2024current}. A new feature appears without drive. For $\Omega = 0$ the steady state has $J_s = J_q = 0$, yet
\begin{equation}\label{eq:sgad1_Jph_undriven}
    J_{\rm ph}\big|_{\Omega = 0} = -\frac{\gamma_0}{2}\,\frac{\sinh^2(2r)}{\cosh(2r)} \neq 0,
\end{equation}
which vanishes for zero squeezing. 
There are more $R_1$ clicks than $R_2$ clicks even though no energy flows. To see why, note that both jump operators can lower and raise the qubit. An $R_1$ click lowers the qubit (through the $\sigma_-$ part of $R$), and a reversed one raises it (through the $\sigma_+$ part, with amplitude $\sinh r$); for $R_2 \propto R^\dagger$ it is the other way round. Without drive, the bath in the steady state raises the qubit as often as it lowers it. The imbalance between normal $R_1$ and $R_2$ clicks must then equal the imbalance between reversed ones, and the counted current is set by the reversed clicks alone,
\begin{equation}\label{eq:sgad1_reversed_clicks}
    J_{\rm ph}\big|_{\Omega = 0} = -2\gamma_0\sinh^2 r\left[(N_{\rm th}+1)\rho_{gg} - N_{\rm th}\rho_{ee}\right],
\end{equation}
which equals Eq.~\eqref{eq:sgad1_Jph_undriven}. Reversed $R_1$ clicks win because they have the larger weight, $N_{\rm th}+1 > N_{\rm th}$, and act on the larger population, $\rho_{gg} > \rho_{ee}$. Such a net current of clicks without any flow of energy is possible because the detector counts Bogoliubov quanta, not qubit excitations. In the detection picture above, the light leaving the qubit carries more Bogoliubov quanta than the light coming in, while the number of photons in the squeezed light, counted before the amplifier, is unchanged. After the amplifier, these extra Bogoliubov quanta are extra photons, and their clicks make up $J_{\rm ph}$. The qubit partly destroys the squeezing of the light it scatters. The photocurrent is therefore not simply a heat or spin current in disguise; Eq.~\eqref{eq:sgad1_relations} states exactly how they differ.

\begin{figure}
    \centering
    \includegraphics[width=\linewidth]{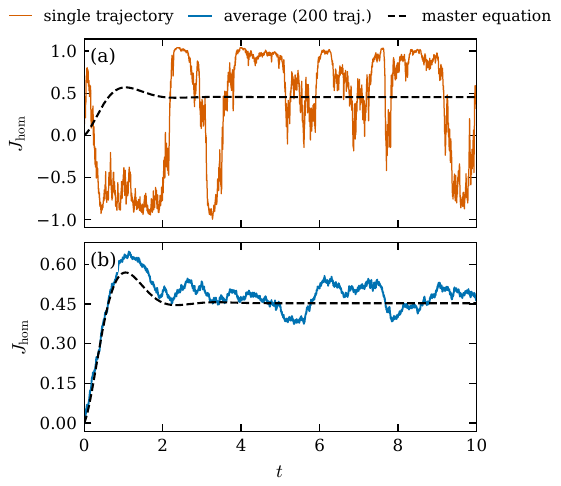}
    \caption{Homodyne current with the jump operators $R_1$ and $R_2$, Eq.~\eqref{eq:sgad1_Jhom}, with local-oscillator phases $\phi_k = 0$. (a) Conditional current $\sum_k\nu_k\langle x_k\rangle_c$ for one trajectory (orange) and the master-equation result (dashed). (b) Average over $200$ trajectories (blue) and the master-equation result (dashed). Parameters: $\Delta = 2$, $\Omega = \gamma_0 = 1$, $N_{\rm th} = 0.2$, $r = \phi = 0.5$. The diffusive stochastic master equation is integrated with the positivity-preserving scheme of Ref.~\cite{rouchon2015efficient} with time step $10^{-3}$.}
    \label{fig:sgad1_homodyne}
\end{figure}
Figure~\ref{fig:sgad1_photodetection} shows the photodetection record. Between clicks, the excited-state population $\langle\sigma_+\sigma_-\rangle_c$ of the conditional state changes smoothly under the drive [Fig.~\ref{fig:sgad1_photodetection}(a)]. At a click it jumps, but, unlike for a thermal bath, not to exactly $0$ or $1$. After an $R_1$ click the population becomes $\sinh^2(r)\,\rho_{gg}/(\cosh^2(r)\,\rho_{ee} + \sinh^2(r)\,\rho_{gg})$, where $\rho_{ee}$ and $\rho_{gg}$ are the populations just before the click. The counted charge $N(t)$ [Fig.~\ref{fig:sgad1_photodetection}(b)] mostly goes down, because $R_1$ clicks are more frequent. Its distribution $P(n,t)$, obtained from Eqs.~\eqref{eq:PDF} and~\eqref{eq:sgad1_Lchi_B}, moves to negative $n$ and becomes broader with time [Fig.~\ref{fig:sgad1_photodetection}(c)]. Its mean equals $\int_0^t J_{\rm ph}\,dt'$, which at long times grows as $J_{\rm ph}t$, with the steady-state value of Eq.~\eqref{eq:sgad1_Jph_ss}.

\textit{Homodyne current.}---For homodyne detection of the same two channels, with local-oscillator phases $\phi_k = 0$, Eq.~\eqref{eq:Homodyne_Current} gives
\begin{equation}\label{eq:sgad1_Jhom}
\begin{split}
    J_{\rm hom} &= \left[\sqrt{\gamma_0 N_{\rm th}} - \sqrt{\gamma_0(N_{\rm th}+1)}\right]\langle R + R^\dagger\rangle,
\end{split}
\end{equation}
where $\langle R + R^\dagger\rangle = \left(\cosh r + \sinh r\cos\phi\right)\langle\sigma_x\rangle - \sinh r\sin\phi\,\langle\sigma_y\rangle$. The detector thus measures a quadrature of the qubit dipole that is rotated and stretched by the squeezing. Figure~\ref{fig:sgad1_homodyne} shows that the conditional current along a single trajectory, $\sum_k\nu_k\langle x_k\rangle_c$, is noisy and switches between values close to $\pm 1$: the measurement pushes the qubit towards states with a definite value of the measured quadrature. The average over many trajectories follows the master-equation result. All conditional states in Figs.~\ref{fig:sgad1_photodetection} and~\ref{fig:sgad1_homodyne} remain valid density matrices.

\subsubsection{Two-qubit system}
\label{sec:sgad_two}
\begin{figure}
    \centering
    \includegraphics[width=\linewidth]{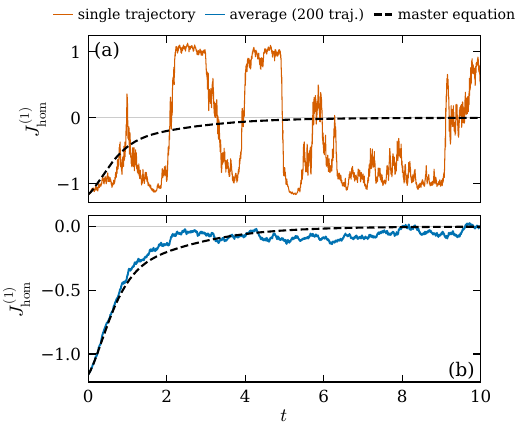}
    \caption{Homodyne current of detector $1$, Eq.~\eqref{eq:sgad2_Jhom}, with local-oscillator phases $\phi_k = 0$, for qubit $1$ starting in $\ket{+}$ and qubit $2$ in $\ket{g}$. Both baths are monitored. (a) Conditional current for one trajectory (orange) and the master-equation result (dashed). (b) Average over $200$ trajectories (blue) and the master-equation result (dashed). Parameters: $\Delta^{(i)} = \gamma^{(i)} = 1$, $J_{12} = 0.7$, $N_{\rm th}^{(1)} = 0.1$, $N_{\rm th}^{(2)} = 0.8$, $r^{(i)} = \phi^{(i)} = 0.5$. The diffusive stochastic master equation is integrated with the positivity-preserving scheme of Ref.~\cite{rouchon2015efficient} with time step $10^{-3}$.}
    \label{fig:sgad2_homodyne}
\end{figure}

We now turn to two coupled qubits, each with its own squeezed thermal bath, Eq.~\eqref{eq:Two_Qubit_SGAD}. Here, the drive is absent as the two-qubit system naturally leads to non-zero currents. Both qubits start in their ground states, $\rho(0) = \ket{gg}\bra{gg}$, except in \cref{fig:sgad2_homodyne}. Further, bath $2$ has the larger thermal occupation, $N_{\rm th}^{(2)} > N_{\rm th}^{(1)}$. Heat and spin can then flow from bath $2$, through the two qubits, into bath $1$. As for one qubit, we first look at the heat and spin currents, and then at the currents recorded by detectors.

\textit{Heat and spin currents.}---The spin current from qubit $2$ to qubit $1$ is given by Eq.~\eqref{eq:spin_current},
$j_{2,1} = 2J_{12}\langle\sigma_y^{(1)}\sigma_x^{(2)} - \sigma_x^{(1)}\sigma_y^{(2)}\rangle$. The spin current into qubit $i$ from its bath, which we call $\mathcal{B}_i$, is the change of $\langle\sigma_z^{(i)}\rangle$ caused by that bath, $j_{\mathcal{B}_i i} = \mathrm{Tr}\left[\sigma_z^{(i)}\mathcal{D}^{(i)}(\rho)\right]$. The magnetization of each qubit then obeys a simple balance,
\begin{equation}\label{eq:sgad2_balance}
\begin{split}
    \frac{d}{dt}\langle\sigma_z^{(1)}\rangle &= j_{2,1} + j_{\mathcal{B}_1 1}, \\
    \frac{d}{dt}\langle\sigma_z^{(2)}\rangle &= -j_{2,1} + j_{\mathcal{B}_2 2}.
\end{split}
\end{equation}
The $XX$ coupling only moves spin from one qubit to the other, so $j_{2,1}$ enters the two equations with opposite signs. Each bath acts on its qubit exactly as in the single-qubit model, and the bath term of Eq.~\eqref{eq:sgad1_Js} gives
\begin{equation}\label{eq:sgad2_jB}
    j_{\mathcal{B}_i i} = -\gamma^{(i)}\left[1 + \left(2N_{\rm th}^{(i)} + 1\right)\cosh\left(2r^{(i)}\right)\langle\sigma_z^{(i)}\rangle\right].
\end{equation}
The terms of $\mathcal{D}^{(i)}$ that depend on the squeezing phase do not change $\langle\sigma_z^{(i)}\rangle$, so $\phi^{(i)}$ does not appear here. The heat currents follow from Eq.~\eqref{eq:heat_currents} with the node Hamiltonians $H_i = \frac{\Delta^{(i)}}{2}\sigma_z^{(i)}$ of the rotating frame. Since $H_i$ is proportional to $\sigma_z^{(i)}$, every heat current is $\Delta^{(i)}/2$ times the spin current,
\begin{equation}\label{eq:sgad2_heat}
    \mathcal{J}_{21} = \frac{\Delta^{(1)}}{2}\, j_{2,1}, \qquad
    \mathcal{J}_{\mathcal{B}_i i} = \frac{\Delta^{(i)}}{2}\, j_{\mathcal{B}_i i},
\end{equation}
at all times. This is Eq.~\eqref{eq:heat_spin_relation}, with the detuning $\Delta^{(i)}$ in place of the qubit frequency. Unlike the driven single qubit of Sec.~\ref{sec:sgad_single}, there is no drive term to store energy, so here heat and spin currents carry the same information. The populations, and with them all spin currents, are the same in the rotating and in the laboratory frame (Sec.~\ref{sec:sgad_model}). The heat currents in the laboratory frame therefore follow from Eq.~\eqref{eq:sgad2_heat} by replacing $\Delta^{(i)}$ with $\omega^{(i)}$. In the steady state the left-hand sides of Eq.~\eqref{eq:sgad2_balance} vanish, which gives Kirchhoff's law~\eqref{eq:kirchhoff} at each qubit,
$j_{\mathcal{B}_2 2} = j_{2,1} = -j_{\mathcal{B}_1 1}$: the same spin current goes from bath $2$ into qubit $2$, from qubit $2$ to qubit $1$, and from qubit $1$ into bath $1$.

\begin{figure}
    \centering
    \includegraphics[width=\linewidth]{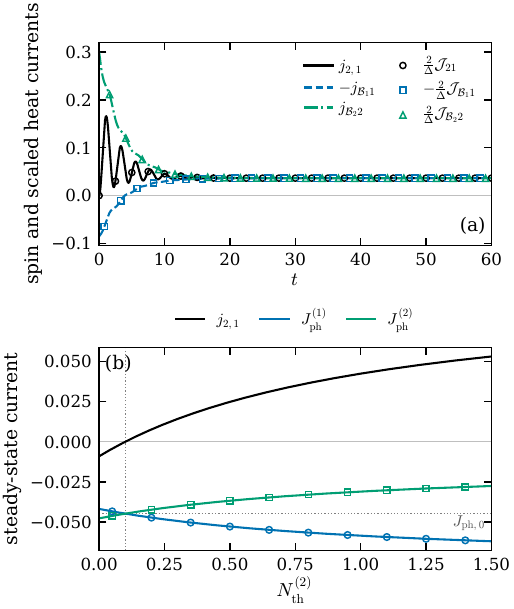}
    \caption{Currents of the two-qubit SGAD model. (a) Spin currents starting from $\ket{gg}$ (lines): $j_{2,1}$ from qubit $2$ to qubit $1$ (solid), $-j_{\mathcal{B}_1 1}$ from qubit $1$ into bath $1$ (dashed), and $j_{\mathcal{B}_2 2}$ from bath $2$ into qubit $2$ (dash-dotted). Open symbols: the matching heat currents $\mathcal{J}_{21}$, $-\mathcal{J}_{\mathcal{B}_1 1}$ and $\mathcal{J}_{\mathcal{B}_2 2}$ of Eq.~\eqref{eq:heat_currents}, multiplied by $2/\Delta = 4$. They fall on the spin currents, as Eq.~\eqref{eq:sgad2_heat} requires. The three curves meet in the steady state, as required by Kirchhoff's law. Parameters: $\Delta^{(i)} = 0.5$, $\gamma^{(i)} = 0.1$, $J_{12} = 0.7$, $N_{\rm th}^{(1)} = 0.1$, $N_{\rm th}^{(2)} = 0.8$, $r^{(i)} = \phi^{(i)} = 0.5$. (b) Steady-state spin current $j_{2,1}$ and photocurrents $J_{\rm ph}^{(1)}$, $J_{\rm ph}^{(2)}$ as functions of $N_{\rm th}^{(2)}$, with the other parameters as in (a). Lines: steady state of Eq.~\eqref{eq:Two_Qubit_SGAD} and tilted Liouvillian, Eq.~\eqref{eq:sgad2_Lchi}. Symbols: right-hand side of Eq.~\eqref{eq:sgad2_link_ss}. Dotted lines mark $N_{\rm th}^{(2)} = N_{\rm th}^{(1)}$, where $j_{2,1} = 0$, and the offset $J_{{\rm ph},0}$, Eq.~\eqref{eq:sgad1_Jph_undriven}.}
    \label{fig:sgad2_currents}
\end{figure}
Figure~\ref{fig:sgad2_currents}(a) shows these currents. The heat currents, multiplied by $2/\Delta^{(i)}$, fall exactly on the spin currents, as Eq.~\eqref{eq:sgad2_heat} requires. At $t = 0$ there is no coherence between the qubits, so $j_{2,1} = 0$. Both baths can only excite their qubits, so they both start by giving spin to the qubits, $j_{\mathcal{B}_i i}(0) = \gamma^{(i)}\left[\left(2N_{\rm th}^{(i)} + 1\right)\cosh\left(2r^{(i)}\right) - 1\right] > 0$. The current $j_{2,1}$ then oscillates at the frequency $4J_{12}$, at which an excitation hops between two qubits of equal detuning, and the oscillation dies out on a time scale set by $1/\gamma^{(i)}$. In the steady state the three curves meet, as Kirchhoff's law requires: spin, and with it heat, flows from the hotter bath $2$ to the colder bath $1$. The squeezing hardly changes this current. With the parameters of Fig.~\ref{fig:sgad2_currents}(a), the steady-state value of $j_{2,1}$ is $0.0367$ for $r^{(1)} = r^{(2)} = 0$, $0.0365$ for $r^{(i)} = 0.5$, and $0.0349$ for $r^{(i)} = 1$.

\textit{Photocurrent.}---Each bath is watched by its own detector. As for one qubit, only the Bogoliubov operators give a valid detection scheme (Sec.~\ref{sec:sgad_single} and Appendix~\ref{app:sgad_methodA}), so detector $i$ counts $R_1^{(i)}$ clicks with $\nu = -1$ and $R_2^{(i)}$ clicks with $\nu = +1$. Two counting fields, $\chi^{(1)}$ and $\chi^{(2)}$, keep the two records apart, and the tilted Liouvillian, Eq.~\eqref{eq:Tilted_Liouvillian}, is
\begin{equation}\label{eq:sgad2_Lchi}
\begin{split}
    \mathcal{L}_{\boldsymbol{\chi}}\rho ={}& -i[H,\rho] + \sum_{i=1}^{2}\Big( e^{-i\chi^{(i)}}R_1^{(i)}\rho R_1^{(i)\dagger} + e^{i\chi^{(i)}}R_2^{(i)}\rho R_2^{(i)\dagger} \\
    &- \frac{1}{2}\left\{R_1^{(i)\dagger}R_1^{(i)} + R_2^{(i)\dagger}R_2^{(i)}, \rho\right\}\Big),
\end{split}
\end{equation}
with $\boldsymbol{\chi} = (\chi^{(1)}, \chi^{(2)})$. Taking $-i\partial_{\chi^{(i)}}$ as in Eq.~\eqref{eq:Average_Photocurrent} gives the average photocurrent of detector $i$,
\begin{equation}\label{eq:sgad2_Jph}
\begin{split}
    J_{\rm ph}^{(i)} &= \gamma^{(i)}N_{\rm th}^{(i)}\langle R^{(i)}R^{(i)\dagger}\rangle - \gamma^{(i)}\left(N_{\rm th}^{(i)}+1\right)\langle R^{(i)\dagger}R^{(i)}\rangle \\
    &= -\frac{\gamma^{(i)}}{2}\left[\cosh\left(2r^{(i)}\right) + \left(2N_{\rm th}^{(i)}+1\right)\langle\sigma_z^{(i)}\rangle\right],
\end{split}
\end{equation}
which has the form of Eq.~\eqref{eq:sgad1_Jph}. Both Eq.~\eqref{eq:sgad2_jB} and Eq.~\eqref{eq:sgad2_Jph} depend on the state only through $\langle\sigma_z^{(i)}\rangle$. Eliminating it gives a link that holds at all times,
\begin{equation}\label{eq:sgad2_link}
    j_{\mathcal{B}_i i} = 2\cosh\left(2r^{(i)}\right)J_{\rm ph}^{(i)} + \gamma^{(i)}\sinh^2\left(2r^{(i)}\right).
\end{equation}
Multiplied by $\Delta^{(i)}/2$, this is the heat-current relation of Eq.~\eqref{eq:sgad1_relations} without drive. The photocurrent of a detector is thus fixed by the spin current from its bath, and vice versa. For $r^{(i)} = 0$ the link reads $j_{\mathcal{B}_i i} = 2J_{\rm ph}^{(i)}$: each counted click changes $\langle\sigma_z^{(i)}\rangle$ by $2$.

In the steady state, Eq.~\eqref{eq:sgad2_link} and Kirchhoff's law give the photocurrents in terms of the current through the qubits,
\begin{equation}\label{eq:sgad2_link_ss}
\begin{split}
    J_{\rm ph}^{(1)} &= J_{{\rm ph},0}^{(1)} - \frac{j_{2,1}}{2\cosh\left(2r^{(1)}\right)}, \\
    J_{\rm ph}^{(2)} &= J_{{\rm ph},0}^{(2)} + \frac{j_{2,1}}{2\cosh\left(2r^{(2)}\right)},
\end{split}
\end{equation}
where $J_{{\rm ph},0}^{(i)} = -\frac{\gamma^{(i)}}{2}\sinh^2\left(2r^{(i)}\right)/\cosh\left(2r^{(i)}\right)$ is the photocurrent of a single undriven qubit in bath $i$, Eq.~\eqref{eq:sgad1_Jph_undriven}. With Eq.~\eqref{eq:sgad2_heat}, the heat current between the qubits is $\mathcal{J}_{21} = -\Delta^{(1)}\cosh\left(2r^{(1)}\right)\left[J_{\rm ph}^{(1)} - J_{{\rm ph},0}^{(1)}\right]$. Equation~\eqref{eq:sgad2_link_ss} is exact for the master equation~\eqref{eq:Two_Qubit_SGAD} and holds for all parameters. It is the main result of this section, and it is easiest to read in steps. Without squeezing, $J_{{\rm ph},0}^{(i)} = 0$ and $J_{\rm ph}^{(1)} = -J_{\rm ph}^{(2)} = -j_{2,1}/2$. On average, every net click at detector $2$ is then an excitation taken from bath $2$, which passes through the two qubits and is counted again at detector $1$ as it enters bath $1$. The detectors thus count exactly the heat that flows through the qubits, $\mathcal{J}_{21} = -\Delta^{(1)}J_{\rm ph}^{(1)}$. Squeezing changes this in two ways. First, each detector shows the offset $J_{{\rm ph},0}^{(i)}$, which is present even when nothing flows. As explained in Sec.~\ref{sec:sgad_single}, it comes from Bogoliubov quanta that the qubit adds to the light it scatters, not from a flow of energy. Second, the current through the qubits enters with the smaller weight $1/\cosh(2r^{(i)})$. As in Sec.~\ref{sec:sgad_single}, a click of either kind can now lower or raise the qubit, so clicks and qubit flips no longer match one to one. The offset does not depend on the temperature, so a change of $N_{\rm th}^{(2)}$ changes the photocurrents only through $j_{2,1}$. If the two baths differ only in their temperature, $\gamma^{(1)} = \gamma^{(2)}$ and $r^{(1)} = r^{(2)} = r$, the offsets cancel in the difference of the two records,
\begin{equation}\label{eq:sgad2_diff}
    j_{2,1} = \cosh(2r)\left[J_{\rm ph}^{(2)} - J_{\rm ph}^{(1)}\right],
\end{equation}
so the current through the qubits can be read off from the two detectors.

Figure~\ref{fig:sgad2_currents}(b) shows the steady-state currents as the occupation $N_{\rm th}^{(2)}$ of bath $2$ is varied. The photocurrents computed from the tilted Liouvillian (lines) agree with Eq.~\eqref{eq:sgad2_link_ss} (symbols). For $N_{\rm th}^{(2)} = N_{\rm th}^{(1)}$ no spin flows, $j_{2,1} = 0$, but both photocurrents equal the offset $J_{{\rm ph},0}$, and they move apart as soon as a current flows. Note that $J_{\rm ph}^{(2)}$ is negative over the whole range, even when heat flows from bath $2$ into qubit $2$. For the parameters of Fig.~\ref{fig:sgad2_currents}(a), for example, $J_{\rm ph}^{(2)} = -0.033$, whereas without squeezing it would be $+0.018$. With squeezing, the sign of a photocurrent therefore does not tell in which direction the heat flows; the offset has to be subtracted first.

\begin{figure}
    \centering
    \includegraphics[width=\linewidth]{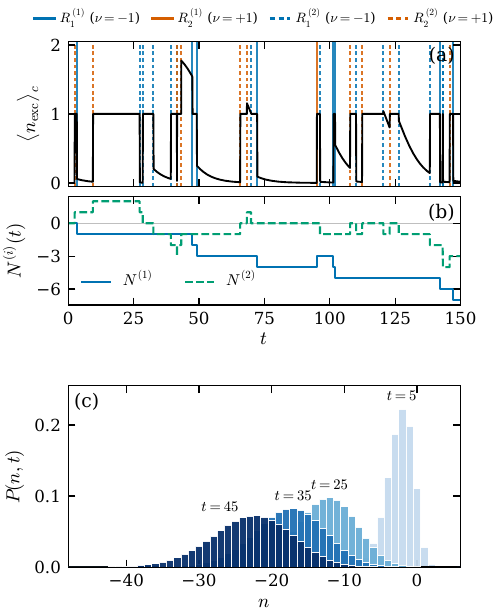}
    \caption{Photodetection of both baths with the jump operators $R_1^{(i)}$ and $R_2^{(i)}$. (a) Total number of excitations $\langle n_{\rm exc}\rangle_c$ of the conditional state along one quantum trajectory, starting from $\ket{gg}$. Vertical lines mark clicks of $R_1^{(i)}$ (blue, $\nu = -1$) and $R_2^{(i)}$ (orange, $\nu = +1$), solid for detector $1$ and dashed for detector $2$. (b) Counted charges $N^{(1)}(t)$ and $N^{(2)}(t)$ for the same trajectory. (c) Distribution $P(n,t)$ of the charge counted by detector $1$ at $t = 5, 25, 35, 45$ (light to dark), from Eqs.~\eqref{eq:PDF} and~\eqref{eq:sgad2_Lchi}. Parameters as in Fig.~\ref{fig:sgad2_currents}(a) for (a,b); $\Delta^{(i)} = \gamma^{(i)} = 1$, $J_{12} = 0.7$, $N_{\rm th}^{(1)} = 0.1$, $N_{\rm th}^{(2)} = 0.8$, $r^{(i)} = \phi^{(i)} = 0.5$ for (c). Trajectories are generated with the waiting-time (Monte Carlo wave-function) method with time step $10^{-3}$; the averages of $N^{(1)}$ and $N^{(2)}$ over $10^3$ trajectories agree with $\int_0^t J_{\rm ph}^{(i)}\,dt'$ within statistical error.}
    \label{fig:sgad2_photodetection}
\end{figure}
\textit{Photodetection.}---Figure~\ref{fig:sgad2_photodetection} shows the records of the two detectors. Panel (a) follows the total number of excitations, $n_{\rm exc} = \sigma_+^{(1)}\sigma_-^{(1)} + \sigma_+^{(2)}\sigma_-^{(2)}$, along one quantum trajectory. The $XX$ coupling only moves an excitation from one qubit to the other and does not change $n_{\rm exc}$. Neither does the evolution between clicks, because $\sum_{i,j} R_j^{(i)\dagger}R_j^{(i)}$ contains only $\sigma_+^{(i)}\sigma_-^{(i)}$ and $\sigma_-^{(i)}\sigma_+^{(i)}$ terms. A state with a definite number of excitations therefore keeps it until the next click, which is why $\langle n_{\rm exc}\rangle_c$ stays exactly at $1$ for long stretches. Since $R^{(i)}$ contains both $\sigma_-^{(i)}$ and $\sigma_+^{(i)}$, a click can also produce a superposition of states with different $n_{\rm exc}$. For example, an $R_1^{(1)}$ click turns $a\ket{eg} + b\ket{ge}$ into $a\cosh r^{(1)}\ket{gg} + b\, e^{i\phi^{(1)}}\sinh r^{(1)}\ket{ee}$, up to normalization. Such superpositions change smoothly between clicks, and, as for one qubit, an $R_1$ click can raise $\langle n_{\rm exc}\rangle_c$. The counted charges $N^{(1)}(t)$ and $N^{(2)}(t)$ [Fig.~\ref{fig:sgad2_photodetection}(b)] both decrease on average. At long times they do so at the steady-state rates $J_{\rm ph}^{(1)} = -0.057$ and $J_{\rm ph}^{(2)} = -0.033$ of Eq.~\eqref{eq:sgad2_link_ss}. This holds even for detector $2$, whose bath supplies the heat. The distribution $P(n,t)$ of the charge counted by detector $1$ follows from Eq.~\eqref{eq:PDF} with $\mathcal{L}_{\boldsymbol{\chi}}$ of Eq.~\eqref{eq:sgad2_Lchi} at $\chi^{(2)} = 0$ [Fig.~\ref{fig:sgad2_photodetection}(c)]. As for one qubit, it moves to negative $n$ and becomes broader with time. Its mean equals $\int_0^t J_{\rm ph}^{(1)}\,dt'$, which at long times grows as $J_{\rm ph}^{(1)}t$.

\textit{Homodyne current.}---Next, both baths are monitored by homodyne detection, with local-oscillator phases $\phi_k = 0$. For the two channels of bath $1$, Eq.~\eqref{eq:Homodyne_Current} gives, as in Eq.~\eqref{eq:sgad1_Jhom},
\begin{equation}\label{eq:sgad2_Jhom}
    J_{\rm hom}^{(1)} = \left[\sqrt{\gamma^{(1)}N_{\rm th}^{(1)}} - \sqrt{\gamma^{(1)}\left(N_{\rm th}^{(1)}+1\right)}\right]\langle R^{(1)} + R^{(1)\dagger}\rangle,
\end{equation}
with $\langle R^{(1)} + R^{(1)\dagger}\rangle = \left(\cosh r^{(1)} + \sinh r^{(1)}\cos\phi^{(1)}\right)\langle\sigma_x^{(1)}\rangle - \sinh r^{(1)}\sin\phi^{(1)}\,\langle\sigma_y^{(1)}\rangle$. Without a drive, this average current vanishes in the steady state. The reason is a symmetry. Write $n_a$ for the number of excitations in a basis state $\ket{a}$, e.g., $n_{eg} = 1$. Each term of Eq.~\eqref{eq:Two_Qubit_SGAD} couples a matrix element $\bra{a}\rho\ket{b}$ only to elements whose value of $n_a - n_b$ differs by $0$ or $\pm 2$. Elements with even and odd $n_a - n_b$ therefore never mix. The expectation values $\langle\sigma_x^{(1)}\rangle$ and $\langle\sigma_y^{(1)}\rangle$ come only from elements with odd $n_a - n_b$, which are absent in the unique steady state. For the same reason, $J_{\rm hom}^{(1)} = 0$ at all times if both qubits start in their ground states. In Fig.~\ref{fig:sgad2_homodyne} qubit $1$ therefore starts in $\ket{+} = (\ket{e} + \ket{g})/\sqrt{2}$, and the average current decays from its initial value to zero. The conditional current along a single trajectory is noisy and switches between values close to $\pm 1.1$, near the largest possible value $1.18$ of $|J_{\rm hom}^{(1)}|$. As for one qubit, the measurement pushes qubit $1$ towards states with a definite value of the measured quadrature. The average over many trajectories follows the master-equation result.

\subsection{Two-qubit collective decoherence model}
\label{sec:collective_results}
We now turn to two identical qubits that share one squeezed thermal bath, Eq.~\eqref{eq:collective_ME}. Unlike the two-qubit SGAD model of Sec.~\ref{sec:sgad_two}, both qubits see the same bath, which couples them coherently through $H_{\rm dd}$ and makes them emit and absorb together. How strongly this happens is set by the distance $r_{12}$ between the qubits, through $\Gamma_{12}$ and $\Omega_{12}$ (Sec.~\ref{sec:collective_model} and Appendix~\ref{app:collective_model}). We take the dipoles perpendicular to the line joining the qubits, $\hat{\mu}\cdot\hat{r}_{12} = 0$, and compare two distances. In the collective regime, $k_0 r_{12} = 0.5$, Eqs.~\eqref{eq:app_F} and~\eqref{eq:app_Omega12} give $\Gamma_{12} = 0.951\,\Gamma$ and $\Omega_{12} = 5.39\,\Gamma$. In the independent regime, $r_{12} = \lambda_0$ (i.e., $k_0 r_{12} = 2\pi$), they give $\Gamma_{12} = 0.038\,\Gamma$ and $\Omega_{12} = -0.116\,\Gamma$. In all figures $\Gamma = 0.5$, $N_{\rm th} = 0.2$, $r = \phi = 0.5$, and $\omega_0 = 1$. As in Sec.~\ref{sec:sgad_two}, we first look at the heat and spin currents, and then at the currents recorded by detectors.

\textit{Heat and spin currents.}---The spin current from qubit $2$ to qubit $1$ is again given by Eq.~\eqref{eq:spin_current}, with $J_{12} = \Omega_{12}/2$, so that $j_{2,1} = \Omega_{12}\langle\sigma_y^{(1)}\sigma_x^{(2)} - \sigma_x^{(1)}\sigma_y^{(2)}\rangle$. The spin current into qubit $i$ from the bath $\mathcal{B}$ is the change of $\langle\sigma_z^{(i)}\rangle$ caused by the dissipative part $\mathcal{D}$ of Eq.~\eqref{eq:collective_ME}, $j_{\mathcal{B}i} = \mathrm{Tr}\left[\sigma_z^{(i)}\mathcal{D}(\rho)\right]$. The magnetization of each qubit obeys the same balance as in Eq.~\eqref{eq:sgad2_balance},
\begin{equation}\label{eq:col_balance}
\begin{split}
    \frac{d}{dt}\langle\sigma_z^{(1)}\rangle &= j_{2,1} + j_{\mathcal{B}1}, \\
    \frac{d}{dt}\langle\sigma_z^{(2)}\rangle &= -j_{2,1} + j_{\mathcal{B}2}.
\end{split}
\end{equation}
From Eq.~\eqref{eq:collective_ME} we find
\begin{equation}\label{eq:col_jB}
    j_{\mathcal{B}i} = -\Gamma\left[1 + \left(2N_{\rm th}+1\right)\cosh(2r)\,\langle\sigma_z^{(i)}\rangle\right] - \Gamma_{12}\langle C\rangle,
\end{equation}
with $C = \sigma_+^{(1)}\sigma_-^{(2)} + \sigma_-^{(1)}\sigma_+^{(2)} = \frac{1}{2}\left(\sigma_x^{(1)}\sigma_x^{(2)} + \sigma_y^{(1)}\sigma_y^{(2)}\right)$. The first term is the bath term of a single qubit, Eq.~\eqref{eq:sgad2_jB}, since $2N_e + 1 = (2N_{\rm th}+1)\cosh(2r)$. The second term, $-\Gamma_{12}\langle C\rangle$, is new; we call it the collective term. It comes from the bath acting on both qubits at once. In the symmetric state $\ket{s}$ one has $\langle C\rangle = 1$, so each qubit loses its excitation faster than on its own, whereas in the antisymmetric state $\ket{a}$, $\langle C\rangle = -1$ and it loses it more slowly. These are superradiance and subradiance~\cite{dicke1954coherence, ficek2002entangled}, which have been seen with two trapped ions~\cite{devoe1996superradiant} and with two superconducting qubits coupled to a common transmission line~\cite{vanloo2013photon}. The collective term enters $j_{\mathcal{B}1}$ and $j_{\mathcal{B}2}$ with the same sign and size. It therefore does not carry spin from one qubit to the other, but changes the spin of both qubits together. It is also independent of $N_{\rm th}$, $r$ and $\phi$. Its emission part, proportional to $N_e+1$, and its absorption part, proportional to $N_e$, enter with opposite signs, so their $N_e$-dependent parts cancel. As in Sec.~\ref{sec:sgad_two}, the squeezing terms with $M_e$ do not change $\langle\sigma_z^{(i)}\rangle$.

In the frame rotating at $\omega_s = \omega_0$ the qubits have no energy of their own, so the heat currents are taken in the laboratory frame, with node Hamiltonians $H_i = \frac{\omega_0}{2}\sigma_z^{(i)}$. Since populations and the coherence $\langle\sigma_+^{(1)}\sigma_-^{(2)}\rangle$ are the same in both frames (Sec.~\ref{sec:collective_model}), Eq.~\eqref{eq:heat_currents} gives, at all times,
\begin{equation}\label{eq:col_heat}
    \mathcal{J}_{21} = \frac{\omega_0}{2}\, j_{2,1}, \qquad
    \mathcal{J}_{\mathcal{B}i} = \frac{\omega_0}{2}\, j_{\mathcal{B}i}.
\end{equation}
As in Sec.~\ref{sec:sgad_two}, heat and spin currents carry the same information. The only difference is that here the coupling $H_{\rm dd}$ itself is produced by the field.

Equation~\eqref{eq:collective_ME} does not change when the two qubits are swapped. For finite $k_0 r_{12}$ its steady state is unique (the Liouvillian has a single zero eigenvalue), so it must also be unchanged under the swap. The current $j_{2,1}$ changes sign under the swap, so it vanishes in the steady state, and by Eq.~\eqref{eq:col_balance} so do $j_{\mathcal{B}1}$ and $j_{\mathcal{B}2}$. With one bath at one temperature there is no steady flow of heat or spin, and all currents are transient. For the same reason $j_{2,1} = 0$ at all times if both qubits start in their ground states. We therefore start from $\ket{eg}$, with qubit $1$ excited, except in Fig.~\ref{fig:col_homodyne}.

\begin{figure}
    \centering
    \includegraphics[width=\linewidth]{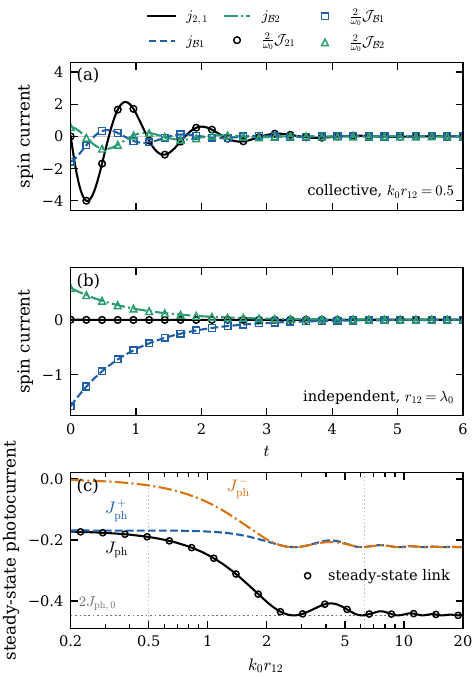}
    \caption{Currents of the two-qubit collective decoherence model. (a) Spin currents starting from $\ket{eg}$ in the collective regime, $k_0 r_{12} = 0.5$ ($\Gamma_{12} = 0.951\,\Gamma$, $\Omega_{12} = 5.39\,\Gamma$): $j_{2,1}$ from qubit $2$ to qubit $1$ (solid), and $j_{\mathcal{B}1}$ (dashed) and $j_{\mathcal{B}2}$ (dash-dotted) from the bath into qubits $1$ and $2$, Eq.~\eqref{eq:col_jB}. Open symbols: the heat currents of Eq.~\eqref{eq:col_heat}, multiplied by $2/\omega_0$. (b) The same in the independent regime, $r_{12} = \lambda_0$ ($\Gamma_{12} = 0.038\,\Gamma$, $\Omega_{12} = -0.116\,\Gamma$), where $|j_{2,1}| \leq 4.6\times10^{-3}$. (c) Steady-state photocurrents as functions of $k_0 r_{12}$: $J_{\rm ph}^{+}$ and $J_{\rm ph}^{-}$ of the symmetric and antisymmetric channels, Eq.~\eqref{eq:col_Jph}, and their sum $J_{\rm ph}$. Lines: steady state of Eq.~\eqref{eq:collective_ME} and tilted Liouvillian, Eq.~\eqref{eq:col_Lchi}. Symbols: right-hand side of Eq.~\eqref{eq:col_link_ss}. Vertical dotted lines mark the two distances of (a) and (b); the horizontal dotted line marks $2J_{{\rm ph},0}$, twice the photocurrent of one undriven qubit, Eq.~\eqref{eq:sgad1_Jph_undriven}. In all panels the dipoles are perpendicular to $\hat{r}_{12}$, $\Gamma = 0.5$, $N_{\rm th} = 0.2$, $r = \phi = 0.5$, and $\omega_0 = 1$.}
    \label{fig:col_currents}
\end{figure}
Figures~\ref{fig:col_currents}(a) and (b) show these currents. In both panels the heat currents, multiplied by $2/\omega_0$, superimpose the spin currents, as Eq.~\eqref{eq:col_heat} requires. At $t = 0$ there is no coherence between the qubits, so $j_{2,1} = 0$ and $\langle C\rangle = 0$. The bath then takes spin from the excited qubit $1$ and gives spin to qubit $2$, $j_{\mathcal{B}1}(0) = -\Gamma\left[(2N_{\rm th}+1)\cosh(2r) + 1\right] = -1.58$ and $j_{\mathcal{B}2}(0) = \Gamma\left[(2N_{\rm th}+1)\cosh(2r) - 1\right] = 0.58$. In the collective regime [panel (a)], the dipole-dipole coupling quickly moves the excitation from qubit $1$ to qubit $2$. The current $j_{2,1}$ reaches $-4.0$ at $t \approx 0.25$ and then oscillates at the frequency $2\Omega_{12}$, the splitting between $\ket{s}$ and $\ket{a}$. Since $\Omega_{12} \gg \Gamma$, this exchange current is much larger than the bath spin currents. The oscillation has nearly died out by $t \approx 5$. In the independent regime, Fig.~\ref{fig:col_currents}(b), the qubits hardly talk to each other: $|j_{2,1}|$ never exceeds $4.6\times10^{-3}$, and each qubit relaxes on its own, as in Sec.~\ref{sec:sgad_single}. In both regimes all currents vanish in the steady state, as required by the symmetry argument above.

\textit{Which jumps does a detector see?}---In Sec.~\ref{sec:sgad_two} each bath had its own detector, so every click could be assigned to one qubit. With one common bath this is no longer possible. Written with the single-qubit operators $\sigma_\pm^{(i)}$, the dissipator of Eq.~\eqref{eq:collective_ME} contains cross terms, proportional to $\Gamma_{12}$, that connect the two qubits. In addition, as for one qubit (Sec.~\ref{sec:sgad_single}), the terms with $M_e$ are not of the form $L\rho L^\dagger$. Both problems are solved together by the Lindblad form of Eq.~\eqref{eq:app_lindblad_form}. It has four jump operators,
\begin{equation}\label{eq:col_jumps}
\begin{split}
    R_{\pm,1} = \sqrt{\Gamma_\pm (N_{\rm th}+1)}\, R_\pm, \qquad R_{\pm,2} = \sqrt{\Gamma_\pm N_{\rm th}}\, R_\pm^\dagger,
\end{split}
\end{equation}
with $\Gamma_\pm = \Gamma \pm \Gamma_{12}$ and $R_\pm = S^-_\pm\cosh r + e^{i\phi}S^+_\pm\sinh r$, where $S^-_\pm = (\sigma_-^{(1)} \pm \sigma_-^{(2)})/\sqrt{2}$ and $S^+_\pm = (S^-_\pm)^\dagger$. In Eq.~\eqref{eq:col_jumps}, $R_{\pm,1}$ stands for emission and $R_{\pm, 2}$ stands for absorption. The symmetric ($+$) and antisymmetric ($-$) channels describe light in which the fields radiated by the two dipoles add with the same or with opposite sign. In the collective regime almost all light goes into the symmetric channel, $\Gamma_+ = 0.975$ versus $\Gamma_- = 0.025$. As for single qubit, $R_{\pm,1}$ ($R_{\pm,2}$) clicks are counted with $\nu = -1$ ($\nu = +1$). We assume an idealized detector that can tell the two channels apart, and use two counting fields $\chi_+$ and $\chi_-$. The tilted Liouvillian, Eq.~\eqref{eq:Tilted_Liouvillian}, is then
\begin{equation}\label{eq:col_Lchi}
\begin{split}
    \mathcal{L}_{\boldsymbol{\chi}}\rho ={}& -i[H_{\rm dd},\rho] + \sum_{a=\pm}\Big( e^{-i\chi_a}R_{a,1}\rho R_{a,1}^{\dagger} + e^{i\chi_a}R_{a,2}\rho R_{a,2}^{\dagger} \\
    &- \frac{1}{2}\left\{R_{a,1}^{\dagger}R_{a,1} + R_{a,2}^{\dagger}R_{a,2}, \rho\right\}\Big),
\end{split}
\end{equation}
where $a = (+)$ labels the symmetric and $a = (-)$ the antisymmetric channel, so that the sum contains the four jump operators $R_{+,1}$, $R_{+,2}$, $R_{-,1}$ and $R_{-,2}$ of Eq.~\eqref{eq:col_jumps}, and $\boldsymbol{\chi} = (\chi_+, \chi_-)$ collects the counting fields of the two channels. Telling the two channels apart is needed only for the separate charges $N_+$ and $N_-$. For the total charge $N = N_+ + N_-$ we set $\chi_+ = \chi_- = \chi$. Then all emission-like clicks share the same factor $e^{-i\chi}$, and Eq.~\eqref{eq:col_Lchi} contains only their sum, $R_{+,1}\rho R_{+,1}^\dagger + R_{-,1}\rho R_{-,1}^\dagger$. The same holds for absorption-like clicks with $e^{+i\chi}$. A detector that cannot tell the channels apart sees jump operators that mix them, for example $(R_{+,1} \pm R_{-,1})/\sqrt{2}$. These mixtures give exactly the same sum. The statistics of $N$ are therefore the same for any such detector, provided it counts emission-like clicks with $\nu = -1$ and absorption-like clicks with $\nu = +1$.

\textit{Photocurrent.}---Taking $-i\partial_{\chi_\pm}$ as in Eq.~\eqref{eq:Average_Photocurrent} gives the average photocurrent of each channel,
\begin{equation}\label{eq:col_Jph}
\begin{split}
    J_{\rm ph}^{\pm} &= \Gamma_\pm N_{\rm th}\langle R_\pm R_\pm^\dagger\rangle - \Gamma_\pm(N_{\rm th}+1)\langle R_\pm^\dagger R_\pm\rangle \\
    &= -\frac{\Gamma_\pm}{4}\left[2\cosh(2r) + (2N_{\rm th}+1)\langle\sigma_z^{(1)} + \sigma_z^{(2)}\rangle\right] \\
    &\quad \mp \frac{\Gamma_\pm}{2}\left[\cosh(2r)\langle C\rangle + \sinh(2r)\,P\right],
\end{split}
\end{equation}
where $P = e^{i\phi}\langle\sigma_+^{(1)}\sigma_+^{(2)}\rangle + e^{-i\phi}\langle\sigma_-^{(1)}\sigma_-^{(2)}\rangle$. Two kinds of correlation between the qubits enter. The first, $\langle C\rangle$, is the exchange coherence between $\ket{eg}$ and $\ket{ge}$. The second, $P$, is a pair coherence between $\ket{gg}$ and $\ket{ee}$. Unlike $\langle C\rangle$, it can only be built up by a squeezed bath. The total photocurrent is $J_{\rm ph} = J_{\rm ph}^{+} + J_{\rm ph}^{-}$. Comparing it with the total bath spin current $j_{\mathcal{B}} = j_{\mathcal{B}1} + j_{\mathcal{B}2}$ from Eq.~\eqref{eq:col_jB} gives a link that holds at all times,
\begin{equation}\label{eq:col_link}
\begin{split}
    j_{\mathcal{B}} ={}& 2\cosh(2r)\, J_{\rm ph} + 2\Gamma\sinh^2(2r) \\
    &+ 2\Gamma_{12}\sinh(2r)\left[\sinh(2r)\langle C\rangle + \cosh(2r)\,P\right].
\end{split}
\end{equation}
The first line is Eq.~\eqref{eq:sgad2_link} added up for two qubits. The second line is the effect of the common bath, and it involves the correlations between the qubits. For $r = 0$ the link reduces to $j_{\mathcal{B}} = 2J_{\rm ph}$ for any $\Gamma_{12}$, that means, without squeezing every click changes the total magnetization by $\pm 2$, even when the qubits radiate collectively. Note also what Eq.~\eqref{eq:col_link} does not contain: the current $j_{2,1}$ between the qubits. It moves spin from one qubit to the other but leaves the total magnetization unchanged, so it is invisible to the detectors. Formally, $j_{2,1} = 4\Omega_{12}\,{\rm Im}\langle\sigma_+^{(1)}\sigma_-^{(2)}\rangle$, whereas the photocurrents contain only ${\rm Re}\langle\sigma_+^{(1)}\sigma_-^{(2)}\rangle$, through $\langle C\rangle$. The two channels together do reveal the correlations, since by Eq.~\eqref{eq:col_Jph}, $J_{\rm ph}^{+}/\Gamma_+ - J_{\rm ph}^{-}/\Gamma_- = -\left[\cosh(2r)\langle C\rangle + \sinh(2r)\,P\right]$.

In the steady state $j_{\mathcal{B}} = 0$, and Eq.~\eqref{eq:col_link} gives
\begin{equation}\label{eq:col_link_ss}
    J_{\rm ph} = 2J_{{\rm ph},0} - \Gamma_{12}\sinh(2r)\left[\tanh(2r)\langle C\rangle + P\right],
\end{equation}
with $J_{{\rm ph},0} = -\frac{\Gamma}{2}\sinh^2(2r)/\cosh(2r)$ the photocurrent of one undriven qubit, Eq.~\eqref{eq:sgad1_Jph_undriven}. For independent qubits the photocurrent is just twice that of one qubit. For collective decay it is changed by the correlations. Figure~\ref{fig:col_currents}(c) shows the steady-state photocurrents as functions of $k_0 r_{12}$, and the tilted Liouvillian (lines) agrees with Eq.~\eqref{eq:col_link_ss} (symbols). The steady state does not depend on $\Omega_{12}$ at all. By the swap symmetry above, it has no coherence between $\ket{s}$ and $\ket{a}$. By the parity argument of Sec.~\ref{sec:sgad_two}, it has no coherence between states whose numbers of excitations differ by one. Since $H_{\rm dd}$ only shifts the energies of $\ket{s}$ and $\ket{a}$, it commutes with the steady state. The curves therefore depend on $k_0 r_{12}$ only through $\Gamma_{12}$. For $k_0 r_{12} \gtrsim 3$, $J_{\rm ph}$ stays close to $2J_{{\rm ph},0} = -0.448$, and at $r_{12} = \lambda_0$ we find $J_{\rm ph} = -0.447$. The correlations $\langle C\rangle$ and $P$ are themselves created by $\Gamma_{12}$, so the correction in Eq.~\eqref{eq:col_link_ss} is of second order in $\Gamma_{12}$. It reduces $|J_{\rm ph}|$ for either sign of $\Gamma_{12}$, which is why $J_{\rm ph}$ never drops below $2J_{{\rm ph},0}$ in Fig.~\ref{fig:col_currents}(c). In the collective regime $|J_{\rm ph}|$ drops to less than half of this value, $J_{\rm ph} = -0.190$ at $k_0 r_{12} = 0.5$, with $\langle C\rangle = -0.222$ and $P = -0.291$. For small $k_0 r_{12}$ almost all of it comes from the symmetric channel, $J_{\rm ph}^{+} \approx -0.17$, while $J_{\rm ph}^{-}$ goes to zero with $\Gamma_-$.

To see what the drop of $|J_{\rm ph}|$ means, recall what $J_{\rm ph}$ measures. It is the average rate at which the counted charge $N$ changes: the number of absorption-like $R_{\pm,2}$ clicks minus the number of emission-like $R_{\pm,1}$ clicks, per unit time. In the steady state no heat or spin flows, so a nonzero $J_{\rm ph}$ is not a sign of energy exchange with the bath. As for one qubit (Sec.~\ref{sec:sgad_single}), it means that the qubits add Bogoliubov quanta to the light they scatter. Emission-like clicks therefore outnumber absorption-like ones, and $J_{\rm ph} < 0$. The smaller $|J_{\rm ph}|$ in the collective regime thus means a smaller surplus of emission-like clicks. Why do collective qubits produce this smaller surplus? Recall that in a squeezed bath photons come in pairs (Sec.~\ref{sec:sgad_single}). One qubit cannot absorb a pair, but two qubits close together can absorb one pair together, going from $\ket{gg}$ to $\ket{ee}$. This builds up the pair coherence $P$. In the limit $\Gamma_{12} \to \Gamma$ and at $T = 0$, the two qubits end up in states that the symmetric channel cannot change. One is the pair state
\begin{equation}\label{eq:col_pair}
    \ket{\psi_{\rm p}} \propto \cosh r\,\ket{gg} - e^{i\phi}\sinh r\,\ket{ee},
\end{equation}
which obeys $R_+\ket{\psi_{\rm p}} = 0$ and $H_{\rm dd}\ket{\psi_{\rm p}} = 0$. It is the correlated pure state into which a squeezed vacuum drives two atoms that radiate collectively~\cite{palma1989phase, agarwal1990cooperative}. The other is the subradiant state $\ket{a}$, which obeys $R_+\ket{a} = R_+^\dagger\ket{a} = 0$. Neither state produces clicks, and the photocurrent vanishes. For $\Gamma_{12} = 0.9999\,\Gamma$ and $T = 0$ we find $J_{\rm ph} = -5.7\times10^{-5}$. In the picture of Sec.~\ref{sec:sgad_single}, the qubit pair then matches the squeezing of the field instead of partly destroying it, and adds no Bogoliubov quanta to the light it scatters. At $T > 0$ thermal quanta, which do not come in pairs, and the weak antisymmetric channel restore part of the clicks. This gives the reduced but finite value of $|J_{\rm ph}|$ in Fig.~\ref{fig:col_currents}(c).

\begin{figure}
    \centering
    \includegraphics[width=\linewidth]{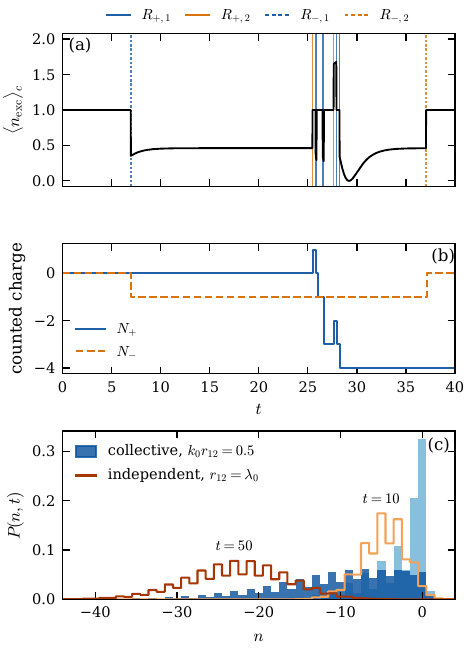}
    \caption{Photodetection of the common bath with the jump operators of Eq.~\eqref{eq:col_jumps}. (a) Number of excitations $\langle n_{\rm exc}\rangle_c$ of the conditional state along one quantum trajectory in the collective regime, starting from $\ket{eg}$. Vertical lines mark clicks of $R_{\pm,1}$ (blue, $\nu = -1$) and $R_{\pm,2}$ (orange, $\nu = +1$), solid for the symmetric and dashed for the antisymmetric channel. (b) Counted charges $N_+(t)$ and $N_-(t)$ of the two channels for the same trajectory. (c) Distribution $P(n,t)$ of the total charge $N = N_+ + N_-$ at $t = 10$ (light) and $t = 50$ (dark), from Eqs.~\eqref{eq:PDF} and~\eqref{eq:col_Lchi} with $\chi_+ = \chi_- = \chi$, for the collective regime (bars) and the independent regime (lines). Parameters as in Fig.~\ref{fig:col_currents}. Trajectories are generated with the waiting-time (Monte Carlo wave-function) method with time step $10^{-3}$; the averages of $N_+$ and $N_-$ at $t = 50$ over $10^3$ trajectories agree with $\int_0^t J_{\rm ph}^{\pm}\,dt'$ within two standard errors.}
    \label{fig:col_photodetection}
\end{figure}
\textit{Photodetection.}---Figure~\ref{fig:col_photodetection} shows the photodetection record in the collective regime. Its most striking feature is long stretches without any click. These come from two states that the evolution between clicks leads to, and that click only rarely. The first is $\ket{a}$, with $\langle n_{\rm exc}\rangle = 1$. The symmetric channel does not act on it at all, so it can click only through the weak antisymmetric channel, at the rate $0.053$. The second is close to the pair state of Eq.~\eqref{eq:col_pair} (overlap $0.995$), with $\langle n_{\rm exc}\rangle = 0.46$. It clicks at the rate $0.15$, because at $T > 0$ the symmetric channel can still absorb thermal quanta. All other states click at rates close to $2$. Clicks of the antisymmetric channel switch between the two dark states: $R_-\ket{a} \propto \ket{\psi_{\rm p}}$ and $R_-^\dagger\ket{\psi_{\rm p}} \propto \ket{a}$. The trajectory of Fig.~\ref{fig:col_photodetection}(a) shows all of this. The initial state $\ket{eg} = (\ket{s} + \ket{a})/\sqrt{2}$ produces no early symmetric click, so the state becomes $\ket{a}$, and $\langle n_{\rm exc}\rangle_c$ stays exactly at $1$. An $R_{-,1}$ click at $t = 7.0$ then takes it to $\ket{\psi_{\rm p}}$, where $\langle n_{\rm exc}\rangle_c = 0.35$, and it relaxes to $0.46$. After a dark stretch of $18.5$ comes a burst of eight symmetric clicks, and an $R_{-,2}$ click at $t = 37.1$ brings the state back to $\ket{a}$. The charges $N_+$ and $N_-$ [Fig.~\ref{fig:col_photodetection}(b)] record these events.

Because clicks come in bursts separated by dark stretches, the counted charge fluctuates much more in the collective regime [Fig.~\ref{fig:col_photodetection}(c)]. At $t = 50$ the mean of $N$ is $-10.1$ in the collective regime and $-22.7$ in the independent regime. Its variance, however, is larger in the collective regime, $60.0$ compared with $37.9$. At long times the ratio of the variance to the magnitude of the mean (the Fano factor) follows from the tilted Liouvillian. It is $6.5$ in the collective regime and $1.7$ in the independent regime. In both regimes $P(n,t)$ shows an even-odd modulation. Each click changes the number of excitations by one, whereas the evolution between clicks changes it by zero or two. The parity of $n$ is therefore fixed by the parity of the final number of excitations.

\begin{figure}
    \centering
    \includegraphics[width=\linewidth]{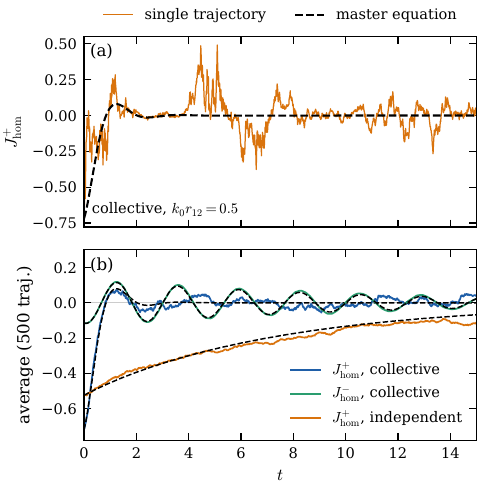}
    \caption{Homodyne currents of the two channels, Eq.~\eqref{eq:col_Jhom}, with local-oscillator phases $\phi_k = 0$, for qubit $1$ starting in $\ket{+}$ and qubit $2$ in $\ket{g}$. All four channels of Eq.~\eqref{eq:col_jumps} are monitored. (a) Conditional current $J_{\rm hom}^{+}$ for one trajectory in the collective regime (orange) and the master-equation result (dashed). (b) Averages over $500$ trajectories: $J_{\rm hom}^{+}$ (blue) and $J_{\rm hom}^{-}$ (green) in the collective regime, and $J_{\rm hom}^{+}$ in the independent regime (orange); dashed lines are the master-equation results. Parameters as in Fig.~\ref{fig:col_currents}. The diffusive stochastic master equation is integrated with the positivity-preserving scheme of Ref.~\cite{rouchon2015efficient} with time step $10^{-3}$.}
    \label{fig:col_homodyne}
\end{figure}
\textit{Homodyne current.}---Finally, all four channels are monitored by homodyne detection, with local-oscillator phases $\phi_k = 0$. As in Eq.~\eqref{eq:sgad1_Jhom}, Eq.~\eqref{eq:Homodyne_Current} gives for the two channels
\begin{equation}\label{eq:col_Jhom}
    J_{\rm hom}^{\pm} = \left[\sqrt{\Gamma_\pm N_{\rm th}} - \sqrt{\Gamma_\pm(N_{\rm th}+1)}\right]\langle R_\pm + R_\pm^\dagger\rangle,
\end{equation}
with $\langle R_\pm + R_\pm^\dagger\rangle = (\cosh r + \sinh r\cos\phi)\langle S^x_\pm\rangle - \sinh r\sin\phi\,\langle S^y_\pm\rangle$, where $S^x_\pm = (\sigma_x^{(1)} \pm \sigma_x^{(2)})/\sqrt{2}$ and $S^y_\pm = (\sigma_y^{(1)} \pm \sigma_y^{(2)})/\sqrt{2}$. The detector thus measures a quadrature of the symmetric or the antisymmetric dipole of the pair. The symmetry argument of Sec.~\ref{sec:sgad_two} applies unchanged, that is, $J_{\rm hom}^{\pm}$ vanishes in the steady state, and at all times if the qubits start in $\ket{eg}$. As in Fig.~\ref{fig:sgad2_homodyne}, qubit $1$ therefore starts in $\ket{+}$ and qubit $2$ in $\ket{g}$. Figure~\ref{fig:col_homodyne}(a) shows that the conditional current along a single trajectory is noisy, while the average over many trajectories follows the master equation [Fig.~\ref{fig:col_homodyne}(b)]. The two channels behave very differently in the collective regime. The symmetric current $J_{\rm hom}^{+}$ is superradiant as it decays within $t\approx3$, at rates between $1.1$ and $2.1$, and has fallen below $4\times10^{-3}$ by $t = 3$. The antisymmetric current $J_{\rm hom}^{-}$ starts smaller, oscillates with the period $2\pi/\Omega_{12} = 2.33$, and decays only at the rate $0.10$. At late times it is dominated by the coherence between $\ket{a}$ and $\ket{\psi_{\rm p}}$. These two states are split by $\Omega_{12}$ and both click rarely; at $T = 0$ and for $\Gamma_{12}\to\Gamma$ this oscillation no longer decays. In the independent regime the two channels are nearly equal, and $J_{\rm hom}^{+}$ decays slowly, at the rate $0.135$. This is close to $\frac{\Gamma}{2}(2N_{\rm th}+1)e^{-2r} = 0.129$, the rate at which the quieter quadrature of a single qubit decays in a squeezed bath~\cite{gardiner1986inhibition}. In the collective regime the fast rotation at $\Omega_{12}$ mixes this slow quadrature with the fast one, which removes the slow decay of $J_{\rm hom}^{+}$. Indeed, with the same $\Gamma_{12}$ but $\Omega_{12} = 0$, $J_{\rm hom}^{+}$ decays at the rate $0.28$, close to the slow rate $\frac{\Gamma_+}{2}(2N_{\rm th}+1)e^{-2r} = 0.25$ of the symmetric dipole.

\section{Discussion and Conclusions}\label{sec:conclusions}

In this work, we have studied four kinds of current in open quantum systems: the heat current, the spin current, the photocurrent recorded by a photodetector, and the homodyne current. The models studied are a driven qubit and two coupled qubits in squeezed thermal baths, two qubits that share one squeezed bath, and a qubit in a bath with memory, the weak-coupling spin-boson model. Our aim was to find out when a detector signal tells us how much heat or spin flows. The heat and spin currents are proportional, so it is enough to compare the detector signal with one of them. In every model, the heat current into a qubit equals half its frequency times its spin current, $\mathcal{J} = \frac{\omega}{2}\,j$ [Eq.~\eqref{eq:heat_spin_relation}]. The only exception is the driven qubit, where part of the energy is exchanged with the drive. In the steady state both obey a quantum thermal version of Kirchhoff's current law [Eq.~\eqref{eq:kirchhoff}]. 

The photocurrent needs to be calculated more carefully, particularly for a squeezed bath. In a squeezed bath, the natural choice, to count every emission and every absorption by the qubit as a click, is not physical. The probability of seeing no click becomes negative, and in most trajectories the conditional state leaves the Bloch ball (Appendix~\ref{app:sgad_methodA}). Its average current, however, looks reasonable. Averaged quantities alone therefore cannot tell whether a quantum-jump description is physical; the trajectories must be checked. The correct clicks are those of Bogoliubov quanta, with the jump operators $R$ and $R^\dagger$ [Eq.~\eqref{eq:Bogoliuvob_Transformed_Single_Qubit_SGAD}]. The reason is that squeezed light is made of photon pairs, so a photon given to the bath and a photon taken from it can leave the bath in the same state, and the two processes interfere. A detector sees exactly these clicks if the outgoing light first passes through an ideal phase-sensitive amplifier that removes the squeezing. With these clicks all conditional states stay physical, and we have obtained the full counting statistics and the homodyne currents of all three Markovian models. For each of them we have found an exact relation between the average photocurrent and the spin current, valid at all times. For the two qubit SGAD model, it reads $j_{\mathcal{B}_i i} = 2\cosh(2r^{(i)})\,J_{\rm ph}^{(i)} + \gamma^{(i)}\sinh^2(2r^{(i)})$ [Eq.~\eqref{eq:sgad2_link}]. Without squeezing, every click changes $\langle\sigma_z\rangle$ by $2$, and the detector counts the spin current exactly, $j_{\mathcal{B}} = 2J_{\rm ph}$. With squeezing, a click of either kind can raise or lower the qubit, and this one-to-one match is lost.

These relations have direct consequences. An undriven qubit in a squeezed bath has, in its steady state, no heat or spin current, but a nonzero photocurrent [Eq.~\eqref{eq:sgad1_Jph_undriven}]. The reason is that the qubit adds Bogoliubov quanta to the light it scatters, that is, it partly destroys the squeezing of the light. The sign of a photocurrent therefore does not show in which direction spin or heat flows: $J_{\rm ph}^{(2)}$ can stay negative even when spin flows from bath~2 into qubit~2 (Fig.~\ref{fig:sgad2_currents}). For two qubits whose baths differ only in temperature, the offset cancels in the difference of the two detector signals, which then gives the spin current through the qubits with the correct sign, $j_{2,1} = \cosh(2r)\left[J_{\rm ph}^{(2)} - J_{\rm ph}^{(1)}\right]$ [Eq.~\eqref{eq:sgad2_diff}]. When the two qubits share one bath (two qubit collective decoherence model), the relation also contains two correlations between the qubits [Eq.~\eqref{eq:col_link}], but not the current from one qubit to the other. Hence, the detectors don't measure this current. Close together, the two qubits can absorb a photon pair together. This pushes them towards a pair state that emits no clicks, so their photocurrent becomes less than half as large as that of two independent qubits, and the clicks come in bursts separated by long dark periods. All these relations can be tested by two independent measurements: readout and tomography of the qubits give the spin currents, and counting the light after the amplifier gives the photocurrent. Such a test needs an ideal broadband amplifier and a known incoming flux, and must account for a finite detector efficiency.

Finally, for the qubit in a bath with memory (Appendix~\ref{app:wcsb_model}), the heat current is still $\frac{\omega_0}{2}$ times the spin current. The memory delays the start of the relaxation: the current starts at zero and briefly overshoots its Markovian value, but the total spin given to the bath is the same. A photocurrent, however, cannot be defined here in the standard way, because one of the rates of this master equation is negative at all times; whether a detector current can be defined for such baths remains an open question. Overall, our results show how detector signals can be used to measure heat and spin flow, and what has to be corrected for when the bath is squeezed. They are relevant to superconducting circuits, where heat flow through a qubit has been measured~\cite{ronzani2018heatvalve} and single microwave photons can be counted~\cite{lescanne2020photon}, to heat engines that run on squeezed baths~\cite{rossnagel2014nanoscale, klaers2017squeezed}, and to quantum thermal circuits built from networks of qubits~\cite{devvrat_heat_current, poulsen2024heatcircuits}. More generally, they show that a quantum-jump description must be checked trajectory by trajectory, and not only on average.

\begin{acknowledgments}
Claude Opus 5.5 (Anthropic), an AI language model, has been used to assist with editing the text of this manuscript, and checking the consistency of derivations. All content generated with its assistance was reviewed, verified, and revised by the authors, who take full responsibility for the scientific content of this work.
\end{acknowledgments}

\onecolumngrid
\appendix

\section{Derivations for the single- and two-qubit SGAD models}
\label{app:sgad_currents}
In this appendix we derive the results for the SGAD models that are used in Sec.~\ref{sec:sgad_results}: the equivalence of the two forms of the master equation, the heat and spin currents and the relation between them, the photocurrents and their link to the heat and spin currents, the steady states, and the properties of the quantum trajectories and of the homodyne current. We use $\sigma_\pm = \frac{1}{2}(\sigma_x \pm i\sigma_y)$, with $\sigma_+ = \ket{e}\bra{g}$, and abbreviate
\begin{equation}\label{eq:appB_abbrev}
    \mathsf{c} = \cosh(2r), \qquad \mathsf{s} = \sinh(2r), \qquad \Gamma = \gamma_0\left(2N_{\rm th} + 1\right),
\end{equation}
with $\Gamma$ as in Eq.~\eqref{eq:sgad1_Jph_ss}. For the two-qubit model these quantities carry the index $(i)$ of the bath.

\subsection{Adjoint generator}
\label{app:sgad_adjoint}
All currents in this appendix are rates of change of expectation values. For a master equation $\dot\rho = \mathcal{L}\rho$ one has $\frac{d}{dt}\langle O\rangle = {\rm Tr}\left[O\,\mathcal{L}\rho\right] = \langle\mathcal{L}^\dagger O\rangle$, where the adjoint generator follows from the cyclic property of the trace, ${\rm Tr}\left[O A\rho B\right] = {\rm Tr}\left[\rho\, B O A\right]$. For Eq.~\eqref{eq:Single_Qubit_SGAD},
\begin{equation}\label{eq:appB_adjoint}
    \mathcal{L}^\dagger O = i\left[H_s, O\right] + \gamma_0(N+1)\,\mathcal{D}^\dagger[\sigma_-]O + \gamma_0 N\,\mathcal{D}^\dagger[\sigma_+]O
    - \gamma_0 M\,\sigma_+ O\sigma_+ - \gamma_0 M^*\,\sigma_- O\sigma_-,
\end{equation}
where $\mathcal{D}^\dagger[A]O = A^\dagger O A - \frac{1}{2}\left\{A^\dagger A, O\right\}$. Using $\sigma_+\sigma_- = \frac{1}{2}(1 + \sigma_z)$, $\sigma_-\sigma_+ = \frac{1}{2}(1 - \sigma_z)$, $\sigma_\pm^2 = 0$, $\sigma_\mp\sigma_z\sigma_\pm = \pm\sigma_\mp\sigma_\pm$ and $\{\sigma_z, \sigma_{x}\} = \{\sigma_z, \sigma_{y}\} = 0$, the dissipative parts act on the Pauli operators as
\begin{equation}\label{eq:appB_table}
\begin{aligned}
    \mathcal{D}^\dagger[\sigma_-]\sigma_z &= -(1 + \sigma_z), &\qquad \mathcal{D}^\dagger[\sigma_+]\sigma_z &= 1 - \sigma_z, &\qquad \sigma_\pm\sigma_z\sigma_\pm &= 0, \\
    \mathcal{D}^\dagger[\sigma_\mp]\sigma_x &= -\tfrac{1}{2}\sigma_x, & \sigma_+\sigma_x\sigma_+ &= \sigma_+, & \sigma_-\sigma_x\sigma_- &= \sigma_-, \\
    \mathcal{D}^\dagger[\sigma_\mp]\sigma_y &= -\tfrac{1}{2}\sigma_y, & \sigma_+\sigma_y\sigma_+ &= i\sigma_+, & \sigma_-\sigma_y\sigma_- &= -i\sigma_-,
\end{aligned}
\end{equation}
where the second and third rows hold for both signs of $\mp$. The terms of Eq.~\eqref{eq:appB_adjoint} that depend on the squeezing combine with the help of
\begin{equation}\label{eq:appB_NM}
\begin{gathered}
    2N + 1 = \left(2N_{\rm th} + 1\right)\mathsf{c}, \qquad
    N(N+1) - |M|^2 = N_{\rm th}\left(N_{\rm th} + 1\right), \\
    M\sigma_+ + M^*\sigma_- = -\frac{2N_{\rm th}+1}{2}\,\mathsf{s}\left(\cos\phi\,\sigma_x - \sin\phi\,\sigma_y\right), \qquad
    i\left(M\sigma_+ - M^*\sigma_-\right) = \frac{2N_{\rm th}+1}{2}\,\mathsf{s}\left(\sin\phi\,\sigma_x + \cos\phi\,\sigma_y\right).
\end{gathered}
\end{equation}
The first two identities follow from $N = \frac{1}{2}\left[(2N_{\rm th}+1)\mathsf{c} - 1\right]$ and $|M| = \frac{1}{2}(2N_{\rm th}+1)\mathsf{s}$, together with $\mathsf{c}^2 - \mathsf{s}^2 = 1$. The last two follow from $M = -\frac{1}{2}(2N_{\rm th}+1)\,\mathsf{s}\,e^{i\phi}$ and $\sigma_\pm = \frac{1}{2}(\sigma_x \pm i\sigma_y)$.

\subsection{Equivalence of the two forms of the SGAD master equation}
\label{app:sgad_equivalence}
Here we show that Eqs.~\eqref{eq:Single_Qubit_SGAD} and~\eqref{eq:Bogoliuvob_Transformed_Single_Qubit_SGAD} generate the same dynamics~\cite{srikanth2008, omkar2013dissipative}. With $R = \sigma_-\cosh r + e^{i\phi}\sigma_+\sinh r$ and $R^\dagger = \sigma_+\cosh r + e^{-i\phi}\sigma_-\sinh r$,
\begin{equation}\label{eq:appB_RrhoR}
\begin{aligned}
    R\rho R^\dagger &= \cosh^2 r\,\sigma_-\rho\sigma_+ + \sinh^2 r\,\sigma_+\rho\sigma_-
    + \tfrac{1}{2}\sinh(2r)\left(e^{i\phi}\sigma_+\rho\sigma_+ + e^{-i\phi}\sigma_-\rho\sigma_-\right), \\
    R^\dagger\rho R &= \cosh^2 r\,\sigma_+\rho\sigma_- + \sinh^2 r\,\sigma_-\rho\sigma_+
    + \tfrac{1}{2}\sinh(2r)\left(e^{i\phi}\sigma_+\rho\sigma_+ + e^{-i\phi}\sigma_-\rho\sigma_-\right),
\end{aligned}
\end{equation}
and, since $\sigma_\pm^2 = 0$,
\begin{equation}\label{eq:appB_RdR}
    R^\dagger R = \cosh^2 r\,\sigma_+\sigma_- + \sinh^2 r\,\sigma_-\sigma_+ = \tfrac{1}{2}\left(\mathsf{c} + \sigma_z\right), \qquad
    R R^\dagger = \cosh^2 r\,\sigma_-\sigma_+ + \sinh^2 r\,\sigma_+\sigma_- = \tfrac{1}{2}\left(\mathsf{c} - \sigma_z\right).
\end{equation}
Adding $R_1\rho R_1^\dagger + R_2\rho R_2^\dagger$ with the weights $\gamma_0(N_{\rm th}+1)$ and $\gamma_0 N_{\rm th}$, the coefficient of $\sigma_-\rho\sigma_+$ is $\gamma_0\left[(N_{\rm th}+1)\cosh^2 r + N_{\rm th}\sinh^2 r\right] = \gamma_0(N+1)$, that of $\sigma_+\rho\sigma_-$ is $\gamma_0\left[(N_{\rm th}+1)\sinh^2 r + N_{\rm th}\cosh^2 r\right] = \gamma_0 N$, and that of $\sigma_+\rho\sigma_+$ is $\frac{\gamma_0}{2}(2N_{\rm th}+1)\,\mathsf{s}\,e^{i\phi} = -\gamma_0 M$ (and its Hermitian conjugate for $\sigma_-\rho\sigma_-$). The anticommutator terms agree in the same way, $R_1^\dagger R_1 + R_2^\dagger R_2 = \gamma_0(N+1)\sigma_+\sigma_- + \gamma_0 N\sigma_-\sigma_+$, and the $M$-terms of Eq.~\eqref{eq:Single_Qubit_SGAD} have no anticommutator part, because $\sigma_\pm\sigma_\pm = 0$. The two master equations are therefore identical.

This can be stated more generally with the matrix $K$ of Eq.~\eqref{eq:sgad1_K}. Any set of jump operators $L_k = \sum_j u_{kj}v_j$, with $v_1 = \sigma_-$ and $v_2 = \sigma_+$, gives $\sum_k L_k\rho L_k^\dagger = \sum_{j,l}\left(\sum_k u_{kj}u_{kl}^*\right)v_j\rho v_l^\dagger$, so it reproduces the master equation if and only if
\begin{equation}\label{eq:appB_Kdecomp}
    K = \sum_k \mathbf{a}_k\mathbf{a}_k^\dagger, \qquad (\mathbf{a}_k)_j = u_{kj}.
\end{equation}
Such a decomposition exists only if $K$ is positive semidefinite. Here ${\rm Tr}\,K = \gamma_0(2N+1) > 0$ and, by Eq.~\eqref{eq:appB_NM}, $\det K = \gamma_0^2\left[N(N+1) - |M|^2\right] = \gamma_0^2 N_{\rm th}(N_{\rm th}+1) \geq 0$, so a valid set of jump operators exists. The operators $R_1$ and $R_2$ correspond to $\mathbf{a}_1 = \sqrt{\gamma_0(N_{\rm th}+1)}\,(\cosh r, e^{i\phi}\sinh r)^{T}$ and $\mathbf{a}_2 = \sqrt{\gamma_0 N_{\rm th}}\,(e^{-i\phi}\sinh r, \cosh r)^{T}$. The $\sigma_\pm$ unraveling of Appendix~\ref{app:sgad_methodA} instead uses $\mathbf{a}_1 \propto (1, 0)^T$ and $\mathbf{a}_2 \propto (0, 1)^T$, which give a diagonal $K$ and therefore do not satisfy Eq.~\eqref{eq:appB_Kdecomp} for $M \neq 0$. At $T = 0$, $\det K = 0$, $K$ has rank one, and the single vector $\mathbf{a}_1$ suffices. The decomposition~\eqref{eq:appB_Kdecomp} is not unique: any unitary mixture $L_k' = \sum_l V_{kl}L_l$ gives the same $K$ and is a different, equally valid detection scheme~\cite{wiseman2010quantum}. In the main text we use $R_1$ and $R_2$ because of the physical meaning discussed in Sec.~\ref{sec:sgad_single}.

\subsection{Single qubit: Bloch equations}
\label{app:sgad_bloch}
With $H_s = \frac{\Delta}{2}\sigma_z + \Omega\sigma_x$ and $[\sigma_j, \sigma_k] = 2i\epsilon_{jkl}\sigma_l$, the Hamiltonian part of Eq.~\eqref{eq:appB_adjoint} gives
\begin{equation}\label{eq:appB_comm}
    i[H_s, \sigma_z] = 2\Omega\sigma_y, \qquad i[H_s, \sigma_x] = -\Delta\sigma_y, \qquad i[H_s, \sigma_y] = \Delta\sigma_x - 2\Omega\sigma_z.
\end{equation}
Inserting Eqs.~\eqref{eq:appB_table}, \eqref{eq:appB_NM} and~\eqref{eq:appB_comm} into Eq.~\eqref{eq:appB_adjoint} gives the Bloch equations
\begin{equation}\label{eq:appB_bloch}
\begin{aligned}
    \frac{d}{dt}\langle\sigma_x\rangle &= -\Delta\langle\sigma_y\rangle - \frac{\Gamma}{2}\left[\left(\mathsf{c} - \mathsf{s}\cos\phi\right)\langle\sigma_x\rangle + \mathsf{s}\sin\phi\,\langle\sigma_y\rangle\right]
    = -\Delta\langle\sigma_y\rangle - \frac{\Gamma}{2}X_\phi, \\
    \frac{d}{dt}\langle\sigma_y\rangle &= \Delta\langle\sigma_x\rangle - 2\Omega\langle\sigma_z\rangle - \frac{\Gamma}{2}\left[\mathsf{s}\sin\phi\,\langle\sigma_x\rangle + \left(\mathsf{c} + \mathsf{s}\cos\phi\right)\langle\sigma_y\rangle\right], \\
    \frac{d}{dt}\langle\sigma_z\rangle &= 2\Omega\langle\sigma_y\rangle - \gamma_0 - \Gamma\,\mathsf{c}\,\langle\sigma_z\rangle,
\end{aligned}
\end{equation}
with $X_\phi$ defined below Eq.~\eqref{eq:sgad1_Jq}. The squeezing does not enter the equation for $\langle\sigma_z\rangle$ except through $\mathsf{c}$, because $\sigma_\pm\sigma_z\sigma_\pm = 0$. In the equations for the coherences it makes the two quadratures decay at the different rates $\frac{\Gamma}{2}(\mathsf{c} \mp \mathsf{s}\cos\phi)$ and couples them through $\frac{\Gamma}{2}\mathsf{s}\sin\phi$~\cite{gardiner1986inhibition}. The decay matrix of $(\langle\sigma_x\rangle, \langle\sigma_y\rangle)$ is symmetric, and its determinant is $\frac{\Gamma^2}{4}\left(\mathsf{c}^2 - \mathsf{s}^2\right) = \frac{\Gamma^2}{4}$, independent of $r$ and $\phi$.

\subsection{Single qubit: heat and spin currents}
\label{app:sgad_heat_spin}
The spin current is $J_s = \langle\mathcal{L}^\dagger\sigma_z\rangle$, which is the third line of Eq.~\eqref{eq:appB_bloch}. Writing $\gamma_0 + \Gamma\mathsf{c}\langle\sigma_z\rangle = \gamma_0\left[1 + (2N_{\rm th}+1)\mathsf{c}\langle\sigma_z\rangle\right]$ gives Eq.~\eqref{eq:sgad1_Js}. We call the second term the bath part of the spin current,
\begin{equation}\label{eq:appB_jB}
    j_{\mathcal{B}} = -\gamma_0\left[1 + \left(2N_{\rm th}+1\right)\mathsf{c}\,\langle\sigma_z\rangle\right] = -2\gamma_0(N+1)\langle\sigma_+\sigma_-\rangle + 2\gamma_0 N\langle\sigma_-\sigma_+\rangle,
\end{equation}
so that $J_s = 2\Omega\langle\sigma_y\rangle + j_{\mathcal{B}}$. The second form shows that $j_{\mathcal{B}}$ is the rate at which the bath raises the qubit, minus the rate at which it lowers it, each changing $\langle\sigma_z\rangle$ by $2$.

The heat current is $J_q = \langle\mathcal{L}^\dagger H_s\rangle$. Since $\mathcal{L}^\dagger$ is linear and $H_s = \frac{\Delta}{2}\sigma_z + \Omega\sigma_x$,
\begin{equation}\label{eq:appB_Jq_split}
    J_q = \frac{\Delta}{2}\frac{d}{dt}\langle\sigma_z\rangle + \Omega\frac{d}{dt}\langle\sigma_x\rangle = \frac{\Delta}{2}J_s + \Omega\frac{d}{dt}\langle\sigma_x\rangle.
\end{equation}
This is the relation between heat and spin currents quoted in Sec.~\ref{sec:sgad_single}. Inserting the first and third lines of Eq.~\eqref{eq:appB_bloch}, the coherent terms $\Delta\Omega\langle\sigma_y\rangle$ and $-\Omega\Delta\langle\sigma_y\rangle$ cancel, and
\begin{equation}\label{eq:appB_Jq}
    J_q = \frac{\Delta}{2}\,j_{\mathcal{B}} - \frac{\Gamma\Omega}{2}X_\phi,
\end{equation}
which is Eq.~\eqref{eq:sgad1_Jq}. The cancellation is the statement that the Hamiltonian part of the evolution does not change $\langle H_s\rangle$, since $i[H_s, H_s] = 0$; only the bath terms remain. The difference $J_q - \frac{\Delta}{2}J_s = \Omega\frac{d}{dt}\langle\sigma_x\rangle = -\Delta\Omega\langle\sigma_y\rangle - \frac{\Gamma\Omega}{2}X_\phi$ is the rate of change of the energy $\Omega\langle\sigma_x\rangle$ stored in the drive term. Its coherent part, $-\Delta\Omega\langle\sigma_y\rangle$, only exchanges energy between the two terms of $H_s$. For the ground state, $\langle\sigma_x\rangle = \langle\sigma_y\rangle = 0$ and $\langle\sigma_z\rangle = -1$, so Eq.~\eqref{eq:appB_jB} gives $j_{\mathcal{B}} = \gamma_0\left[(2N_{\rm th}+1)\mathsf{c} - 1\right] = 2\gamma_0 N$ and hence $J_q(0) = \frac{\Delta}{2}J_s(0) = \gamma_0 N\Delta$, as stated in Sec.~\ref{sec:sgad_single}.

\subsection{Single qubit: photocurrent and its link to the heat and spin currents}
\label{app:sgad_link}
For the tilted Liouvillian~\eqref{eq:sgad1_Lchi_B}, only the jump terms depend on $\chi$, and Eq.~\eqref{eq:Average_Photocurrent} gives
$J_{\rm ph} = -{\rm Tr}\left(R_1\rho R_1^\dagger\right) + {\rm Tr}\left(R_2\rho R_2^\dagger\right) = \gamma_0 N_{\rm th}\langle RR^\dagger\rangle - \gamma_0(N_{\rm th}+1)\langle R^\dagger R\rangle$. With Eq.~\eqref{eq:appB_RdR},
\begin{equation}\label{eq:appB_Jph}
    J_{\rm ph} = \frac{\gamma_0 N_{\rm th}}{2}\left(\mathsf{c} - \langle\sigma_z\rangle\right) - \frac{\gamma_0(N_{\rm th}+1)}{2}\left(\mathsf{c} + \langle\sigma_z\rangle\right)
    = -\frac{\gamma_0}{2}\left[\mathsf{c} + \left(2N_{\rm th}+1\right)\langle\sigma_z\rangle\right],
\end{equation}
which is Eq.~\eqref{eq:sgad1_Jph}. Both $j_{\mathcal{B}}$, Eq.~\eqref{eq:appB_jB}, and $J_{\rm ph}$ depend on the state only through $\langle\sigma_z\rangle$. Solving Eq.~\eqref{eq:appB_Jph} for $(2N_{\rm th}+1)\langle\sigma_z\rangle = -2J_{\rm ph}/\gamma_0 - \mathsf{c}$ and inserting it in Eq.~\eqref{eq:appB_jB} gives
\begin{equation}\label{eq:appB_link}
    j_{\mathcal{B}} = -\gamma_0 + 2\mathsf{c}\,J_{\rm ph} + \gamma_0\mathsf{c}^2 = 2\cosh(2r)\,J_{\rm ph} + \gamma_0\sinh^2(2r),
\end{equation}
which holds at all times and for any state. With $J_s = 2\Omega\langle\sigma_y\rangle + j_{\mathcal{B}}$ and Eq.~\eqref{eq:appB_Jq},
\begin{equation}\label{eq:appB_relations}
    J_s = 2\Omega\langle\sigma_y\rangle + 2\cosh(2r)\,J_{\rm ph} + \gamma_0\sinh^2(2r), \qquad
    J_q = \Delta\cosh(2r)\,J_{\rm ph} + \frac{\gamma_0\Delta}{2}\sinh^2(2r) - \frac{\Gamma\Omega}{2}X_\phi.
\end{equation}
The second relation is the one in Eq.~\eqref{eq:sgad1_relations}. The first one agrees with the form given there: using $\mathsf{c} - 1 = 2\sinh^2 r$, $\mathsf{s}^2 = 4\sinh^2 r\cosh^2 r$ and Eq.~\eqref{eq:appB_Jph},
\begin{equation}
    2(\mathsf{c} - 1)J_{\rm ph} + \gamma_0\mathsf{s}^2
    = -2\gamma_0\sinh^2 r\left[\mathsf{c} + (2N_{\rm th}+1)\langle\sigma_z\rangle\right] + 4\gamma_0\sinh^2 r\cosh^2 r
    = 2\gamma_0\sinh^2 r\left[1 - (2N_{\rm th}+1)\langle\sigma_z\rangle\right],
\end{equation}
where we used $2\cosh^2 r - \mathsf{c} = 1$. For $r = 0$ both forms reduce to $j_{\mathcal{B}} = 2J_{\rm ph}$.

\subsection{Single qubit: steady state}
\label{app:sgad_steady}
In the steady state the left-hand sides of Eq.~\eqref{eq:appB_bloch} vanish. With the abbreviations $a = \frac{\Gamma}{2}(\mathsf{c} - \mathsf{s}\cos\phi)$, $b = \frac{\Gamma}{2}(\mathsf{c} + \mathsf{s}\cos\phi)$ and $e = \frac{\Gamma}{2}\mathsf{s}\sin\phi$, the first two lines read
\begin{equation}
    a\langle\sigma_x\rangle + (\Delta + e)\langle\sigma_y\rangle = 0, \qquad (\Delta - e)\langle\sigma_x\rangle - b\langle\sigma_y\rangle = 2\Omega\langle\sigma_z\rangle.
\end{equation}
Eliminating $\langle\sigma_x\rangle$ and using $ab - e^2 = \frac{\Gamma^2}{4}(\mathsf{c}^2 - \mathsf{s}^2) = \frac{\Gamma^2}{4}$ gives
\begin{equation}\label{eq:appB_ss_xy}
    \langle\sigma_y\rangle = -\frac{8\Omega a}{4\Delta^2 + \Gamma^2}\langle\sigma_z\rangle, \qquad
    \langle\sigma_x\rangle = -\frac{\Delta + e}{a}\langle\sigma_y\rangle.
\end{equation}
Inserting $\langle\sigma_y\rangle$ into the third line of Eq.~\eqref{eq:appB_bloch}, with $16\Omega^2 a = 8\Omega^2\Gamma(\mathsf{c} - \mathsf{s}\cos\phi)$, gives
\begin{equation}\label{eq:appB_ss_z}
    \langle\sigma_z\rangle_{\rm ss} = -\frac{\gamma_0\left(4\Delta^2 + \Gamma^2\right)}{\Gamma Q} = -\frac{4\Delta^2 + \Gamma^2}{\left(2N_{\rm th}+1\right)Q}, \qquad
    Q = \mathsf{c}\left(4\Delta^2 + \Gamma^2 + 8\Omega^2\right) - 8\Omega^2\mathsf{s}\cos\phi.
\end{equation}
Because the decay matrix has the determinant $\Gamma^2/4$, independently of $\phi$, the squeezing phase enters the populations only through $\cos\phi$, via the decay rate $a$ of the quadrature $\langle\sigma_x\rangle$ that the drive $\Omega\sigma_x$ couples to. Inserting Eq.~\eqref{eq:appB_ss_z} into Eq.~\eqref{eq:appB_Jph},
\begin{equation}
    J_{\rm ph} = -\frac{\gamma_0}{2Q}\left[\mathsf{c}Q - \left(4\Delta^2 + \Gamma^2\right)\right]
    = -\frac{\gamma_0}{2Q}\left[\left(4\Delta^2 + \Gamma^2\right)\left(\mathsf{c}^2 - 1\right) + 8\Omega^2\mathsf{c}\left(\mathsf{c} - \mathsf{s}\cos\phi\right)\right],
\end{equation}
which is Eq.~\eqref{eq:sgad1_Jph_ss}, since $\mathsf{c}^2 - 1 = \mathsf{s}^2$. In the steady state $J_s = J_q = 0$, so Eq.~\eqref{eq:appB_relations} also gives $\langle\sigma_y\rangle_{\rm ss}$ and $X_\phi$ directly in terms of $J_{\rm ph}$.

\textit{Undriven qubit.}---For $\Omega = 0$, Eq.~\eqref{eq:appB_ss_xy} gives $\langle\sigma_x\rangle_{\rm ss} = \langle\sigma_y\rangle_{\rm ss} = 0$, and Eq.~\eqref{eq:appB_ss_z} gives $\langle\sigma_z\rangle_{\rm ss} = -1/\left[(2N_{\rm th}+1)\mathsf{c}\right]$. With Eq.~\eqref{eq:appB_Jph} this gives Eq.~\eqref{eq:sgad1_Jph_undriven}, $J_{\rm ph} = -\frac{\gamma_0}{2}(\mathsf{c} - 1/\mathsf{c}) = -\frac{\gamma_0}{2}\mathsf{s}^2/\mathsf{c}$. To obtain Eq.~\eqref{eq:sgad1_reversed_clicks}, note that ${\rm Tr}(\sigma_\pm\rho\sigma_\pm) = 0$, so by Eq.~\eqref{eq:appB_RrhoR} the click rates do not depend on the coherences. Each click rate splits into a part that lowers and a part that raises the qubit,
\begin{equation}
    {\rm Tr}\left(R_1\rho R_1^\dagger\right) = \underbrace{\gamma_0(N_{\rm th}+1)\cosh^2 r\,\rho_{ee}}_{\equiv A} + \underbrace{\gamma_0(N_{\rm th}+1)\sinh^2 r\,\rho_{gg}}_{\equiv C}, \qquad
    {\rm Tr}\left(R_2\rho R_2^\dagger\right) = \underbrace{\gamma_0 N_{\rm th}\sinh^2 r\,\rho_{ee}}_{\equiv B} + \underbrace{\gamma_0 N_{\rm th}\cosh^2 r\,\rho_{gg}}_{\equiv D},
\end{equation}
where $\rho_{ee}$ and $\rho_{gg}$ are the populations. The normal clicks are $A$ (an $R_1$ click that lowers the qubit) and $D$ (an $R_2$ click that raises it), and the reversed clicks are $C$ (an $R_1$ click that raises it) and $B$ (an $R_2$ click that lowers it). The qubit is lowered at the rate $A + B$ and raised at the rate $C + D$, so the bath part of the spin current is $j_{\mathcal{B}} = 2(C + D) - 2(A + B)$, which is the second form of Eq.~\eqref{eq:appB_jB}. Without drive, $J_s = j_{\mathcal{B}} = 0$ in the steady state, i.e., $D = A + B - C$. Inserting this into the counted current $J_{\rm ph} = -(A + C) + (B + D)$ gives
\begin{equation}\label{eq:appB_reversed}
    J_{\rm ph}\big|_{\Omega = 0} = 2(B - C) = -2\gamma_0\sinh^2 r\left[(N_{\rm th}+1)\rho_{gg} - N_{\rm th}\rho_{ee}\right],
\end{equation}
which is Eq.~\eqref{eq:sgad1_reversed_clicks}. With $\rho_{ee} - \rho_{gg} = \langle\sigma_z\rangle_{\rm ss} = -1/\left[(2N_{\rm th}+1)\mathsf{c}\right]$ it equals Eq.~\eqref{eq:sgad1_Jph_undriven}.

\subsection{Single qubit: quantum trajectories and homodyne current}
\label{app:sgad_traj}
\textit{State after a click.}---An $R_1$ click maps the conditional state to $R\rho_c R^\dagger/{\rm Tr}(R\rho_c R^\dagger)$. By Eq.~\eqref{eq:appB_RrhoR}, $\bra{e}R\rho_c R^\dagger\ket{e} = \sinh^2 r\,\rho_{gg}$ and ${\rm Tr}(R\rho_c R^\dagger) = \cosh^2 r\,\rho_{ee} + \sinh^2 r\,\rho_{gg}$, so the excited-state population after the click is $\sinh^2 r\,\rho_{gg}/(\cosh^2 r\,\rho_{ee} + \sinh^2 r\,\rho_{gg})$, as stated in Sec.~\ref{sec:sgad_single}. It vanishes only for $r = 0$ or $\rho_{gg} = 0$. An $R_2$ click gives, in the same way, the excited-state population $\cosh^2 r\,\rho_{gg}/(\sinh^2 r\,\rho_{ee} + \cosh^2 r\,\rho_{gg})$.

\textit{Homodyne current.}---With $L_1 = R_1$ ($\nu_1 = -1$), $L_2 = R_2$ ($\nu_2 = +1$) and $\phi_k = 0$, the quadratures in Eq.~\eqref{eq:Homodyne_Current} are $x_1 = \sqrt{\gamma_0(N_{\rm th}+1)}\,(R + R^\dagger)$ and $x_2 = \sqrt{\gamma_0 N_{\rm th}}\,(R^\dagger + R)$, which gives Eq.~\eqref{eq:sgad1_Jhom}. Using $e^{i\phi}\sigma_+ + e^{-i\phi}\sigma_- = \cos\phi\,\sigma_x - \sin\phi\,\sigma_y$,
\begin{equation}\label{eq:appB_RpRd}
    R + R^\dagger = \cosh r\,\sigma_x + \sinh r\left(e^{i\phi}\sigma_+ + e^{-i\phi}\sigma_-\right) = \left(\cosh r + \sinh r\cos\phi\right)\sigma_x - \sinh r\sin\phi\,\sigma_y.
\end{equation}
Over all qubit states, the largest value of $|\langle R + R^\dagger\rangle|$ is the length of this vector in the $x$--$y$ plane, $\left[(\cosh r + \sinh r\cos\phi)^2 + \sinh^2 r\sin^2\phi\right]^{1/2} = \left(\mathsf{c} + \mathsf{s}\cos\phi\right)^{1/2}$. The largest possible value of the homodyne current is therefore
\begin{equation}\label{eq:appB_Jhom_max}
    \left|J_{\rm hom}\right|_{\max} = \left|\sqrt{\gamma_0 N_{\rm th}} - \sqrt{\gamma_0(N_{\rm th}+1)}\right|\left[\cosh(2r) + \sinh(2r)\cos\phi\right]^{1/2}.
\end{equation}

\subsection{Two qubits: heat and spin currents}
\label{app:sgad2_heat_spin}
We now turn to the two-qubit model, Eq.~\eqref{eq:Two_Qubit_SGAD}, with $H = H_1 + H_2 + H_{12}$, $H_i = \frac{\Delta^{(i)}}{2}\sigma_z^{(i)}$ and $H_{12} = J_{12}\left(\sigma_x^{(1)}\sigma_x^{(2)} + \sigma_y^{(1)}\sigma_y^{(2)}\right) = 2J_{12}\left(\sigma_+^{(1)}\sigma_-^{(2)} + \sigma_-^{(1)}\sigma_+^{(2)}\right)$. The adjoint generator is $\mathcal{L}^\dagger O = i[H, O] + \mathcal{D}^{(1)\dagger}O + \mathcal{D}^{(2)\dagger}O$. By Sec.~\ref{app:sgad_equivalence}, each $\mathcal{D}^{(i)}$ can be written in the form of Eq.~\eqref{eq:Single_Qubit_SGAD}, with $\sigma_\pm \to \sigma_\pm^{(i)}$ and the parameters of bath $i$.

\textit{Magnetization balance.}---Take $O = \sigma_z^{(1)}$. The operators $R^{(2)}$ and $R^{(2)\dagger}$ act only on qubit $2$ and commute with $\sigma_z^{(1)}$, so $\mathcal{D}^{(2)\dagger}\sigma_z^{(1)} = 0$: a bath changes only the magnetization of its own qubit. By Eq.~\eqref{eq:appB_jB}, $\mathcal{D}^{(1)\dagger}\sigma_z^{(1)} = -\gamma^{(1)}\left[1 + (2N_{\rm th}^{(1)}+1)\cosh(2r^{(1)})\,\sigma_z^{(1)}\right]$, whose expectation value is Eq.~\eqref{eq:sgad2_jB}. In the Hamiltonian part, $[H_1, \sigma_z^{(1)}] = [H_2, \sigma_z^{(1)}] = 0$, and with $[\sigma_x, \sigma_z] = -2i\sigma_y$ and $[\sigma_y, \sigma_z] = 2i\sigma_x$,
\begin{equation}\label{eq:appB_j21}
    i\left[H_{12}, \sigma_z^{(1)}\right] = iJ_{12}\left(-2i\sigma_y^{(1)}\sigma_x^{(2)} + 2i\sigma_x^{(1)}\sigma_y^{(2)}\right) = 2J_{12}\left(\sigma_y^{(1)}\sigma_x^{(2)} - \sigma_x^{(1)}\sigma_y^{(2)}\right),
\end{equation}
whose expectation value is $j_{2,1}$ of Eq.~\eqref{eq:spin_current}. This gives the first line of Eq.~\eqref{eq:sgad2_balance}. Exchanging the qubits gives $i[H_{12}, \sigma_z^{(2)}] = -i[H_{12}, \sigma_z^{(1)}]$, since $H_{12}$ conserves $\sigma_z^{(1)} + \sigma_z^{(2)}$, and hence the second line.

\textit{Heat currents.}---By Eq.~\eqref{eq:heat_currents} and $H_1 = \frac{\Delta^{(1)}}{2}\sigma_z^{(1)}$,
\begin{equation}\label{eq:appB_heat2}
    \mathcal{J}_{21} = i\,{\rm Tr}\left(\left[H_{12}, H_1\right]\rho\right) = \frac{\Delta^{(1)}}{2}\langle i[H_{12}, \sigma_z^{(1)}]\rangle = \frac{\Delta^{(1)}}{2}\,j_{2,1}, \qquad
    \mathcal{J}_{\mathcal{B}_i i} = {\rm Tr}\left[H_i\,\mathcal{D}^{(i)}(\rho)\right] = \frac{\Delta^{(i)}}{2}\,j_{\mathcal{B}_i i},
\end{equation}
which is Eq.~\eqref{eq:sgad2_heat}. Multiplying Eq.~\eqref{eq:sgad2_balance} by $\Delta^{(i)}/2$ gives the energy balance~\eqref{eq:node_balance} at each node. Unlike for the driven single qubit, Eq.~\eqref{eq:appB_Jq_split}, there is no further term, because $H_i$ is the only part of $H$ that belongs to node $i$ and it is proportional to $\sigma_z^{(i)}$.

\textit{Laboratory frame.}---The rotating frame is reached with $U(t) = \exp\left[i\omega_s t\left(\sigma_z^{(1)} + \sigma_z^{(2)}\right)/2\right]$. The operators $\sigma_z^{(i)}$ and $\sigma_y^{(1)}\sigma_x^{(2)} - \sigma_x^{(1)}\sigma_y^{(2)} = -2i\left(\sigma_+^{(1)}\sigma_-^{(2)} - \sigma_-^{(1)}\sigma_+^{(2)}\right)$ commute with $\sigma_z^{(1)} + \sigma_z^{(2)}$, so their expectation values, and with them $j_{2,1}$, are the same in both frames. In the laboratory frame the dissipator differs only by $M^{(i)} \to M^{(i)}e^{-2i\omega_s t}$, which does not enter $\mathcal{D}^{(i)\dagger}\sigma_z^{(i)}$, because $\sigma_\pm\sigma_z\sigma_\pm = 0$. Hence $j_{\mathcal{B}_i i}$ is also the same in both frames. The heat currents in the laboratory frame follow from Eq.~\eqref{eq:appB_heat2} with the node Hamiltonians $\frac{\omega^{(i)}}{2}\sigma_z^{(i)}$, i.e., with $\Delta^{(i)} \to \omega^{(i)}$.

\textit{Kirchhoff's law and initial values.}---In the steady state $\frac{d}{dt}\langle\sigma_z^{(i)}\rangle = 0$, and Eq.~\eqref{eq:sgad2_balance} gives $j_{\mathcal{B}_2 2} = j_{2,1} = -j_{\mathcal{B}_1 1}$; multiplied by $\Delta^{(i)}/2$, this is Eq.~\eqref{eq:kirchhoff}. For $\rho(0) = \ket{gg}\bra{gg}$ all coherences vanish, so $j_{2,1}(0) = 0$, and Eq.~\eqref{eq:sgad2_jB} with $\langle\sigma_z^{(i)}\rangle = -1$ gives $j_{\mathcal{B}_i i}(0) = \gamma^{(i)}\left[(2N_{\rm th}^{(i)}+1)\cosh(2r^{(i)}) - 1\right] = 2\gamma^{(i)}N^{(i)} > 0$. For $\Delta^{(1)} = \Delta^{(2)}$, $H_{12}$ couples $\ket{eg}$ and $\ket{ge}$ with the matrix element $2J_{12}$. Its eigenvalues in this subspace are $\pm 2J_{12}$, so an excitation hops between the qubits with the frequency $4J_{12}$, which is the oscillation frequency of $j_{2,1}$ in Fig.~\ref{fig:sgad2_currents}(a).

\subsection{Two qubits: photocurrents}
\label{app:sgad2_link}
In the tilted Liouvillian~\eqref{eq:sgad2_Lchi}, $\chi^{(i)}$ multiplies only the jump terms of bath $i$. Hence $-i\partial_{\chi^{(i)}}$ at $\boldsymbol{\chi} = 0$ gives $J_{\rm ph}^{(i)} = \gamma^{(i)}N_{\rm th}^{(i)}\langle R^{(i)}R^{(i)\dagger}\rangle - \gamma^{(i)}(N_{\rm th}^{(i)}+1)\langle R^{(i)\dagger}R^{(i)}\rangle$. Equation~\eqref{eq:appB_RdR} holds for each qubit separately, so the second line of Eq.~\eqref{eq:sgad2_Jph} follows exactly as Eq.~\eqref{eq:appB_Jph}, and eliminating $\langle\sigma_z^{(i)}\rangle$ between Eqs.~\eqref{eq:sgad2_jB} and~\eqref{eq:sgad2_Jph} gives Eq.~\eqref{eq:sgad2_link} as in Eq.~\eqref{eq:appB_link}. The coupling $H_{12}$ does not enter either expression; it affects the photocurrents only through $\langle\sigma_z^{(i)}\rangle$.

\textit{Steady state.}---Inserting Kirchhoff's law, $j_{\mathcal{B}_1 1} = -j_{2,1}$ and $j_{\mathcal{B}_2 2} = j_{2,1}$, into Eq.~\eqref{eq:sgad2_link} and solving for $J_{\rm ph}^{(i)}$ gives
\begin{equation}
    J_{\rm ph}^{(1)} = -\frac{\gamma^{(1)}\sinh^2(2r^{(1)})}{2\cosh(2r^{(1)})} - \frac{j_{2,1}}{2\cosh(2r^{(1)})}, \qquad
    J_{\rm ph}^{(2)} = -\frac{\gamma^{(2)}\sinh^2(2r^{(2)})}{2\cosh(2r^{(2)})} + \frac{j_{2,1}}{2\cosh(2r^{(2)})}.
\end{equation}
The first terms are the undriven single-qubit values $J_{{\rm ph},0}^{(i)}$, Eq.~\eqref{eq:sgad1_Jph_undriven}, which gives Eq.~\eqref{eq:sgad2_link_ss}. Using $j_{2,1} = \frac{2}{\Delta^{(1)}}\mathcal{J}_{21}$ from Eq.~\eqref{eq:appB_heat2} in the first relation gives $\mathcal{J}_{21} = -\Delta^{(1)}\cosh(2r^{(1)})\left[J_{\rm ph}^{(1)} - J_{{\rm ph},0}^{(1)}\right]$. For $\gamma^{(1)} = \gamma^{(2)}$ and $r^{(1)} = r^{(2)} = r$ the two offsets are equal, and subtracting the two relations gives Eq.~\eqref{eq:sgad2_diff}. These relations use only Eq.~\eqref{eq:sgad2_link} and $\frac{d}{dt}\langle\sigma_z^{(i)}\rangle = 0$, so they hold for all parameters of Eq.~\eqref{eq:Two_Qubit_SGAD}.

\textit{Evolution between clicks.}---With $n_{\rm exc} = \sigma_+^{(1)}\sigma_-^{(1)} + \sigma_+^{(2)}\sigma_-^{(2)}$, the effective Hamiltonian is $H_{\rm eff} = H - \frac{i}{2}\sum_{i,j}R_j^{(i)\dagger}R_j^{(i)}$, and by Eq.~\eqref{eq:appB_RdR} $\sum_j R_j^{(i)\dagger}R_j^{(i)} = \gamma^{(i)}\left[(N^{(i)}+1)\sigma_+^{(i)}\sigma_-^{(i)} + N^{(i)}\sigma_-^{(i)}\sigma_+^{(i)}\right]$. This is diagonal in the basis $\ket{ab}$, $a, b \in \{e, g\}$, and $H$ conserves $n_{\rm exc}$, so $[H_{\rm eff}, n_{\rm exc}] = 0$. A state with a definite number of excitations therefore keeps it until the next click. A click of $R_1^{(1)} \propto \sigma_-^{(1)}\cosh r^{(1)} + e^{i\phi^{(1)}}\sigma_+^{(1)}\sinh r^{(1)}$ maps $\ket{eg} \to \cosh r^{(1)}\ket{gg}$ and $\ket{ge} \to e^{i\phi^{(1)}}\sinh r^{(1)}\ket{ee}$, which gives the example of Sec.~\ref{sec:sgad_two}.

\subsection{Two qubits: homodyne current and a parity symmetry}
\label{app:sgad2_parity}
The homodyne current~\eqref{eq:sgad2_Jhom} follows from Eq.~\eqref{eq:appB_RpRd} applied to qubit $1$. To see why its average vanishes in the steady state, consider the parity operator
\begin{equation}
    \Pi = \sigma_z^{(1)}\sigma_z^{(2)} = (-1)^{n_{\rm exc}},
\end{equation}
which is $+1$ on $\ket{gg}$ and $\ket{ee}$ and $-1$ on $\ket{eg}$ and $\ket{ge}$. The Hamiltonian $H$ conserves $n_{\rm exc}$, so $\Pi H\Pi = H$. Each $R^{(i)}$ changes $n_{\rm exc}$ by $\pm 1$, so $\Pi R_j^{(i)}\Pi = -R_j^{(i)}$. Since the jump operators enter Eq.~\eqref{eq:Two_Qubit_SGAD} in pairs,
\begin{equation}
    \mathcal{L}\left(\Pi\rho\Pi\right) = \Pi\left(\mathcal{L}\rho\right)\Pi.
\end{equation}
Write $\rho = \rho_{\rm even} + \rho_{\rm odd}$, with $\rho_{\rm even/odd} = \frac{1}{2}(\rho \pm \Pi\rho\Pi)$. The part $\rho_{\rm odd}$ contains exactly the matrix elements $\bra{a}\rho\ket{b}$ with odd $n_a - n_b$. By the symmetry, $\rho_{\rm even}$ and $\rho_{\rm odd}$ evolve independently. Since $\Pi\sigma_{x,y}^{(1)}\Pi = -\sigma_{x,y}^{(1)}$, ${\rm Tr}(\sigma_{x,y}^{(1)}\rho_{\rm even}) = 0$, and $\langle\sigma_x^{(1)}\rangle$ and $\langle\sigma_y^{(1)}\rangle$ come from $\rho_{\rm odd}$ alone. If $\rho_{\rm ss}$ is a steady state, so is $\Pi\rho_{\rm ss}\Pi$; for a unique steady state, $\Pi\rho_{\rm ss}\Pi = \rho_{\rm ss}$, so $\rho_{\rm odd} = 0$ and $J_{\rm hom}^{(1)} = 0$. For $\rho(0) = \ket{gg}\bra{gg}$, $\rho_{\rm odd} = 0$ at $t = 0$ and therefore at all times. The same argument, with $\Pi = \sigma_z$, applies to the undriven single qubit, for which $\langle\sigma_x\rangle_{\rm ss} = \langle\sigma_y\rangle_{\rm ss} = 0$ [Eq.~\eqref{eq:appB_ss_xy} with $\Omega = 0$]. The drive $\Omega\sigma_x$ anticommutes with $\sigma_z$ and breaks the symmetry, which is why the homodyne current of the driven qubit, Eq.~\eqref{eq:sgad1_Jhom}, is nonzero in the steady state. The largest possible value of $|J_{\rm hom}^{(1)}|$ is Eq.~\eqref{eq:appB_Jhom_max} with the parameters of bath $1$; for those of Fig.~\ref{fig:sgad2_homodyne} it is $1.18$.

\section{An inconsistent unraveling of the SGAD master equation}
\label{app:sgad_methodA}
In this appendix we describe the unraveling of Eq.~\eqref{eq:Single_Qubit_SGAD} in which $\sigma_-$ and $\sigma_+$ are taken as the jump operators, which we call the $\sigma_\pm$ unraveling, and we show why it fails. We include it because it is the most natural first guess, and because its averaged quantities look reasonable. We compare it with the unraveling of Sec.~\ref{sec:sgad_single}, with the jump operators $R_1$ and $R_2$, which we call the Bogoliubov unraveling. Quantities of the $\sigma_\pm$ unraveling are marked with a tilde.

\begin{figure*}
    \centering
    \includegraphics[width=\textwidth]{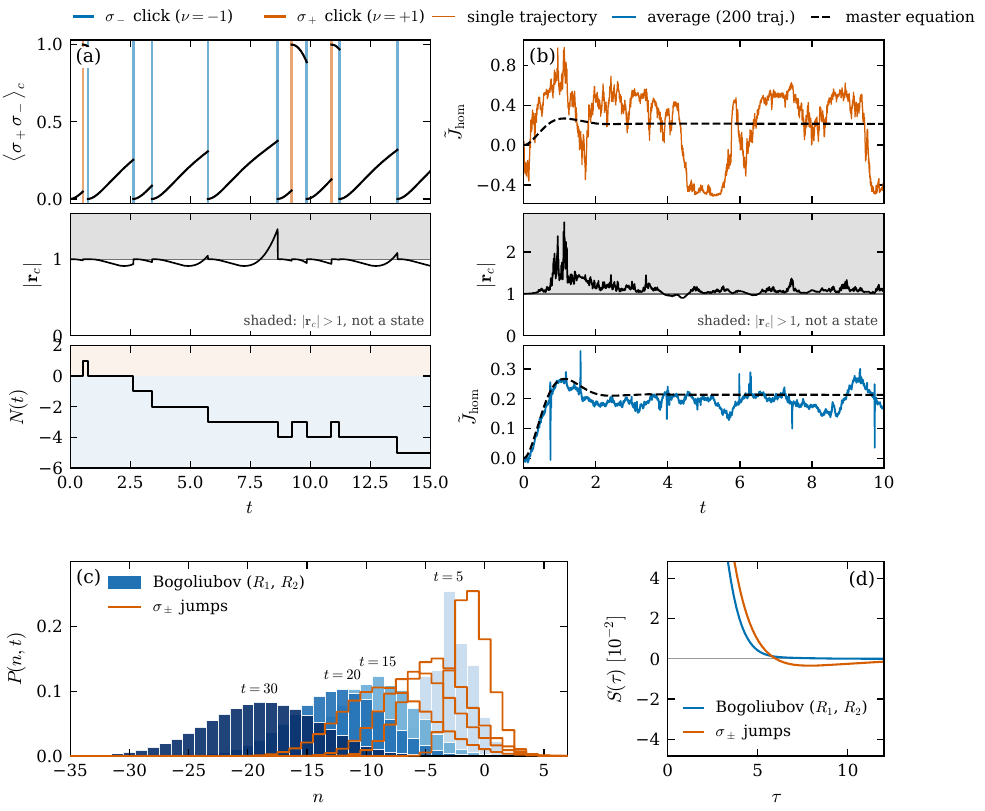}
    \caption{The $\sigma_\pm$ unraveling ($\sigma_\pm$ as jump operators, $M$-terms in the no-click evolution) gives unphysical trajectories. (a) One quantum-jump trajectory: excited-state population $\langle\sigma_+\sigma_-\rangle_c$ with clicks of $\sigma_-$ (blue, $\nu_1 = -1$) and $\sigma_+$ (orange, $\nu_2 = +1$); length $|\mathbf{r}_c|$ of the Bloch vector of the conditional state; and counted charge $N(t)$. Parameters as in Fig.~\ref{fig:sgad1_photodetection}(a,b). (b) Homodyne detection with $\sigma_\pm$: conditional current $\tilde{J}_{\rm hom}$ for one trajectory (orange), its $|\mathbf{r}_c|$, and the average over $200$ trajectories (blue) with the master-equation result (dashed). Parameters as in Fig.~\ref{fig:sgad1_homodyne}. In (a) and (b) the gray region, $|\mathbf{r}_c| > 1$, means that the conditional ``state'' has a negative eigenvalue. (c) $P(n,t)$ from the tilted Liouvillian $\tilde{\mathcal{L}}_\chi$ of the $\sigma_\pm$ unraveling (orange outlines), compared with the Bogoliubov unraveling (filled bars, as in Fig.~\ref{fig:sgad1_photodetection}(c)) at $t = 5, 15, 20, 30$. (d) Probability $S(\tau)$ of no click during a time $\tau$, starting from $\ket{g}$, for the $\sigma_\pm$ unraveling (orange) and the Bogoliubov unraveling (blue), in units of $10^{-2}$; parameters as in (a). For the $\sigma_\pm$ unraveling, $S(\tau)$ becomes negative.}
    \label{fig:sgad1_methodA}
\end{figure*}

\textit{Construction.}---The $\sigma_\pm$ unraveling uses the jump operators $C_1 = \sqrt{\gamma_0(N+1)}\,\sigma_-$, counted with $\nu_1 = -1$, and $C_2 = \sqrt{\gamma_0 N}\,\sigma_+$, counted with $\nu_2 = +1$. The $M$-terms of Eq.~\eqref{eq:Single_Qubit_SGAD} are not of the form $L\rho L^\dagger$, so they are kept in the evolution between clicks. A click in channel $k$ shifts the charge by $\nu_k$, and the $n$-resolved density matrix obeys
\begin{equation}\label{eq:sgadA_nresolved}
    \frac{d\rho_n}{dt} = \tilde{\mathcal{L}}_0\rho_n + C_1\rho_{n+1}C_1^\dagger + C_2\rho_{n-1}C_2^\dagger ,
\end{equation}
with the no-click generator
\begin{equation}\label{eq:sgadA_L0}
\begin{split}
    \tilde{\mathcal{L}}_0\rho ={}& -i[H_s,\rho] - \frac{1}{2}\left\{C_1^\dagger C_1 + C_2^\dagger C_2, \rho\right\} \\
    &- \gamma_0 M\sigma_+\rho\sigma_+ - \gamma_0 M^*\sigma_-\rho\sigma_- .
\end{split}
\end{equation}
The tilted Liouvillian is $\tilde{\mathcal{L}}_\chi\rho = \tilde{\mathcal{L}}_0\rho + e^{-i\chi}C_1\rho C_1^\dagger + e^{i\chi}C_2\rho C_2^\dagger$, and the average ``photocurrent'' is
\begin{equation}\label{eq:sgadA_Jph}
\begin{split}
    \tilde{J}_{\rm ph} &= \gamma_0 N\langle\sigma_-\sigma_+\rangle - \gamma_0(N+1)\langle\sigma_+\sigma_-\rangle \\
    &= -\frac{\gamma_0}{2}\left[1 + (2N+1)\langle\sigma_z\rangle\right].
\end{split}
\end{equation}
In the steady state,
\begin{equation}\label{eq:sgadA_Jph_ss}
    \tilde{J}_{\rm ph} = -\frac{4\gamma_0\Omega^2}{Q}\left[\cosh(2r) - \sinh(2r)\cos\phi\right],
\end{equation}
with $\Gamma$ and $Q$ as in Eq.~\eqref{eq:sgad1_Jph_ss}. The steady-state photocurrent $J_{\rm ph}$ of the Bogoliubov unraveling, Eq.~\eqref{eq:sgad1_Jph_ss}, is related to it by $J_{\rm ph} = \cosh(2r)\,\tilde{J}_{\rm ph} - \frac{\gamma_0}{2Q}(4\Delta^2+\Gamma^2)\sinh^2(2r)$. The $\sigma_\pm$ unraveling also gives simple relations to the heat and spin currents,
\begin{equation}\label{eq:sgadA_relations}
\begin{split}
    J_s &= 2\Omega\langle\sigma_y\rangle + 2\tilde{J}_{\rm ph}, \\
    J_q &= \Delta \tilde{J}_{\rm ph} - \frac{\gamma_0\Omega}{2}(2N_{\rm th}+1)\,X_\phi ,
\end{split}
\end{equation}
which have the same form as for a thermal bath. For $r = 0$, $\tilde{J}_{\rm ph} = J_{\rm ph}$. The relations~\eqref{eq:sgadA_relations} make the $\sigma_\pm$ unraveling look attractive: $2\tilde{J}_{\rm ph}$ is exactly the bath part of the spin current. For homodyne detection of the channels $C_1$ and $C_2$ with phases $\phi_k = 0$, Eq.~\eqref{eq:Homodyne_Current} gives $\tilde{J}_{\rm hom} = \left[\sqrt{\gamma_0 N} - \sqrt{\gamma_0(N+1)}\right]\langle\sigma_x\rangle$.

\textit{Why it fails.}---In a valid photodetection scheme the state between clicks evolves as $e^{-iH_{\rm eff}t}\rho\, e^{iH_{\rm eff}^\dagger t}$. Then the probability $S(\tau) = \mathrm{Tr}\big[e^{\mathcal{L}_0\tau}\rho(0)\big]$ of seeing no click during a time $\tau$ never increases and never becomes negative, and every conditional state is a valid density matrix~\cite{wiseman2010quantum, Breuer_book}. The $M$-terms in Eq.~\eqref{eq:sgadA_L0} break this structure: the map $e^{\tilde{\mathcal{L}}_0\tau}$ is not completely positive. Figure~\ref{fig:sgad1_methodA} shows the consequences.
\begin{enumerate}
    \item The no-click probability becomes negative [Fig.~\ref{fig:sgad1_methodA}(d)]. Starting from $\ket{g}$ with the parameters of Fig.~\ref{fig:sgad1_photodetection}(a), $S(\tau)$ for the $\sigma_\pm$ unraveling reaches $-3.4\times10^{-3}$ at $\tau \approx 7.9$, whereas for the Bogoliubov unraveling it stays positive. Also the probabilities of the next click, $\mathrm{Tr}(C_k\rho C_k^\dagger)$, occasionally become negative along a trajectory; in our simulations we set them to zero to be able to continue.
    
    \item The conditional state leaves the Bloch ball [Fig.~\ref{fig:sgad1_methodA}(a)]. In $94\%$ of $10^3$ jump trajectories, the length $|\mathbf{r}_c|$ of the Bloch vector exceeds $1$ at some time $t \leq 15$, so the conditional ``state'' has a negative eigenvalue. In the trajectory of Fig.~\ref{fig:sgad1_methodA}(a) the population $\langle\sigma_+\sigma_-\rangle_c$ stays between $0$ and $1$, and the failure sits in the coherences, which is why a plot of the population alone does not reveal it. The drive, however, rotates the excess coherence into the population, which then leaves $[0,1]$ in some trajectories; there the click probabilities of item~1 become negative.
    
    \item The same happens for homodyne detection [Fig.~\ref{fig:sgad1_methodA}(b)]. Here the drift of the stochastic master equation is the full Liouvillian of Eq.~\eqref{eq:Single_Qubit_SGAD}, and the measurement acts through $C_1$ and $C_2$. Every one of the $200$ trajectories leaves the Bloch ball. This is not a numerical artefact: for the same noise realizations, the typical smallest eigenvalue stays at about $-0.8$ as the time step is reduced from $2\times10^{-3}$ to $2.5\times10^{-4}$, while the Bogoliubov unraveling stays positive.
\end{enumerate}
Averaged quantities, in contrast, look fine. The average of the homodyne records follows the master equation [Fig.~\ref{fig:sgad1_methodA}(b)], because averaging is linear and the $M$-terms are part of the deterministic drift. Likewise, $P(n,t)$ from $\tilde{\mathcal{L}}_\chi$ is non-negative and normalized for these parameters, and its mean equals $\int_0^t \tilde{J}_{\rm ph}\,dt'$ [Fig.~\ref{fig:sgad1_methodA}(c)]. It differs strongly from the Bogoliubov unraveling, however: at $t = 30$ the mean charge is $-8.3$ for the $\sigma_\pm$ unraveling and $-18.8$ for the Bogoliubov unraveling. Averages therefore cannot detect the problem; only the trajectories do.

We conclude that the $\sigma_\pm$ unraveling does not correspond to any measurement. Its $\tilde{J}_{\rm ph}$, $P(n,t)$, and homodyne current should not be read as detector signals. The quantity $2\tilde{J}_{\rm ph}$ is still a convenient name for the bath part of the spin current, Eq.~\eqref{eq:sgadA_relations}, but it is not a photocurrent. The correct treatment of photodetection uses $R_1$ and $R_2$, as discussed in Sec.~\ref{sec:sgad_single}.

\section{Two-qubit collective decoherence model}
\label{app:collective_model}

The dissipative interaction of $N$ two-level atoms with the three-dimensional electromagnetic field in the electric-dipole approximation is described by~\cite{ficek2002entangled}
\begin{equation}
    H = \sum_{n = 1}^{N}\omega_n S^z_n
    + \sum_{\vec{k}s}\omega_k\left(b^\dagger_{\vec{k}s}b_{\vec{k}s} + \frac{1}{2}\right)
    - i\sum_{\vec{k}s}\sum_{n = 1}^{N}\left[\vec{\mu}_n\cdot\vec{g}_{\vec{k}s}(\vec{r}_n)
    \left(S^+_n + S^-_n\right)b_{\vec{k}s} - {\rm H.c.}\right],
    \label{eq:app_H_micro}
\end{equation}
where $S^z_n = \frac{1}{2}\left(\ket{e_n}\bra{e_n} - \ket{g_n}\bra{g_n}\right)$, $b_{\vec{k}s}$ ($b^\dagger_{\vec{k}s}$) annihilates (creates) a photon in the field mode with wave vector $\vec{k}$, polarization $s$ and frequency $\omega_k$, and
\begin{equation}
    \vec{g}_{\vec{k}s}(\vec{r}_n) = \left(\frac{\omega_k}{2\epsilon_0 V}\right)^{1/2}
    \hat{e}_{\vec{k}s}\, e^{i\vec{k}\cdot\vec{r}_n}
\end{equation}
is the atom-field coupling, with $V$ the quantization volume and $\hat{e}_{\vec{k}s}$ the unit polarization vector. We take $N = 2$ identical atoms, $\omega_1 = \omega_2 = \omega_0$ and $\vec{\mu}_1 = \vec{\mu}_2 = \vec{\mu}$. The field is initially in a broadband squeezed thermal state with squeezing centered at the carrier frequency $\omega_s$, characterized by the thermal occupation $N_{\rm th}$, the squeezing amplitude $r$ and the squeezing phase $\phi$~\cite{banerjee2010squeezedthermal}.

\textit{Master equation.} Tracing out the field under the Born-Markov and rotating-wave approximations, absorbing the single-atom Lamb shifts into $\omega_0$, and working in the frame rotating at $\omega_s = \omega_0$, one obtains~\cite{ficek2002entangled, banerjee2010squeezedthermal}
\begin{align}
    \frac{d\rho}{dt} = -i\left[H_{\rm dd}, \rho\right]
    &- \frac{1}{2}\sum_{i, j = 1}^{2}\Gamma_{ij}\left(1 + N_e\right)
    \left(\rho S^+_i S^-_j + S^+_i S^-_j\rho - 2S^-_j\rho S^+_i\right)
    - \frac{1}{2}\sum_{i, j = 1}^{2}\Gamma_{ij}N_e
    \left(\rho S^-_i S^+_j + S^-_i S^+_j\rho - 2S^+_j\rho S^-_i\right) \nonumber \\
    &+ \frac{1}{2}\sum_{i, j = 1}^{2}\Gamma_{ij}M_e
    \left(\rho S^+_i S^+_j + S^+_i S^+_j\rho - 2S^+_j\rho S^+_i\right)
    + \frac{1}{2}\sum_{i, j = 1}^{2}\Gamma_{ij}M_e^*
    \left(\rho S^-_i S^-_j + S^-_i S^-_j\rho - 2S^-_j\rho S^-_i\right),
    \label{eq:app_ME_full}
\end{align}
which is Eq.~\eqref{eq:collective_ME} written out explicitly, with $H_{\rm dd}$ given in Eq.~\eqref{eq:dipole_dipole_H}. Following Refs.~\cite{ficek2002entangled, banerjee2010squeezedthermal}, the same collective damping $\Gamma_{ij}$ multiplies the thermal and the squeezing terms, and the squeezing-induced dipole-dipole shift is neglected, which is justified when the squeezing carrier is tuned close to the atomic resonance~\cite{ficek2002entangled}. The squeezing terms are time independent only in the rotating frame: returning to the laboratory frame adds $-i\omega_0\left[S^z_1 + S^z_2, \rho\right]$ to Eq.~\eqref{eq:app_ME_full} and replaces $M_e \to M_e e^{-2i\omega_0 t}$. The parameters $N_e$ and $M_e$ of Eq.~\eqref{eq:Ne_Me} satisfy $N_e\left(N_e + 1\right) - |M_e|^2 = N_{\rm th}\left(N_{\rm th} + 1\right) \geq 0$, with equality for a pure squeezed vacuum ($T = 0$).

\begin{figure}
    \centering
    \includegraphics[width=0.85\linewidth]{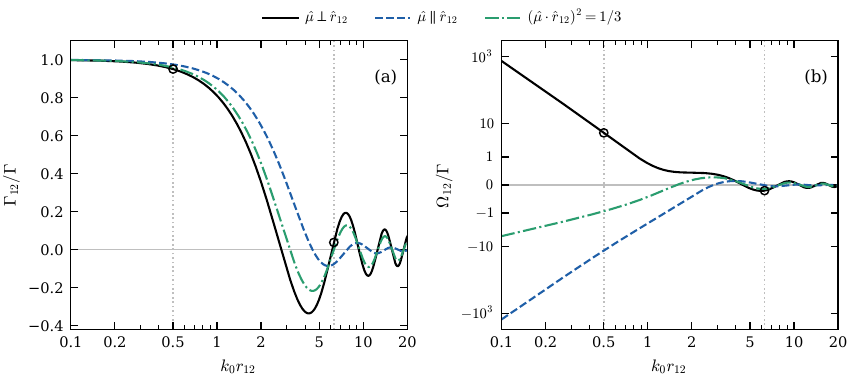}
    \caption{Collective parameters of the two qubits as functions of $k_0 r_{12}$, for dipoles perpendicular to (solid), parallel to (dashed) and at the magic angle $(\hat{\mu}\cdot\hat{r}_{12})^2 = 1/3$ to (dash-dotted) the line joining the qubits. (a) Collective damping $\Gamma_{12}/\Gamma = F(k_0 r_{12})$, Eq.~\eqref{eq:app_F}. It tends to $1$ for every orientation as $k_0 r_{12}\to 0$ and oscillates with decreasing amplitude at large separations. (b) Dipole-dipole coupling $\Omega_{12}/\Gamma$, Eq.~\eqref{eq:app_Omega12}, on an arcsinh scale (linear for $|\Omega_{12}| \lesssim 0.3\,\Gamma$, logarithmic beyond). As $k_0 r_{12}\to 0$ it diverges as $(k_0 r_{12})^{-3}$, except at the magic angle, where the near-field term vanishes and $\Omega_{12} = -\frac{\Gamma}{2}\cos(k_0 r_{12})/(k_0 r_{12})$ diverges only as $(k_0 r_{12})^{-1}$. Dotted lines and open circles mark the two distances used in Sec.~\ref{sec:collective_results}, $k_0 r_{12} = 0.5$ and $r_{12} = \lambda_0$, for perpendicular dipoles.}
    \label{fig:Coherent_coupling_vs_separation_SGAD}
\end{figure}

\textit{Collective parameters.} The single-atom spontaneous emission rate is $\Gamma = \omega_0^3\mu^2/(3\pi\epsilon_0\hbar c^3)$ (in SI units). The collective damping is $\Gamma_{12} = \Gamma_{21} = \Gamma F(k_0 r_{12})$, with~\cite{lehmberg1970radiation, ficek2002entangled}
\begin{equation}
    F(k_0 r_{12}) = \frac{3}{2}\left\{\left[1 - (\hat{\mu}\cdot\hat{r}_{12})^2\right]
    \frac{\sin(k_0 r_{12})}{k_0 r_{12}}
    + \left[1 - 3(\hat{\mu}\cdot\hat{r}_{12})^2\right]
    \left[\frac{\cos(k_0 r_{12})}{(k_0 r_{12})^2} - \frac{\sin(k_0 r_{12})}{(k_0 r_{12})^3}\right]\right\},
    \label{eq:app_F}
\end{equation}
and the dipole-dipole coupling is
\begin{equation}
    \Omega_{12} = \Omega_{21} = \frac{3}{4}\Gamma\left\{-\left[1 - (\hat{\mu}\cdot\hat{r}_{12})^2\right]
    \frac{\cos(k_0 r_{12})}{k_0 r_{12}}
    + \left[1 - 3(\hat{\mu}\cdot\hat{r}_{12})^2\right]
    \left[\frac{\sin(k_0 r_{12})}{(k_0 r_{12})^2} + \frac{\cos(k_0 r_{12})}{(k_0 r_{12})^3}\right]\right\}.
    \label{eq:app_Omega12}
\end{equation}
Here $\hat{\mu}$ and $\hat{r}_{12}$ are unit vectors along the dipole moment and the interqubit separation. For $k_0 r_{12}\to 0$ one has $F\to 1$, while $|F| \leq 1$ for all separations and orientations, ensuring $\Gamma \pm \Gamma_{12} \geq 0$. Both are shown as functions of $k_0 r_{12}$ in Fig.~\ref{fig:Coherent_coupling_vs_separation_SGAD}.

\textit{Lindblad form.} Because $\Gamma_{ij}$ multiplies all dissipative terms, diagonalizing the matrix $\left(\Gamma_{ij}\right)$ brings Eq.~\eqref{eq:app_ME_full} to Lindblad form. With the symmetric and antisymmetric collective operators $S^-_\pm = \left(S^-_1 \pm S^-_2\right)/\sqrt{2}$ and $S^+_\pm = \left(S^-_\pm\right)^\dagger$, the corresponding rates $\Gamma_\pm = \Gamma \pm \Gamma_{12}$, and the squeezed operators $R_\pm = S^-_\pm\cosh r + e^{i\phi}S^+_\pm\sinh r$, one finds
\begin{equation}
    \frac{d\rho}{dt} = -i\left[H_{\rm dd}, \rho\right]
    + \sum_{a = \pm}\Gamma_a\left\{\left(N_{\rm th} + 1\right)\mathcal{D}\left[R_a, R_a\right]
    + N_{\rm th}\,\mathcal{D}\big[R_a^\dagger, R_a^\dagger\big]\right\}\rho,
    \label{eq:app_lindblad_form}
\end{equation}
with $\mathcal{D}[A, B]$ as defined below Eq.~\eqref{eq:collective_ME}. This is the two-qubit generalization of the single-qubit form of Eq.~\eqref{eq:Bogoliuvob_Transformed_Single_Qubit_SGAD}. In the collective limit $\Gamma_{12}\to\Gamma$ the antisymmetric channel switches off ($\Gamma_-\to 0$), and since $S^\pm_+\ket{a} = 0$ and $H_{\rm dd}\ket{a} = -\Omega_{12}\ket{a}$, the subradiant state $\ket{a}$ becomes a dark, stationary state.

In the rest of this appendix we derive the results for the currents of this model that are used in Sec.~\ref{sec:collective_results}. We write $\mathsf{c} = \cosh(2r)$ and $\mathsf{s} = \sinh(2r)$ as in Appendix~\ref{app:sgad_currents}, $Z = \sigma_z^{(1)} + \sigma_z^{(2)}$, and
\begin{equation}\label{eq:appA_CP}
    C = \sigma_+^{(1)}\sigma_-^{(2)} + \sigma_-^{(1)}\sigma_+^{(2)}, \qquad
    \hat{P} = e^{i\phi}\sigma_+^{(1)}\sigma_+^{(2)} + e^{-i\phi}\sigma_-^{(1)}\sigma_-^{(2)},
\end{equation}
so that $\langle\hat{P}\rangle = P$ of Eq.~\eqref{eq:col_Jph}. We use the basis $\{\ket{gg}, \ket{ee}, \ket{s}, \ket{a}\}$, with $\ket{s/a} = (\ket{eg} \pm \ket{ge})/\sqrt{2}$.

\textit{Derivation of the Lindblad form.} The matrix $(\Gamma_{ij})$ is real and symmetric, with eigenvalues $\Gamma_\pm = \Gamma \pm \Gamma_{12}$ and eigenvectors $\mathbf{e}_\pm = (1, \pm 1)/\sqrt{2}$, so $\Gamma_{ij} = \sum_{a = \pm}\Gamma_a e_{a,i}e_{a,j}$. The superoperator $\mathcal{D}[A, B]$ is linear in $A$ and antilinear in $B$, and the $e_{a,i}$ are real, so for any operators $X_j$ and $Y_i$ of the two qubits
\begin{equation}\label{eq:appA_diag}
    \sum_{i,j = 1}^{2}\Gamma_{ij}\,\mathcal{D}\left[X_j, Y_i\right] = \sum_{a = \pm}\Gamma_a\,\mathcal{D}\left[X_a, Y_a\right], \qquad X_a = \sum_j e_{a,j}X_j, \quad Y_a = \sum_i e_{a,i}Y_i.
\end{equation}
Applied to the four terms of Eq.~\eqref{eq:collective_ME}, this gives for each channel $a$
\begin{equation}\label{eq:appA_channel}
    \Gamma_a\Big\{(N_e + 1)\,\mathcal{D}\big[S_a^-, S_a^-\big] + N_e\,\mathcal{D}\big[S_a^+, S_a^+\big] - M_e\,\mathcal{D}\big[S_a^+, S_a^-\big] - M_e^*\,\mathcal{D}\big[S_a^-, S_a^+\big]\Big\}
    = \sum_{j,l = 1}^{2}K^{(a)}_{jl}\,\mathcal{D}\left[v_j, v_l\right],
\end{equation}
with $v_1 = S_a^-$, $v_2 = S_a^+$ and $K^{(a)} = \Gamma_a\begin{pmatrix} N_e+1 & -M_e^* \\ -M_e & N_e \end{pmatrix}$. This is the matrix $K$ of Eq.~\eqref{eq:sgad1_K} with $\gamma_0 \to \Gamma_a$. Since $\mathcal{D}\big[\sum_j u_j v_j, \sum_l u_l v_l\big] = \sum_{j,l}u_j u_l^*\,\mathcal{D}[v_j, v_l]$, the decomposition $K^{(a)} = \sum_k \mathbf{a}_k\mathbf{a}_k^\dagger$ of Eq.~\eqref{eq:appB_Kdecomp}, with $\gamma_0 \to \Gamma_a$, gives $\Gamma_a(N_{\rm th}+1)\,\mathcal{D}[R_a, R_a] + \Gamma_a N_{\rm th}\,\mathcal{D}[R_a^\dagger, R_a^\dagger]$, i.e., Eq.~\eqref{eq:app_lindblad_form}. Unlike for one qubit, the anticommutator terms of the squeezing part do not vanish here, since $S_\pm^+S_\pm^+ = \pm\sigma_+^{(1)}\sigma_+^{(2)}$; but because both sides of Eq.~\eqref{eq:appA_channel} are written with the full $\mathcal{D}[\cdot, \cdot]$, they are matched automatically. The rates $\Gamma_\pm$ are non-negative because $|F| \leq 1$.

\textit{Bath spin currents.} The adjoint of $\mathcal{D}[A, B]$ is $O \mapsto B^\dagger O A - \frac{1}{2}\{B^\dagger A, O\}$. For $O = \sigma_z^{(1)}$, the terms of Eq.~\eqref{eq:collective_ME} with $i = j = 2$ vanish, since $S_2^\pm$ commutes with $\sigma_z^{(1)}$. The terms with $i = j = 1$ are those of a single qubit and give, as in Eq.~\eqref{eq:appB_jB}, $-\Gamma\left[1 + (2N_e + 1)\sigma_z^{(1)}\right]$ with $2N_e + 1 = (2N_{\rm th}+1)\mathsf{c}$. In the cross terms, $i \neq j$, each anticommutator contains $\{\sigma_\pm^{(1)}, \sigma_z^{(1)}\} = 0$ and drops out. With $\sigma_z\sigma_\pm = \pm\sigma_\pm$ and $\sigma_\pm\sigma_z = \mp\sigma_\pm$, the remaining terms are
\begin{equation}\label{eq:appA_cross}
\begin{aligned}
    (N_e + 1):&\quad S_2^+\sigma_z^{(1)}S_1^- + S_1^+\sigma_z^{(1)}S_2^- = -\sigma_-^{(1)}\sigma_+^{(2)} - \sigma_+^{(1)}\sigma_-^{(2)} = -C, \\
    N_e:&\quad S_2^-\sigma_z^{(1)}S_1^+ + S_1^-\sigma_z^{(1)}S_2^+ = \sigma_+^{(1)}\sigma_-^{(2)} + \sigma_-^{(1)}\sigma_+^{(2)} = C, \\
    M_e:&\quad S_2^+\sigma_z^{(1)}S_1^+ + S_1^+\sigma_z^{(1)}S_2^+ = \sigma_+^{(1)}\sigma_+^{(2)} - \sigma_+^{(1)}\sigma_+^{(2)} = 0,
\end{aligned}
\end{equation}
and likewise $0$ for $M_e^*$. Each comes with the factor $\Gamma_{12}$, so the cross terms give $\Gamma_{12}\left[-(N_e + 1) + N_e\right]C = -\Gamma_{12}C$, independent of $N_e$ and $M_e$. Adding the single-qubit part gives Eq.~\eqref{eq:col_jB} for $i = 1$, and exchanging the qubits gives it for $i = 2$. At $t = 0$ in $\ket{eg}$, $\langle C\rangle = 0$ and $\langle\sigma_z^{(1,2)}\rangle = \pm 1$, so $j_{\mathcal{B}1}(0) = -\Gamma\left[(2N_{\rm th}+1)\mathsf{c} + 1\right]$ and $j_{\mathcal{B}2}(0) = \Gamma\left[(2N_{\rm th}+1)\mathsf{c} - 1\right]$.

\textit{Exchange current and heat currents.} With $J_{12} = \Omega_{12}/2$, Eq.~\eqref{eq:appB_j21} gives $j_{2,1} = \Omega_{12}\langle\sigma_y^{(1)}\sigma_x^{(2)} - \sigma_x^{(1)}\sigma_y^{(2)}\rangle$, and the operator identity used in Appendix~\ref{app:sgad2_heat_spin} gives $\sigma_y^{(1)}\sigma_x^{(2)} - \sigma_x^{(1)}\sigma_y^{(2)} = -2i\left(\sigma_+^{(1)}\sigma_-^{(2)} - \sigma_-^{(1)}\sigma_+^{(2)}\right)$. Since $\langle\sigma_-^{(1)}\sigma_+^{(2)}\rangle = \langle\sigma_+^{(1)}\sigma_-^{(2)}\rangle^*$,
\begin{equation}\label{eq:appA_j21}
    j_{2,1} = 4\Omega_{12}\,{\rm Im}\langle\sigma_+^{(1)}\sigma_-^{(2)}\rangle, \qquad \langle C\rangle = 2\,{\rm Re}\langle\sigma_+^{(1)}\sigma_-^{(2)}\rangle.
\end{equation}
The balance~\eqref{eq:col_balance} follows as in Appendix~\ref{app:sgad2_heat_spin}. Going back to the laboratory frame changes only $M_e \to M_e e^{-2i\omega_0 t}$, and by Eq.~\eqref{eq:appA_cross} and $\sigma_\pm\sigma_z\sigma_\pm = 0$ no term with $M_e$ contributes to $j_{\mathcal{B}i}$. Together with the frame invariance of $\sigma_z^{(i)}$ and $\sigma_+^{(1)}\sigma_-^{(2)}$, this gives Eq.~\eqref{eq:col_heat} with the node Hamiltonians $\frac{\omega_0}{2}\sigma_z^{(i)}$.

\textit{Symmetries of the steady state.} Let $X$ be the swap of the two qubits, $X S^\pm_1 X = S^\pm_2$. Since $\Gamma_{12} = \Gamma_{21}$ and $H_{\rm dd}$ is symmetric, $\mathcal{L}(X\rho X) = X(\mathcal{L}\rho)X$. The parity $\Pi = \sigma_z^{(1)}\sigma_z^{(2)}$ commutes with $H_{\rm dd}$ and anticommutes with every $R_a$ and $R_a^\dagger$, so $\mathcal{L}(\Pi\rho\Pi) = \Pi(\mathcal{L}\rho)\Pi$, as in Appendix~\ref{app:sgad2_parity}. For a unique steady state, $X\rho_{\rm ss}X = \Pi\rho_{\rm ss}\Pi = \rho_{\rm ss}$. The operator $\sigma_y^{(1)}\sigma_x^{(2)} - \sigma_x^{(1)}\sigma_y^{(2)}$ changes sign under $X$, so $j_{2,1} = 0$ in the steady state, and by Eq.~\eqref{eq:col_balance} so do $j_{\mathcal{B}1}$ and $j_{\mathcal{B}2}$; a swap-symmetric initial state, such as $\ket{gg}$, gives $j_{2,1} = 0$ at all times. In the basis above, $\Pi = +1$ on $\ket{gg}, \ket{ee}$ and $-1$ on $\ket{s}, \ket{a}$, while $X = +1$ on $\ket{gg}, \ket{ee}, \ket{s}$ and $-1$ on $\ket{a}$. The steady state therefore has the block form
\begin{equation}\label{eq:appA_ss_blocks}
    \rho_{\rm ss} = \rho_{gg,ee} \oplus p_s\ket{s}\bra{s} \oplus p_a\ket{a}\bra{a},
\end{equation}
where $\rho_{gg,ee}$ acts on ${\rm span}\{\ket{gg}, \ket{ee}\}$ and contains the pair coherence $\bra{gg}\rho_{\rm ss}\ket{ee} = \langle\sigma_+^{(1)}\sigma_+^{(2)}\rangle$. Since $H_{\rm dd} = \Omega_{12}\left(\ket{s}\bra{s} - \ket{a}\bra{a}\right)$ vanishes on $\ket{gg}$ and $\ket{ee}$, every state of the form~\eqref{eq:appA_ss_blocks} commutes with $H_{\rm dd}$. Now let $\rho_0$ be a steady state of the dissipator alone ($\Omega_{12} = 0$). Since $X$ and $\Pi$ commute and both symmetries hold for $\Omega_{12} = 0$, the average of $\rho_0$ over $\rho \to X\rho X$ and $\rho \to \Pi\rho\Pi$ is again stationary, so we may take $\rho_0$ of the form~\eqref{eq:appA_ss_blocks}. The dissipator does not contain $\Omega_{12}$, and $-i[H_{\rm dd}, \rho_0] = 0$ for every $\Omega_{12}$. Hence $\rho_0$ is stationary for every $\Omega_{12}$, and, by uniqueness, it is the steady state: $\rho_{\rm ss}$ does not depend on $\Omega_{12}$, and the steady-state currents depend on $k_0 r_{12}$ only through $\Gamma_{12}$.

A further symmetry relates $\Gamma_{12}$ and $-\Gamma_{12}$. The unitary $V = \sigma_z^{(2)}$ maps $\sigma_\pm^{(2)} \to -\sigma_\pm^{(2)}$, hence $S^\pm_+ \leftrightarrow S^\pm_-$, $R_+ \leftrightarrow R_-$ and $H_{\rm dd} \to -H_{\rm dd}$. The map $\rho \to V\rho V$ therefore takes the master equation with $(\Gamma_{12}, \Omega_{12})$ to the one with $(-\Gamma_{12}, -\Omega_{12})$, and exchanges the two channels. The total photocurrent $J_{\rm ph} = J_{\rm ph}^{+} + J_{\rm ph}^{-}$ is unchanged when the channels are exchanged, and it does not depend on $\Omega_{12}$, so
\begin{equation}\label{eq:appA_even}
    J_{\rm ph}(\Gamma_{12}) = J_{\rm ph}(-\Gamma_{12}).
\end{equation}
At $\Gamma_{12} = 0$ the steady state is the product of two undriven single-qubit steady states, which have no coherences (Appendix~\ref{app:sgad_steady}), so $\langle C\rangle = P = 0$ and $J_{\rm ph} = 2J_{{\rm ph},0}$. By Eq.~\eqref{eq:appA_even} the correction to $J_{\rm ph}$ in Eq.~\eqref{eq:col_link_ss} has no term linear in $\Gamma_{12}$, so it is of second order. Its sign is not fixed by symmetry. For the parameters of Fig.~\ref{fig:col_currents} we find numerically $J_{\rm ph} - 2J_{{\rm ph},0} \simeq 1.44\,\Gamma_{12}^2$ for small $|\Gamma_{12}|$, and $J_{\rm ph} - 2J_{{\rm ph},0} \geq 0$ over the whole range $0.05 \leq k_0 r_{12} \leq 20$, so the correction reduces $|J_{\rm ph}|$ there.

\textit{Photocurrents.} From $S_\pm^- = (\sigma_-^{(1)} \pm \sigma_-^{(2)})/\sqrt{2}$, $\sigma_\pm^2 = 0$, $\sigma_+\sigma_- = \frac{1}{2}(1 + \sigma_z)$ and $\sigma_-\sigma_+ = \frac{1}{2}(1 - \sigma_z)$,
\begin{equation}
    S_\pm^+S_\pm^- = \tfrac{1}{4}(2 + Z) \pm \tfrac{1}{2}C, \qquad
    S_\pm^-S_\pm^+ = \tfrac{1}{4}(2 - Z) \pm \tfrac{1}{2}C, \qquad
    S_\pm^+S_\pm^+ = \pm\sigma_+^{(1)}\sigma_+^{(2)}, \qquad
    S_\pm^-S_\pm^- = \pm\sigma_-^{(1)}\sigma_-^{(2)}.
\end{equation}
With $R_\pm = S_\pm^-\cosh r + e^{i\phi}S_\pm^+\sinh r$, $\cosh^2 r + \sinh^2 r = \mathsf{c}$, $\cosh^2 r - \sinh^2 r = 1$ and $2\sinh r\cosh r = \mathsf{s}$,
\begin{equation}\label{eq:appA_RdR}
    R_\pm^\dagger R_\pm = \tfrac{1}{4}\left(2\mathsf{c} + Z\right) \pm \tfrac{1}{2}\left(\mathsf{c}\,C + \mathsf{s}\hat{P}\right), \qquad
    R_\pm R_\pm^\dagger = \tfrac{1}{4}\left(2\mathsf{c} - Z\right) \pm \tfrac{1}{2}\left(\mathsf{c}\,C + \mathsf{s}\hat{P}\right).
\end{equation}
Unlike Eq.~\eqref{eq:appB_RdR}, these contain the cross terms $S_\pm^+S_\pm^+$ and $S_\pm^-S_\pm^-$, which give the pair operator $\hat{P}$. For the tilted Liouvillian~\eqref{eq:col_Lchi}, $-i\partial_{\chi_a}$ gives $J_{\rm ph}^{a} = \Gamma_a N_{\rm th}\langle R_a R_a^\dagger\rangle - \Gamma_a(N_{\rm th}+1)\langle R_a^\dagger R_a\rangle$, and Eq.~\eqref{eq:appA_RdR} gives
\begin{equation}
    J_{\rm ph}^{\pm} = \frac{\Gamma_\pm}{4}\left[N_{\rm th}(2\mathsf{c} - \langle Z\rangle) - (N_{\rm th}+1)(2\mathsf{c} + \langle Z\rangle)\right] \mp \frac{\Gamma_\pm}{2}\left(\mathsf{c}\langle C\rangle + \mathsf{s}P\right),
\end{equation}
which is Eq.~\eqref{eq:col_Jph}. Dividing by $\Gamma_\pm$ and subtracting gives $J_{\rm ph}^{+}/\Gamma_+ - J_{\rm ph}^{-}/\Gamma_- = -(\mathsf{c}\langle C\rangle + \mathsf{s}P)$.

\textit{Link to the spin currents.} With $\Gamma_+ + \Gamma_- = 2\Gamma$ and $\Gamma_+ - \Gamma_- = 2\Gamma_{12}$, the total photocurrent and the total bath spin current [Eq.~\eqref{eq:col_jB}] are
\begin{equation}
    J_{\rm ph} = -\frac{\Gamma}{2}\left[2\mathsf{c} + (2N_{\rm th}+1)\langle Z\rangle\right] - \Gamma_{12}\left(\mathsf{c}\langle C\rangle + \mathsf{s}P\right), \qquad
    j_{\mathcal{B}} = -\Gamma\left[2 + (2N_{\rm th}+1)\mathsf{c}\langle Z\rangle\right] - 2\Gamma_{12}\langle C\rangle.
\end{equation}
Solving the first for $(2N_{\rm th}+1)\langle Z\rangle$ and inserting it in the second,
\begin{equation}
    j_{\mathcal{B}} = 2\mathsf{c}J_{\rm ph} + 2\Gamma\left(\mathsf{c}^2 - 1\right) + 2\Gamma_{12}\left[(\mathsf{c}^2 - 1)\langle C\rangle + \mathsf{c}\mathsf{s}P\right],
\end{equation}
which is Eq.~\eqref{eq:col_link}, since $\mathsf{c}^2 - 1 = \mathsf{s}^2$. In the steady state $j_{\mathcal{B}} = 0$, and dividing by $2\mathsf{c}$ gives Eq.~\eqref{eq:col_link_ss}.

\textit{Evolution between clicks and dark states.} With Eq.~\eqref{eq:appA_RdR}, the effective Hamiltonian of the jump operators~\eqref{eq:col_jumps} is $H_{\rm eff} = H_{\rm dd} - \frac{i}{2}\mathcal{K}$, with
\begin{equation}\label{eq:appA_K}
    \mathcal{K} = \sum_{a = \pm}\Gamma_a\left[(N_{\rm th}+1)R_a^\dagger R_a + N_{\rm th}R_a R_a^\dagger\right]
    = \Gamma\left[(2N_{\rm th}+1)\mathsf{c} + \tfrac{1}{2}Z\right] + \Gamma_{12}(2N_{\rm th}+1)\left(\mathsf{c}\,C + \mathsf{s}\hat{P}\right).
\end{equation}
Both $H_{\rm dd}$ and $\mathcal{K}$ commute with $\Pi$ and $X$, so they act within ${\rm span}\{\ket{gg}, \ket{ee}\}$ and leave $\ket{s}$ and $\ket{a}$ invariant. Because $\hat{P}$ couples $\ket{gg}$ and $\ket{ee}$, the number of excitations is not conserved between clicks, but it changes only by two. On $\ket{s}$ and $\ket{a}$, $Z = \hat{P} = 0$ and $C = \pm 1$, so they are eigenstates of $H_{\rm eff}$ that decay (click) at the total rates
\begin{equation}\label{eq:appA_rates_sa}
    \kappa_{s/a} = \Gamma_\pm\left(2N_{\rm th}+1\right)\mathsf{c}.
\end{equation}
On ${\rm span}\{\ket{ee}, \ket{gg}\}$, where $H_{\rm dd} = 0$ and $C = 0$,
\begin{equation}
    \mathcal{K} = \begin{pmatrix} \Gamma\left[(2N_{\rm th}+1)\mathsf{c} + 1\right] & \Gamma_{12}(2N_{\rm th}+1)\mathsf{s}\,e^{i\phi} \\ \Gamma_{12}(2N_{\rm th}+1)\mathsf{s}\,e^{-i\phi} & \Gamma\left[(2N_{\rm th}+1)\mathsf{c} - 1\right] \end{pmatrix},
\end{equation}
whose eigenvectors decay at the rates
\begin{equation}\label{eq:appA_rates_even}
    \kappa_{\mp} = \Gamma\left(2N_{\rm th}+1\right)\mathsf{c} \mp \sqrt{\Gamma^2 + \Gamma_{12}^2\left(2N_{\rm th}+1\right)^2\mathsf{s}^2}.
\end{equation}
For the parameters of Fig.~\ref{fig:col_photodetection}, Eqs.~\eqref{eq:appA_rates_sa} and~\eqref{eq:appA_rates_even} give $\kappa_a = 0.053$, $\kappa_- = 0.152$, $\kappa_+ = 2.008$ and $\kappa_s = 2.107$. Between clicks the normalized conditional state is therefore drawn towards the most slowly decaying eigenvector that it overlaps with: $\ket{a}$ in the sector of odd parity, and the slow eigenvector of the $\{\ket{gg}, \ket{ee}\}$ block in the sector of even parity. This slow eigenvector has $\langle n_{\rm exc}\rangle = 0.46$ and overlap $0.995$ with the pair state $\ket{\psi_{\rm p}}$ of Eq.~\eqref{eq:col_pair}. These are the two dark states of Sec.~\ref{sec:collective_results}. For $\Gamma_{12} = \Gamma$ and $N_{\rm th} = 0$, $\kappa_a = 0$ and $\kappa_- = \Gamma\left(\mathsf{c} - \sqrt{1 + \mathsf{s}^2}\right) = 0$, and the slow eigenvector, the null vector of $\mathcal{K}$, is $\propto -\sinh r\, e^{i\phi}\ket{ee} + \cosh r\ket{gg}$, i.e., $\ket{\psi_{\rm p}}$. This can also be checked directly: since $S_+^-\ket{gg} = S_+^+\ket{ee} = 0$ and $S_+^-\ket{ee} = S_+^+\ket{gg} = \ket{s}$,
\begin{equation}
    R_+\left(\cosh r\ket{gg} - e^{i\phi}\sinh r\ket{ee}\right) = \left(e^{i\phi}\sinh r\cosh r - e^{i\phi}\sinh r\cosh r\right)\ket{s} = 0,
\end{equation}
and $H_{\rm dd}\ket{\psi_{\rm p}} = 0$. Likewise $S_+^\pm\ket{a} = 0$, so $R_+\ket{a} = R_+^\dagger\ket{a} = 0$. With $S_-^-\ket{a} = \ket{gg}$, $S_-^+\ket{a} = -\ket{ee}$, $S_-^+\ket{gg} = \ket{a}$ and $S_-^-\ket{ee} = -\ket{a}$, the antisymmetric channel switches between the two dark states,
\begin{equation}\label{eq:appA_switch}
    R_-\ket{a} = \sqrt{\mathsf{c}}\,\ket{\psi_{\rm p}}, \qquad R_-^\dagger\ket{\psi_{\rm p}} = \sqrt{\mathsf{c}}\,\ket{a},
\end{equation}
with $\ket{\psi_{\rm p}} = (\cosh r\ket{gg} - e^{i\phi}\sinh r\ket{ee})/\sqrt{\mathsf{c}}$ normalized; it has $\langle n_{\rm exc}\rangle = 2\sinh^2 r/\mathsf{c}$, which is $0.35$ for $r = 0.5$.

\textit{Parity of the counted charge.} Every jump operator of Eq.~\eqref{eq:col_jumps} anticommutes with $\Pi$, and $H_{\rm eff}$ commutes with it. For the total charge, $\chi_+ = \chi_- = \chi$, all weights are $\nu = \pm 1$, so at $\chi = \pi$ every jump term in Eq.~\eqref{eq:col_Lchi} changes sign. Hence
\begin{equation}
    \mathcal{L}(\Pi\rho) = -iH_{\rm eff}\Pi\rho + i\Pi\rho H_{\rm eff}^\dagger + \sum_k L_k\Pi\rho L_k^\dagger = \Pi\left(\mathcal{L}_{\chi = \pi}\rho\right),
\end{equation}
so that $e^{\mathcal{L}_{\chi = \pi}t}\rho = \Pi\, e^{\mathcal{L}t}(\Pi\rho)$. For an initial state with $\Pi\rho(0) = \pi_0\rho(0)$, $\pi_0 = \pm 1$, this gives
\begin{equation}\label{eq:appA_parity}
    \sum_n (-1)^n P(n, t) = M(\pi, t) = \pi_0\,\langle\Pi\rangle_t,
\end{equation}
which tends to $\pi_0\langle\Pi\rangle_{\rm ss} \neq 0$ at long times. The even and odd values of $n$ therefore carry different total probability at all times, which is the even--odd modulation of $P(n,t)$ in Fig.~\ref{fig:col_photodetection}(c). For $\rho(0) = \ket{eg}\bra{eg}$, $\pi_0 = -1$ and $\langle\Pi\rangle_{\rm ss} = 0.169$ for the parameters of the collective regime. Along a single trajectory starting in a parity eigenstate, each click flips $\Pi$, so $(-1)^{N(t)} = \pi_0\,\Pi(t)$.

\textit{Homodyne currents.} With $\phi_k = 0$, Eq.~\eqref{eq:Homodyne_Current} gives Eq.~\eqref{eq:col_Jhom}. Using $e^{i\phi}S_\pm^+ + e^{-i\phi}S_\pm^- = \cos\phi\,S^x_\pm - \sin\phi\,S^y_\pm$, with $S^x_\pm = S^+_\pm + S^-_\pm$ and $S^y_\pm = -i(S^+_\pm - S^-_\pm)$, one finds $R_\pm + R_\pm^\dagger = (\cosh r + \sinh r\cos\phi)S^x_\pm - \sinh r\sin\phi\,S^y_\pm$, as in Eq.~\eqref{eq:appB_RpRd}. The operators $S^{x,y}_\pm$ change sign under $\Pi$, so, by the argument of Appendix~\ref{app:sgad2_parity}, $J_{\rm hom}^{\pm} = 0$ in the steady state and at all times for an initial state that commutes with $\Pi$, such as $\ket{eg}\bra{eg}$.

\section{Weak-coupling spin-boson model}
\label{app:wcsb_model}
In this appendix we study the heat and spin currents of a qubit coupled to a bosonic bath with memory. Unlike the models of Sec.~\ref{sec:dynamics}, this model is described by a master equation that is not of GKSL form with positive rates. The photocurrent of Sec.~\ref{sec:fcs} can therefore not be defined for it in the standard way, as explained at the end of this appendix, and we compute only the heat and spin currents. We follow the same steps as in Sec.~\ref{sec:sgad_two}: we first introduce the model, then derive the currents, and then discuss them numerically. A single qubit is coupled to a bath of harmonic oscillators through the spin-boson Hamiltonian~\cite{spin_boson_model_leggett, Haase2018}
\begin{align}
    H &= \frac{\omega_0}{2}\sigma^z + \sum_n \omega_n b_n^\dagger b_n
    + A\otimes\sum_n\left(g_n b_n + g_n^* b_n^\dagger\right),
    \nonumber \\
    A &= \cos\theta\,\frac{\sigma^x}{2} + \sin\theta\,\frac{\sigma^z}{2},
    \label{eq:wcsb_hamiltonian}
\end{align}
where $b_n$ ($b_n^\dagger$) annihilates (creates) a bath excitation of frequency $\omega_n$ and $g_n$ is its coupling strength. The angle $\theta$ fixes how the qubit is coupled to the bath. For $\theta = 0$ the bath can flip the qubit (transverse coupling), and so exchange energy with it. For $\theta = \pi/2$ it can only change the phase of the qubit (pure dephasing)~\cite{Breuer_2012, Breuer_book, SB_book}. Up to a unitary transformation, Eq.~\eqref{eq:wcsb_hamiltonian} is the standard spin-boson model~\cite{Weiss2011, Haase2018}. The qubit and the bath start in the product state $\rho_S(0)\otimes\rho_B$, with the bath in the thermal state $\rho_B = e^{-H_B/T}/{\rm Tr}\,e^{-H_B/T}$ at temperature $T$. To second order in the coupling, the time-convolutionless (TCL) projection-operator method~\cite{Shibata1977, Chaturvedi1979, Breuer2001} gives a master equation that is local in time~\cite{Haase2018},
\begin{align}
    \frac{d\rho_S}{dt} &= -i\left[\frac{\omega_0}{2}\sigma^z + H^{LS}(t), \rho_S\right]
    \nonumber \\
    &+ \sum_{j, k = \pm, z}\gamma_{kj}(t)\left(\sigma_k\rho_S\sigma_j^\dagger
    - \frac{1}{2}\left\{\sigma_j^\dagger\sigma_k, \rho_S\right\}\right).
    \label{eq:wcsb_ME}
\end{align}
Writing $A = \sum_{k = \pm, z}a_k\sigma_k$, with $a_\pm = \frac{\cos\theta}{2}$ and $a_z = \frac{\sin\theta}{2}$, and giving $\sigma_k$ the Bohr frequency $\epsilon_\pm = \pm\omega_0$, $\epsilon_z = 0$, the rates and the Lamb-shift Hamiltonian are
\begin{align}
    \gamma_{kj}(t) &= a_k a_j\left[\xi(-\epsilon_k, t) + \xi^*(-\epsilon_j, t)\right], \nonumber \\
    H^{LS}(t) &= \sum_{j, k = \pm, z}\frac{a_k a_j}{2i}\left[\xi(-\epsilon_k, t) - \xi^*(-\epsilon_j, t)\right]\sigma_j^\dagger\sigma_k.
    \label{eq:wcsb_rates}
\end{align}
Here $\xi(\zeta, t) = \int_0^t ds\, e^{i\zeta s}C(s)$, and $C(t) = \int_0^\infty d\omega\, J(\omega)\left[\coth\left(\frac{\omega}{2T}\right)\cos(\omega t) - i\sin(\omega t)\right]$ is the bath correlation function, with the spectral density $J(\omega) = \sum_n |g_n|^2\delta(\omega - \omega_n)$. We take an Ohmic spectral density with a Lorentz-Drude cutoff,
\begin{equation}
    J(\omega) = \frac{2\lambda}{\pi}\,\omega\,\frac{\omega_c^2}{\omega_c^2 + \omega^2},
    \label{eq:drude_lorentz}
\end{equation}
where $\omega_c$ is the cutoff frequency and $\lambda$ sets the strength of the coupling. For this $J(\omega)$, $\xi(\zeta, t)$ is known in closed form; the explicit rates, Lamb shift and $\xi(\zeta, t)$ are collected at the end of this appendix. Equation~\eqref{eq:wcsb_ME} is equivalent to the master equations of Refs.~\cite{Goan_2010, Goan2011-ke, Mahima_2026}.

\begin{figure}[t]
    \centering
    \includegraphics[width=\linewidth]{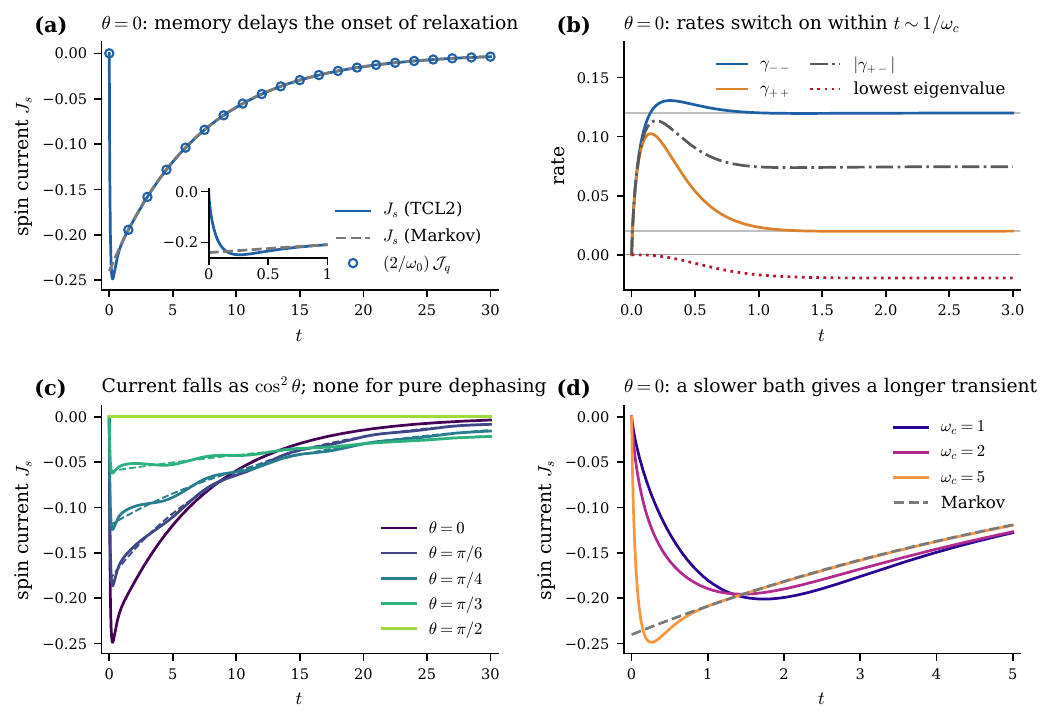}
    \caption{Spin and heat currents of the WCSB model, Eq.~\eqref{eq:wcsb_ME}, for a qubit starting in $\ket{e}$. (a) Coupling angle $\theta = 0$: spin current $J_s$ from the TCL master equation (solid) and in the Markov limit, Eq.~\eqref{eq:wcsb_Js_markov} (dashed). Open circles: heat current $\mathcal{J}_q$, multiplied by $2/\omega_0$, Eq.~\eqref{eq:wcsb_heat_spin}. Inset: the first time unit, in which the TCL current starts at zero and overshoots the Markov value. (b) Rates at $\theta = 0$: $\gamma_{--}(t)$, $\gamma_{++}(t)$, $|\gamma_{+-}(t)|$, and the lowest eigenvalue of the rate matrix $[\gamma_{kj}(t)]$, which is negative for all $t > 0$. Thin gray lines mark the Markov values $\gamma_0(N_{\rm th}+1) = 0.12$ and $\gamma_0 N_{\rm th} = 0.02$. (c) $J_s$ for $\theta = 0$, $\pi/6$, $\pi/4$, $\pi/3$ and $\pi/2$ (solid), and the Markov limit for $0 < \theta < \pi/2$ (dashed, same colors). (d) $J_s$ at $\theta = 0$ for $\omega_c = 1$, $2$ and $5$, with $\lambda = 0.2$, $0.125$ and $0.104$, chosen so that $\gamma_0 = 0.1$ in all three cases, and the Markov limit (dashed). Unless stated otherwise, $\omega_0 = 1$, $N_{\rm th} = 0.2$ ($T \approx 0.558$), $\omega_c = 5$ and $\lambda = 0.104$ ($\gamma_0 = 0.1$). Equation~\eqref{eq:wcsb_ME} is integrated with a fourth-order Runge-Kutta scheme with time step $2\times10^{-3}$ ($10^{-3}$ in (d)).}
    \label{fig:wcsb_currents}
\end{figure}

Two features set Eq.~\eqref{eq:wcsb_ME} apart from the master equations of the main text. First, the rates depend on time. Since $\xi(\zeta, 0) = 0$, all rates are zero at $t = 0$, and they are switched on as the correlations between qubit and bath build up. They become constant only after the bath correlation time, which is set by $1/\omega_c$ and $1/(2\pi T)$. Second, no secular approximation is made. Equation~\eqref{eq:wcsb_ME} therefore keeps terms such as $\gamma_{+-}\sigma_+\rho_S\sigma_+$, which in the interaction picture rotate at $2\omega_0$. The Hermitian matrix $\left[\gamma_{kj}(t)\right]$ has the form $\mathbf{u}\mathbf{v}^\dagger + \mathbf{v}\mathbf{u}^\dagger$, with $u_k = a_k\xi(-\epsilon_k, t)$ and $v_k = a_k$. It thus has rank at most two, and one of its two nonzero eigenvalues is negative unless $\mathbf{u}$ and $\mathbf{v}$ are parallel. For $\theta \neq \pi/2$ this eigenvalue is negative at all $t > 0$ [see Fig.~\ref{fig:wcsb_currents}(b)], so Eq.~\eqref{eq:wcsb_ME} is not of GKSL form with positive rates~\cite{hall2014canonical}. The equation is valid as long as higher orders of the TCL expansion can be neglected. This requires $\lambda \ll \omega_0$, with the admissible range depending on $T$ and $\omega_c$~\cite{Breuer2001}.

\textit{Markov limit.}---At times much longer than the bath correlation time, the rates reach constant values. From $J(\omega)$ one finds ${\rm Re}\,\xi(\omega_0, \infty) = \pi J(\omega_0)(N_{\rm th}+1)$, ${\rm Re}\,\xi(-\omega_0, \infty) = \pi J(\omega_0)N_{\rm th}$ and ${\rm Re}\,\xi(0, \infty) = 2\lambda T$, with $N_{\rm th} = \left(e^{\omega_0/T} - 1\right)^{-1}$. If, in addition, the secular approximation is made, which is justified when the rates are small compared with $\omega_0$~\cite{Breuer_book}, Eq.~\eqref{eq:wcsb_ME} becomes a GKSL equation. It describes emission and absorption with the rates
\begin{equation}
    \gamma_\downarrow = \gamma_0\cos^2\theta\,(N_{\rm th}+1), \qquad
    \gamma_\uparrow = \gamma_0\cos^2\theta\, N_{\rm th},
    \label{eq:wcsb_markov_rates}
\end{equation}
with $\gamma_0 = \pi J(\omega_0)/2 = \lambda\omega_0\omega_c^2/(\omega_c^2 + \omega_0^2)$, together with a pure-dephasing term $\lambda T\sin^2\theta\left(\sigma^z\rho_S\sigma^z - \rho_S\right)$, which makes the coherences decay at the rate $2\lambda T\sin^2\theta$, and a small shift of the qubit frequency. For $\theta = 0$ this is a qubit in a thermal bath, i.e., the single-qubit model of Eq.~\eqref{eq:Single_Qubit_SGAD} without squeezing and without drive. We call this GKSL equation the Markov limit. We take $\omega_0 = 1$, $N_{\rm th} = 0.2$ [i.e., $T = 1/\ln 6 \approx 0.558$], $\omega_c = 5$, and $\lambda = 0.104$, which gives $\gamma_0 = 0.1$. These are the bath parameters of Fig.~\ref{fig:sgad1_currents}, so that for $\theta = 0$ the Markov limit is the qubit of Sec.~\ref{sec:sgad_single} with $r = \Omega = 0$. Since $\lambda \ll \omega_0$ and $\gamma_0 \ll \omega_0$, the qubit is weakly coupled to the bath. The qubit starts in its excited state, $\rho_S(0) = \ket{e}\bra{e}$, so that it relaxes towards equilibrium and gives a clear current.

\textit{Heat and spin currents.}---The qubit has one bath and no drive. As in Sec.~\ref{sec:sgad_two}, the spin current from the bath into the qubit is the rate of change of the magnetization, $J_s = \frac{d}{dt}\langle\sigma^z\rangle = {\rm Tr}\left[\sigma^z\dot\rho_S\right]$, and the heat current is the rate of change of the energy, $\mathcal{J}_q = {\rm Tr}\left[H_S\dot\rho_S\right]$, with $H_S = \frac{\omega_0}{2}\sigma^z$. Here the bath acts on the qubit both through the dissipator and through the Lamb shift $H^{LS}(t)$, and both are included in $\dot\rho_S$, because both are caused by the bath. Since $H_S$ does not depend on time, the change in system's energy is completely accounted for by the heat (Sec.~\ref{sec:heat_and_spin_currents}), and since $H_S$ is proportional to $\sigma^z$,
\begin{equation}
    \mathcal{J}_q = \frac{\omega_0}{2}\, J_s
    \label{eq:wcsb_heat_spin}
\end{equation}
at all times and for all parameters. This is Eq.~\eqref{eq:heat_spin_relation} for a single qubit. As in Secs.~\ref{sec:sgad_two} and~\ref{sec:collective_results}, heat and spin currents therefore carry the same information, and we discuss mainly $J_s$. From Eq.~\eqref{eq:wcsb_ME} we find
\begin{equation}
    J_s = -2\gamma_{--}(t)\,\rho_{ee} + 2\gamma_{++}(t)\,\rho_{gg} + \frac{\sin 2\theta}{2}\,{\rm Re}\{\xi(0, t)\}\,\langle\sigma^x\rangle,
    \label{eq:wcsb_Js}
\end{equation}
where $\rho_{ee} = \bra{e}\rho_S\ket{e}$ and $\rho_{gg} = \bra{g}\rho_S\ket{g}$ are the populations, and $\gamma_{--}(t) = \frac{\cos^2\theta}{2}{\rm Re}\{\xi(\omega_0, t)\}$ and $\gamma_{++}(t) = \frac{\cos^2\theta}{2}{\rm Re}\{\xi(-\omega_0, t)\}$ [Eq.~\eqref{eq:app_wcsb_rates}]. The first term describes emission: every excitation given to the bath lowers $\langle\sigma^z\rangle$ by $2$. The second term describes absorption. Together they can be written as $-(\gamma_{--} - \gamma_{++}) - (\gamma_{--} + \gamma_{++})\langle\sigma^z\rangle$, which is the term containing the influence of the bath in Eq.~\eqref{eq:sgad1_Js} for $r = 0$, with the constant rates $\gamma_0(N_{\rm th}+1)$ and $\gamma_0 N_{\rm th}$ replaced by $\gamma_{--}(t)$ and $\gamma_{++}(t)$. The third term is new. It is present only when $A$ has both a transverse and a longitudinal part, $0 < \theta < \pi/2$, and it links the spin current to the coherence $\langle\sigma^x\rangle$ of the qubit. Contributions to it come from the dissipator and from the off-diagonal part $h(t)$ of the Lamb shift [Eq.~\eqref{eq:app_wcsb_lamb_shift}]. Each of these two contributions also contains $\xi(\pm\omega_0, t)$, but these parts cancel in the sum. Hence, the Lamb shift is needed to obtain the simple form of Eq.~\eqref{eq:wcsb_Js}; a heat current that kept only the dissipator would not satisfy it. For $\theta = 0$ the third term vanishes, and the populations evolve independently of the coherences, because the non-secular terms with $\gamma_{\pm\mp}$ act only on the coherences. For $\theta = \pi/2$ all three terms vanish. Pure dephasing changes the phase of the qubit but not its energy, so that $J_s = \mathcal{J}_q = 0$ at all times.

In the Markov limit, the third term is removed by the secular approximation, and Eq.~\eqref{eq:wcsb_Js} with the rates of Eq.~\eqref{eq:wcsb_markov_rates} gives, for a qubit starting in $\ket{e}$,
\begin{equation}
    J_s^{M}(t) = -2\gamma_0\cos^2\theta\,(N_{\rm th}+1)\,e^{-\Gamma_\theta t}, \qquad
    \Gamma_\theta = \gamma_0\cos^2\theta\,(2N_{\rm th}+1).
    \label{eq:wcsb_Js_markov}
\end{equation}
With a bath at given temperature, due to lack of thermal gradient, there is no steady flow of heat or spin, and all currents vanish at long times, as in Sec.~\ref{sec:collective_results}.

Figure~\ref{fig:wcsb_currents}(a) shows the currents for transverse coupling, $\theta = 0$. The heat current, multiplied by $2/\omega_0$, falls on the spin current, as Eq.~\eqref{eq:wcsb_heat_spin} requires. Both are negative, i.e., spin and energy flow from the excited qubit into the bath. In the Markov limit the current is largest at $t = 0$, $J_s^{M}(0) = -2\gamma_0(N_{\rm th}+1) = -0.24$, and then decays at the rate $\Gamma_0 = \gamma_0(2N_{\rm th}+1) = 0.14$. The TCL current instead starts at zero, since all rates vanish at $t = 0$. It reaches its most negative value, $-0.2485$, at $t \approx 0.26$, slightly beyond the Markov value, and then follows the Markov curve; for $t > 0.85$ the two differ by less than $10^{-3}$. The memory of the bath thus delays the start of the relaxation, but it does not change the total amount of spin given to the bath. Up to $t = 30$ this amount is $\int_0^t J_s\,dt' = -1.6885$ for the TCL equation and $-1.6886$ in the Markov limit, because both relax to the same final state.

The delay is caused by the rates, Fig.~\ref{fig:wcsb_currents}(b). The emission rate $\gamma_{--}(t)$ and the absorption rate $\gamma_{++}(t)$ grow from zero within a time of order $1/\omega_c = 0.2$, overshoot (to $0.13$ at $t \approx 0.30$ and $0.10$ at $t \approx 0.15$), and settle at their Markov values $0.12$ and $0.02$. At early times the two rates are almost equal; their ratio is $0.97$ at $t = 0.05$. Over such short times the bath cannot resolve the energy $\omega_0$ of the qubit, so it excites the qubit almost as often as it de-excites it. The detailed-balance ratio $\gamma_{++}/\gamma_{--} = e^{-\omega_0/T} = 1/6$ is reached only for $t \gtrsim 2$. Since the qubit starts in $\ket{e}$, only emission matters at first, and the overshoot of $\gamma_{--}$ gives the overshoot of $|J_s|$ in Fig.~\ref{fig:wcsb_currents}(a). The non-secular rate $|\gamma_{+-}|$ is as large as the other rates, but for $\theta = 0$ it acts only on the coherences, which stay zero when the qubit starts in $\ket{e}$. It is, however, responsible for the negative eigenvalue of the rate matrix, which approaches $-0.020$ at long times. The diagonal rates $\gamma_{--}$ and $\gamma_{++}$ stay positive here; Eq.~\eqref{eq:wcsb_ME} fails to be of GKSL form because of the non-secular terms, not because of a negative emission or absorption rate.

Figure~\ref{fig:wcsb_currents}(c) shows how the currents depend on the coupling angle. At early times $J_s$ is proportional to $\cos^2\theta$: its most negative value is $-0.2485\cos^2\theta$, i.e., $-0.186$, $-0.124$ and $-0.062$ for $\theta = \pi/6$, $\pi/4$ and $\pi/3$. Only the transverse part of $A$ moves spin between the qubit and the bath, and the relaxation rate $\Gamma_\theta$ is smaller by the same factor. At later times the third term of Eq.~\eqref{eq:wcsb_Js} adds small oscillations with the period $2\pi/\omega_0$. They come from the coherence $\langle\sigma^x\rangle$ (up to $0.11$ in magnitude), which is created by the cross rates $\gamma_{z\pm}$ and by $h(t)$ and which rotates at the qubit frequency. For $t \geq 1$ the TCL current differs from the Markov limit by at most $0.0064$. For pure dephasing, $\theta = \pi/2$, the currents vanish at all times.

Finally, Fig.~\ref{fig:wcsb_currents}(d) shows the effect of the memory time $1/\omega_c$ of the bath. We keep $\gamma_0 = 0.1$ fixed, so that all curves have the same Markov limit. A slower bath switches the rates on more slowly. The most negative value of $J_s$ is reached at $t \approx 0.26$ for $\omega_c = 5$, at $t \approx 1.45$ for $\omega_c = 2$ ($J_s = -0.196$), and at $t \approx 1.73$ for $\omega_c = 1$ ($J_s = -0.201$). Since less spin leaves the qubit early on, more is left later, and the currents of the slower baths lie below the Markov curve at later times; at $t = 5$, $J_s = -0.128$ for $\omega_c = 1$ and $-0.119$ in the Markov limit. Larger cutoffs are not shown. At fixed $\gamma_0$ the reorganization energy $\lambda\omega_c$ grows with $\omega_c$ and exceeds $\omega_0$ for $\omega_c \gtrsim 10$, where the second-order TCL equation can no longer be trusted.

\textit{Why no photocurrent?}---The photocurrent of Sec.~\ref{sec:fcs} is built on a GKSL master equation with positive rates. Each term $L_k\rho L_k^\dagger$ is a click, which happens with the probability ${\rm Tr}(L_k\rho L_k^\dagger)\,dt \geq 0$, and between clicks the state evolves under $H_{\rm eff}$. If the rate matrix of Eq.~\eqref{eq:wcsb_ME} is diagonalized, one of the resulting rates is negative at all $t > 0$ [Fig.~\ref{fig:wcsb_currents}(b)]~\cite{hall2014canonical}. A click in this channel would have a negative probability, so the tilted Liouvillian of Eq.~\eqref{eq:Tilted_Liouvillian} does not give a counting statistics. As noted above, this negative rate comes from the non-secular terms and persists at long times, so it is not only a short-time memory effect. Quantum-jump descriptions of master equations with negative rates do exist, for example the non-Markovian quantum jumps of Ref.~\cite{piilo2008nonmarkovian}, in which a negative rate reverses an earlier jump. In such descriptions, however, the jumps are not a record of independent detector clicks, and a detector current would need further assumptions about what is measured. We do not pursue this here. In the Markov limit the photocurrent can be defined, but it gives nothing new. For $\theta = 0$ that limit is the qubit of Sec.~\ref{sec:sgad_single} with $r = \Omega = 0$, for which Eq.~\eqref{eq:sgad1_relations} gives $J_s = 2J_{\rm ph}$: every click changes $\langle\sigma^z\rangle$ by $2$.

\textit{Rates and Lamb shift.}---Evaluating Eq.~\eqref{eq:wcsb_rates} gives the rates~\cite{Haase2018}
\begin{align}
    \gamma_{zz}(t) &= \frac{\sin^2\theta}{2}\,\Re\{\xi(0, t)\}, \qquad
    \gamma_{++}(t) = \frac{\cos^2\theta}{2}\,\Re\{\xi(-\omega_0, t)\}, \qquad
    \gamma_{--}(t) = \frac{\cos^2\theta}{2}\,\Re\{\xi(\omega_0, t)\}, \nonumber \\
    \gamma_{+-}(t) &= \gamma_{-+}^*(t) = \frac{\cos^2\theta}{4}\left[\xi(-\omega_0, t) + \xi^*(\omega_0, t)\right], \nonumber \\
    \gamma_{z+}(t) &= \gamma_{+z}^*(t) = \frac{\sin\theta\cos\theta}{4}\left[\xi(0, t) + \xi^*(-\omega_0, t)\right], \nonumber \\
    \gamma_{z-}(t) &= \gamma_{-z}^*(t) = \frac{\sin\theta\cos\theta}{4}\left[\xi(0, t) + \xi^*(\omega_0, t)\right],
    \label{eq:app_wcsb_rates}
\end{align}
where $\Re\{z\}$ and $\Im\{z\}$ denote the real and imaginary parts of $z$. Up to a term proportional to the identity, the Lamb-shift Hamiltonian is
\begin{align}
    H^{LS}(t) &= \frac{\cos^2\theta}{4}\left[\Im\{\xi(\omega_0, t)\}\ket{e}\bra{e}
    + \Im\{\xi(-\omega_0, t)\}\ket{g}\bra{g}\right]
    + h(t)\,\sigma^+ + h^*(t)\,\sigma^-, \nonumber \\
    h(t) &= \frac{i\sin\theta\cos\theta}{4}\left[\Re\{\xi(0, t)\}
    - \frac{1}{2}\left\{\xi(-\omega_0, t) + \xi^*(\omega_0, t)\right\}\right],
    \label{eq:app_wcsb_lamb_shift}
\end{align}
with $\sigma^+ = \ket{e}\bra{g}$ and $\sigma^- = \ket{g}\bra{e}$. The off-diagonal element $h(t) = \bra{e}H^{LS}\ket{g}$ is the complex conjugate of the one given in Eq.~(37) of Ref.~\cite{Haase2018}; we have verified Eq.~\eqref{eq:app_wcsb_lamb_shift} by direct evaluation of the second-order TCL generator. It vanishes for $\theta = 0$ and $\theta = \pi/2$.

\textit{Bath correlation function.}---For the spectral density of Eq.~\eqref{eq:drude_lorentz}, expanding $\coth(\omega/2T)$ in the Matsubara frequencies $\varpi_n = 2\pi n T$ gives (for $\omega_c \neq \varpi_n$)
\begin{align}
    \Re\{C(t)\} &= 2\lambda\omega_c^2 T\left[\frac{e^{-\omega_c t}}{\omega_c}
    + 2\sum_{n = 1}^{\infty}\frac{\omega_c e^{-\omega_c t} - \varpi_n e^{-\varpi_n t}}{\omega_c^2 - \varpi_n^2}\right], \nonumber \\
    \Im\{C(t)\} &= -\lambda\omega_c^2 e^{-\omega_c t}.
    \label{eq:app_wcsb_Ct}
\end{align}
\textit{The factor $\xi(\zeta, t)$.}---The rates and the Lamb shift involve $\xi(\zeta, t) = \int_0^t ds\, e^{i\zeta s}C(s)$ for $\zeta = \pm\omega_0$ and $0$. Splitting $\xi(\zeta, t) = \alpha_R(\zeta, t) + i\alpha_I(\zeta, t)$, with $\alpha_R(\zeta, t) = \int_0^t ds\, e^{i\zeta s}\Re\{C(s)\}$ and $\alpha_I(\zeta, t) = \int_0^t ds\, e^{i\zeta s}\Im\{C(s)\}$, Eq.~\eqref{eq:app_wcsb_Ct} gives
\begin{align}
    \alpha_R(\zeta, t) &= 2\lambda\omega_c^2 T\left(\frac{\omega_c + i\zeta}{\omega_c(\omega_c^2 + \zeta^2)}\left[1 - e^{-(\omega_c - i\zeta)t}\right]
    + 2\sum_{n = 1}^{\infty}\frac{1}{\omega_c^2 - \varpi_n^2}\left[\frac{\omega_c(\omega_c + i\zeta)}{\omega_c^2 + \zeta^2}\left(1 - e^{-(\omega_c - i\zeta)t}\right)
    + \frac{\varpi_n(\varpi_n + i\zeta)}{\varpi_n^2 + \zeta^2}\left(e^{-(\varpi_n - i\zeta)t} - 1\right)\right]\right), \nonumber \\
    \alpha_I(\zeta, t) &= \lambda\omega_c^2\,\frac{\omega_c + i\zeta}{\omega_c^2 + \zeta^2}\left(e^{-(\omega_c - i\zeta)t} - 1\right).
    \label{eq:app_wcsb_alpha}
\end{align}
The real and imaginary parts of $\xi(\zeta, t)$ follow as $\Re\{\xi\} = \Re\{\alpha_R\} + \Re\{i\alpha_I\}$ and $\Im\{\xi\} = \Im\{\alpha_R\} + \Im\{i\alpha_I\}$, with
\begin{align}
    \Re\{\alpha_R(\zeta, t)\} &= 2\lambda\omega_c^2 T\left(\frac{\omega_c + e^{-\omega_c t}(\zeta\sin\zeta t - \omega_c\cos\zeta t)}{\omega_c(\omega_c^2 + \zeta^2)}\right. \nonumber \\
    &\qquad\left. + 2\sum_{n = 1}^{\infty}\frac{1}{\omega_c^2 - \varpi_n^2}\left[\frac{\omega_c}{\omega_c^2 + \zeta^2}\left\{\omega_c + e^{-\omega_c t}(\zeta\sin\zeta t - \omega_c\cos\zeta t)\right\}
    + \frac{\varpi_n}{\varpi_n^2 + \zeta^2}\left\{e^{-\varpi_n t}(\varpi_n\cos\zeta t - \zeta\sin\zeta t) - \varpi_n\right\}\right]\right), \nonumber \\
    \Re\{i\alpha_I(\zeta, t)\} &= \frac{\lambda\omega_c^2}{\omega_c^2 + \zeta^2}\left[\zeta - e^{-\omega_c t}(\zeta\cos\zeta t + \omega_c\sin\zeta t)\right], \nonumber \\
    \Im\{\alpha_R(\zeta, t)\} &= 2\lambda\omega_c^2 T\left(\frac{\zeta - e^{-\omega_c t}(\omega_c\sin\zeta t + \zeta\cos\zeta t)}{\omega_c(\omega_c^2 + \zeta^2)}\right. \nonumber \\
    &\qquad\left. + 2\sum_{n = 1}^{\infty}\frac{1}{\omega_c^2 - \varpi_n^2}\left[\frac{\omega_c}{\omega_c^2 + \zeta^2}\left\{\zeta - e^{-\omega_c t}(\omega_c\sin\zeta t + \zeta\cos\zeta t)\right\}
    + \frac{\varpi_n}{\varpi_n^2 + \zeta^2}\left\{e^{-\varpi_n t}(\varpi_n\sin\zeta t + \zeta\cos\zeta t) - \zeta\right\}\right]\right), \nonumber \\
    \Im\{i\alpha_I(\zeta, t)\} &= \frac{\lambda\omega_c^2}{\omega_c^2 + \zeta^2}\left[e^{-\omega_c t}(\omega_c\cos\zeta t - \zeta\sin\zeta t) - \omega_c\right].
    \label{eq:app_wcsb_xi_parts}
\end{align}

\twocolumngrid

\bibliography{reference}
\bibliographystyle{apsrev4-2}

\end{document}